\documentclass[11pt,letterpaper,oneside]{amsart}

\usepackage[T1]{fontenc}
\usepackage{lmodern,amsmath,amssymb,amsthm,mathrsfs,mathtools,booktabs,array,longtable,needspace,geometry,microtype}
\usepackage{hyperref}
\usepackage{color,graphicx}
\usepackage{enumerate}
\usepackage{comment}

\numberwithin{equation}{section}
\theoremstyle{plain}
\newtheorem{theorem}[equation]{Theorem}
\newtheorem{proposition}[equation]{Proposition}
\newtheorem{lemma}[equation]{Lemma}
\newtheorem{corollary}[equation]{Corollary}

\theoremstyle{definition}
\newtheorem{definition}[equation]{Definition}
\newtheorem{assumption}[equation]{Assumption}
\newtheorem{notation}[equation]{Notation}
\newtheorem{convention}[equation]{Convention}

\theoremstyle{remark}
\newtheorem{remark}[equation]{Remark}

\newcommand{\R}{\mathbb R}
\newcommand{\C}{\mathbb C}

\newcommand{\abs}[1]{\left|#1\right|}
\newcommand{\norm}[1]{\left\|#1\right\|}

\newcommand{\dd}{\mathrm d}
\newcommand{\iii}{\mathrm i}

\newcommand{\ve}{\boldsymbol v}
\newcommand{\xx}{\boldsymbol x}

\newcommand{\jerk}{\boldsymbol j}
\newcommand{\bvec}{\boldsymbol b}
\newcommand{\nn}{\boldsymbol n}
\newcommand{\CC}{\boldsymbol C}
\newcommand{\EE}{\boldsymbol E}
\newcommand{\HH}{\boldsymbol H}
\newcommand{\rr}{\boldsymbol r}
\newcommand{\pp}{\boldsymbol p}
\newcommand{\ff}{\boldsymbol f}
\newcommand{\uu}{\boldsymbol u}
\newcommand{\FF}{\boldsymbol F}
\newcommand{\XX}{\boldsymbol X}
\newcommand{\ww}{\boldsymbol w}

\newcommand{\Ecal}{\mathcal E}
\newcommand{\Lcal}{\mathcal L}
\newcommand{\Qcal}{\mathcal Q}
\newcommand{\Bcal}{\mathcal B}
\newcommand{\Acal}{\mathcal A}
\newcommand{\Ical}{I}

\newcommand{\ttilde}{\tilde{t}}

\newcommand{\LW}{Liénard--Wiechert}
\newcommand{\LL}{Landau--Lifshitz}

\title[Modified scattering for a retarded two-body system]{Modified scattering for a retarded two-body system\\with complete Landau--Lifshitz radiation reaction}
\author[J.~Zou]{Jiahua~Zou} 
\address{Faculty of Mathematics, University of Vienna, Vienna, Austria} 
\email{jiahua.zou@univie.ac.at} 
\date{\today}
\begin{document}
\begin{abstract}
We study a retarded two-body system with complete \LL{} self-force. By a hyperbolic reparametrization and weighted holomorphic contraction, we prove the existence of global modified scattering solutions in a specified analytic class. We also compare the solutions with classical models and establish strict net particle energy loss for the \LL{} models.
\end{abstract}
\maketitle

\section{Introduction}\label{sec:model}
\subsection*{Equations of motion and main results}
An accelerating charged particle emits electromagnetic radiation, and the interaction of the particle with its own electromagnetic field gives rise to the self-force. For a classical point charge, the singularity of the self-field requires a regularization and mass renormalization, leading to the relativistic Lorentz--Abraham--Dirac (LAD) equation~\cite{dirac1938}. The occurrence of a third-order derivative in this equation, however, allows unphysical runaway solutions and leads to difficulties with the initial-value formulation. For a comprehensive review of the mathematical and physical foundations of scalar, electromagnetic and gravitational self-forces, including the regularization of singular fields and the reduction of order, see Poisson, Pound and Vega~\cite{poissonPoundVega}.

Landau and Lifshitz~\cite[Section~76]{LandauLifshitzII} introduced a reduction of order, replacing the higher derivatives in the self-force by expressions obtained from the Lorentz force equation. The resulting \LL{} equation is second order in the instantaneous position and provides an effective description of radiation reaction; see also Spohn~\cite{spohn2000} and Burton and Noble~\cite{burtonNoble2014}. In a system of mutually interacting charges, the external field acting on each particle is generated by the other particles. 

In this paper, we study the following system of functional differential equations for two interacting particles under \LL{} self-force $\{a,b\}=\{1,2\}$:
\begin{align}\label{eq:full}
 \dot\xx_a(t)&=\ve_a(t),\\
 \dot\ve_a(t)&=\frac{e_a}{m_a\gamma_a}\Lcal(\ve_a;\EE_b,\HH_b)+\frac{2e_a^3}{3m_a^2}\Lcal(\ve_a;\dot{\EE}_b,\dot{\HH}_b)+\frac{2e_a^4}{3m_a^3\gamma_a}\Qcal(\ve_a;\EE_b,\HH_b),\nonumber
\end{align}
where we fix $m_a>0$ and $e_a\ne0$ for $a=1,2$, standing for the masses and charges of the two particles and define the minimum mass by
\begin{equation}\label{eq:kin}
	m_*:=\min\{m_1,m_2\}.
\end{equation}
The unknowns are the trajectories $\xx_a:I\to\R^3$, with the necessary past histories, where $I\subset\R$ is a coordinate-time interval. We use units $c=1$ unless explicitly stated otherwise. Here and throughout, particle indices satisfy $a,b\in\{1,2\}$, $a\ne b$; see \eqref{eq:indices}. We now define the remaining quantities.

We define first, for $a=1,2$, the \emph{velocity, acceleration and jerk},
\begin{equation}\label{eq:vaj}
	\ve_a:=\dot\xx_a,\quad \ww_a:=\dot\ve_a,\quad \jerk_a:=\dot\ww_a,\quad a=1,2.
\end{equation}
We then define the \emph{Lorentz factor}
\begin{equation}\label{eq:gamma}
\gamma_a=(1-|\ve_a|^2)^{-1/2},\quad a=1,2,
\end{equation}
and also the \emph{momentum and energy},
\begin{equation}\label{eq:ep}
	\pp_a:=m_a\gamma_a\ve_a,\quad \Ecal_a:=m_a\gamma_a,\quad \Ecal_{\rm part}:=\sum_{a=1}^2\Ecal_a.
\end{equation}
The \emph{proper time} $s_a$ is defined up to an additive constant by
\begin{equation}\label{eq:propertime}
 \frac{\dd s_a}{\dd t}=\gamma_a(t)^{-1},\quad a=1,2.
\end{equation}
And we define the \emph{relative position and distance}
\begin{equation}\label{eq:r}
	\rr(t)=\xx_1(t)-\xx_2(t),\quad r(t)=|\rr(t)|.
\end{equation}

For $\{a,b\}=\{1,2\}$, we define the \emph{retarded time} $t'=t'_{ab}(t)<t$ by the null equation
\begin{equation}\label{eq:null}
	t-t'=|\xx_a(t)-\xx_b(t')|.
\end{equation}
By Lemma~\ref{lem:retbounds} in Section~\ref{sec:prelim}, if the history extends to $-\infty$, the velocities are uniformly bounded by $\beta<1$ and $r(t)>0$, equation \eqref{eq:null} has a unique retarded root. On a finite history the root is unique whenever it exists. We then define the \emph{retarded distance}
\begin{equation}\label{eq:nullquant}
 R_{ab}:=t-t'=|\xx_a(t)-\xx_b(t')|,\quad \nn_{ab}=\frac{\xx_a(t)-\xx_b(t')}{R_{ab}}.
\end{equation}

We now define the \emph{electric and magnetic fields} $\EE_b=\EE_b(t,\xx_a(t))$ and $\HH_b=\HH_b(t,\xx_a(t))$ generated by particle $b$ at particle $a$, by the \emph{Liénard--Wiechert field formulas}, 
\begin{equation}\label{eq:lw}
 \begin{aligned}
 \EE_b^v&:=e_b\frac{(1-|\ve_b(t')|^2)(\nn_{ab}-\ve_b(t'))}{(1-\nn_{ab}\cdot\ve_b(t'))^3R_{ab}^2},\quad \EE_b^r:=e_b\frac{\nn_{ab}\times((\nn_{ab}-\ve_b(t'))\times\ww_b(t'))}{(1-\nn_{ab}\cdot\ve_b(t'))^3R_{ab}},\\
 \EE_b&=\EE_b^v+\EE_b^r,\quad \HH_b=\HH_b^v+\HH_b^r,\quad \HH_b^v=\nn_{ab}\times\EE_b^v,\quad \HH_b^r=\nn_{ab}\times\EE_b^r.
 \end{aligned}
\end{equation}

Finally for $\{a,b\}=\{1,2\}$ and for $\ve,\EE,\HH\in\R^3$, the mappings $\Lcal$ and $\Qcal$ in \eqref{eq:full} are defined by
\begin{align}
	&\Lcal(\ve;\EE,\HH)=\EE+\ve\times\HH-(\ve\cdot\EE)\ve,\label{eq:L}\\
	&\Qcal(\ve;\EE,\HH)=(\ve\cdot\EE)\EE+(\EE+\ve\times\HH)\times\HH-\bigl[\EE\cdot(\EE+\ve\times\HH)\bigr]\ve.\label{eq:Q} 
\end{align}
Here and later, for $\FF_b\in\{\EE_b,\HH_b,\EE_b^v,\HH_b^v,\EE_b^r,\HH_b^r\}$, the dot in \eqref{eq:full} means
\begin{equation}\label{eq:fieldderivatives}
	\dot{\FF}_b(t)=\frac{\dd}{\dd t}\FF_b(t,\xx_a(t))=(\partial_t+\ve_a(t)\cdot\nabla)\FF_b(t,\xx_a(t)).
\end{equation}
Its explicit component formulas are established in Lemma~\ref{lem:fieldderivatives}, Section~\ref{sec:prelim}; see \eqref{eq:dotEv}--\eqref{eq:dotH}. 

Notice by \eqref{eq:ep}, \eqref{eq:gamma}, \eqref{eq:L} and \eqref{eq:Q}, \eqref{eq:full} can also be written as 
\begin{align}\label{eq:fullp}
	\dot\xx_a=\frac{1}{m_a\gamma_a}\pp_a,\quad 
	\dot\pp_a=\ff^{\rm ext}_a+\ff^{\rm self}_a,
\end{align}
 where the \emph{Lorentz force} $\ff^{\rm ext}_a$ and the \emph{\LL{} self-force} $\ff^{\rm self}_a$ are defined by
\begin{align}
	\ff^{\rm ext}_a&=e_a(\EE_b+\ve_a\times\HH_b),\label{eq:Lacc}\\
	\ff^{\rm self}_a&=\frac{2e_a^3}{3m_a}\gamma_a\left(\dot{\EE}_b+\ve_a\times\dot{\HH}_b\right)+\frac{2e_a^4}{3m_a^2}\left((\ve_a\cdot\EE_b)\EE_b+(\EE_b+\ve_a\times\HH_b)\times\HH_b\right)\nonumber\\
	&-\frac{2e_a^4\gamma_a^2}{3m_a^2}\left((\EE_b+\ve_a\times\HH_b)^2-(\ve_a\cdot\EE_b)^2\right)\ve_a. \label{eq:LLforce}
\end{align}

A classical solution of \eqref{eq:full} or \eqref{eq:fullp} consists of two $C^3$ trajectories defined on a time interval containing all retarded arguments in \eqref{eq:null}, satisfying $|\ve_a|<1$, $r>0$ and \eqref{eq:full} at each receiving time, $a=1,2$.

More generally, we study the \emph{self-accelerations}
\begin{align}\label{eq:hmodels}
	&\ww^{{\rm self},\mathrm{S}}_a=0,\\
	&\ww^{{\rm self},\mathrm{V}}_a=\frac{2e_a^3}{3m_a^2}\Lcal(\ve_a;\dot{\EE}_b^v,\dot{\HH}_b^v)+\frac{2e_a^4}{3m_a^3\gamma_a}\Qcal(\ve_a;\EE_b^v,\HH_b^v),\nonumber\\
	&\ww^{{\rm self},\mathrm{F}}_a=\frac{2e_a^3}{3m_a^2}\Lcal(\ve_a;\dot{\EE}_b,\dot{\HH}_b)+\frac{2e_a^4}{3m_a^3\gamma_a}\Qcal(\ve_a;\EE_b,\HH_b),\nonumber
\end{align}
At the given trajectories, we denote the fields used in the self-accelerations by
	\begin{equation}\label{eq:integratedfields}
	(\EE_b^{{\rm self},X},\HH_b^{{\rm self},X})=\begin{cases}
		(\EE_b,\HH_b),&X=\mathrm F,\\
		(\EE_b^v,\HH_b^v),&X=\mathrm V,\\
		(0,0),&X=\mathrm S.
	\end{cases}
\end{equation}
Thus, for $X\in\{\mathrm F,\mathrm V,\mathrm S\}$, the model $X$ is the system
\begin{align}\label{eq:models}
 \dot\xx_a=\ve_a,\quad \dot\ve_a=\frac{e_a}{m_a\gamma_a}\Lcal(\ve_a;\EE_b,\HH_b)+\ww^{\rm{self},X}_a.
\end{align}
The models $\mathrm F$, $\mathrm V$ and $\mathrm S$ in \eqref{eq:models} are called the full \LL{}, velocity-field-reduced \LL{} and Synge systems, respectively. 
\subsection*{Previous works and main results}
Classical long-range scattering and modified wave operators were studied by Herbst~\cite{herbst} and, for many-body Hamiltonian systems, by F\'ejoz, Knauf and Montgomery~\cite{fkm}. The relativistic logarithmic correction also appears in the soft-photon analysis of Sahoo and Sen~\cite{sahoo}.

Driver and Hsing studied initial and backward data in classical electrodynamics~\cite{driver63,driver69,driver79,hsing}. Angelov treated three-dimensional Synge equations and escape trajectories~\cite{angelov,angelovescape}. Deckert and Hinrichs proved global existence for collinear Synge dynamics~\cite{deckert}, and Bauer, Deckert, D\"urr and Hinrichs constructed global collinear solutions of the time-symmetric Fokker--Schwarzschild--Tetrode equations using asymptotic data~\cite{bauer}. For the general theory of differential equations of neutral type with state-dependent delays, see Hartung, Herdman and Turi~\cite{hartungHerdmanTuri} and the survey by Hartung, Krisztin, Walther and Wu~\cite{hartungSurvey}.

For noncolliding subluminal histories, the positivity of the delays allows the equations to be reduced locally to ordinary differential equations whose right-hand sides depend on the prescribed histories. With suitable compatibility conditions at the initial time, the method of steps yields local existence and uniqueness in the same $C^k$ class, $k\ge3$, for the Synge (model $\mathrm{S}$) and velocity-field-reduced \LL{} (model $\mathrm{V}$) models. Indeed, for $C^k$ histories the resulting acceleration fields are $C^{k-2}$ in the receiving time, position and velocity.

In the full \LL{} model, however, for $C^k$ histories with $k\ge4$, the occurrence of the delayed jerk in the second term of the equation for $\dot\ve_a$ in \eqref{eq:full} (see also \eqref{eq:dotEr}) reduces this regularity to $C^{k-3}$, so that, with the corresponding compatibility conditions, local existence and uniqueness yield in general only a $C^{k-1}$ continuation. For a $C^3$ history the local acceleration field is in general merely continuous, and ordinary differential equation theory alone does not give uniqueness. Equations in which the highest delayed derivative exceeds the highest instantaneous derivative are known as functional differential equations of advanced type, see Insperger, St\'ep\'an and Turi~\cite{insperger}.

In this paper, we prove the following result for all three systems.
\begin{theorem}[Theorem~{\ref{thm:global}}]
	For $X\in\{\mathrm F,\mathrm V,\mathrm S\}$, there exists a map (see \eqref{eq:globalscattering})
	\begin{equation*}
		\mathcal S^X:\R^{12}\to\R^{12},\quad(\underline{\ve}^-,\underline{\bvec}^-)\mapsto(\underline{\ve}^{+,X},\underline{\bvec}^{+,X}),
	\end{equation*}
	such that when the dimensionless coupling parameter (see \eqref{eq:smallparams}, with \eqref{eq:impact} and Assumption~\ref{ass:nonzeroimpact} for the positive time scale $t_*$) $\alpha:=\frac{|e_1e_2|}{m_*t_*}$ and dimensionless radiation-reaction parameter $\tau:=\max_{a=1,2}\frac{2e_a^2}{3m_at_*}$ are sufficiently small in terms of the data
\begin{equation*}
	\mathscr D_v:=(m_1,m_2,\ve_1^-,\ve_2^-),
\end{equation*}
then the system \eqref{eq:models} has a global real-analytic solution satisfying (see also \eqref{eq:adecay}--\eqref{eq:scat})
\begin{align*}
	\ve_a(t)&=\ve_a^\pm\mp\frac{\CC_a^\pm}{t}+O\bigl(|t|^{-2}L_*(t)\bigr),\\
	\xx_a(t)&=\ve_a^\pm t\mp\CC_a^\pm\log(|t|/t_*)+\bvec_a^\pm+O\bigl(|t|^{-1}L_*(t)\bigr)
	\quad(t\to\pm\infty),
\end{align*} 
for some constants $\CC_a^\pm\in\R^3$ (see \eqref{eq:C}) and $L_*(t)\sim\log\abs{t}$ for $t\to\pm\infty$ (see \eqref{eq:logweight}).
It is unique in the class of trajectories reconstructed from $\Bcal_{\underline{c},\alpha}$ (see \ref{def:globalball}) by \eqref{eq:reconstruct}, in the time and spatial coordinates fixed in Convention~\ref{conv:globalcentering}. 
\end{theorem}
Either sign of $e_1e_2$ is allowed. The estimates (see \eqref{eq:globaldecay})
\begin{equation*}
	r(t)\ge\tfrac12\sqrt{t_*^2+v^2t^2},\quad |\ve_a(t)|\le\beta<1,\quad
	|\ww_a(t)|\lesssim_{\mathscr D_v}\frac{\alpha t_*}{(t_*+|t|)^2}
\end{equation*}
also hold, which exclude collisions and give distinct outgoing velocities. 

Although local real-analytic continuation can be obtained directly from analytic ordinary differential equation theory, analyticity across the initial time requires compatibility at all derivative orders. The loss of derivatives in the full \LL{} model prevents the direct iteration of the method of steps in a fixed finite-regularity class. This motivates our use of weighted holomorphic spaces for the global construction (see \ref{def:globaldomain} and \ref{def:globalball}), in which Cauchy's estimates at the retarded arguments allow us to overcome the derivative loss while controlling the prescribed scattering asymptotics. For the role of analyticity in delay equations see Mallet-Paret and Nussbaum~\cite{mallet}. For the Synge and velocity-field-reduced \LL{} models, the contraction argument can also be carried out in real weighted Lipschitz spaces, with an explicit jerk bound replacing Cauchy's estimates (see \ref{rem:real} and \ref{rem:real2}).
\subsection*{Loss of energy and comparison of models}

The electromagnetic energy of a system of interacting charges contains both the individual field energies and the cross-field energy arising from the superposition of the fields. Cross-term conservation laws were studied by Cole~\cite{cole1999}, while Yaremko~\cite{yaremko2009} investigated the interference contribution to the energy and momentum radiated by two point charges. The importance of interparticle fields for radiation reaction and coherent emission was also emphasized by Quin, Di Piazza, Keitel and Tamburini~\cite{quin}. In our setting, Lemma~\ref{lem:appcrossbalance} establishes an exact balance between the particle energy and the cross-field energy for the Synge model.

Since the \LL{} equation is obtained by a reduction of order, an exact energy balance cannot in general be expected; see Baylis and Huschilt~\cite{baylishuschilt2002}. For the two \LL{} models, Proposition~\ref{prop:appnetbalance} quantifies the error in the integrated energy balance, and Theorem~\ref{thm:appstrictloss} establishes strict net particle energy loss. More precisely, for sufficiently small values of the dimensionless parameters (see \eqref{eq:smallparams}) $\alpha:=\frac{|e_1e_2|}{m_*t_*}$ and $\tau:=\max_{a=1,2}\frac{2e_a^2}{3m_at_*}$, we show
\begin{align*}
	\Ecal_{\rm part}^--\Ecal_{\rm part}^{+}\sim_{\mathscr D_v}m_*\tau\alpha^2>0,
\end{align*}
where the limiting particle energies are defined in \eqref{eq:Epm}. Under the common charge scaling $e_a\mapsto\lambda e_a$ with fixed incoming data, the energy loss is of order $\lambda^6$, and its difference from the total radiated energy is $O(\lambda^8)$. This is consistent with the perturbative computation of electromagnetic impulses and radiated momentum through sixth order in the charges by Saketh, Vines, Steinhoff and Buonanno~\cite{saketh}. Our estimates apply to the global solutions constructed here at small finite coupling without assuming convergence of a perturbative expansion.

To quantify the effects of the different radiation-reaction terms, we also compare the solutions of the three retarded models in \eqref{eq:hmodels} with common incoming data. Theorem~\ref{thm:compare} establishes estimates for the differences of their acceleration remainders, trajectories and modified scattering maps in the norms \eqref{eq:weight}, \ref{def:comparison}.  For the outgoing velocities, Proposition~\ref{prop:velocitycomparison} improves these estimates by one further power of $\alpha$, which exhibits an additional cancellation of the derivative contribution to the \LL{} self-force (see also \eqref{eq:scatterintegral}).

We also compare the retarded dynamics with two conservative models, namely the Newtonian Coulomb--Kepler system $\mathrm K$ and the instantaneous relativistic Coulomb Hamiltonian $\mathrm H$. Theorem~\ref{thm:hamiltoncomparison} establishes an $O(\alpha)$ difference between the modified scattering maps of $\mathrm S$ and $\mathrm H$, and the leading term in \eqref{eq:SHimpulse} shows that this order is sharp for the outgoing velocities. For the deflection angle $\Theta$ in \eqref{eq:comparisonangle}, Corollaries~\ref{prop:weakdeflection} and~\ref{cor:SHangle} give, for all three retarded models,
\begin{equation*}
	\Theta_a^X=\frac{2e_1e_2}{Mv_{\rm rel}^-}+O_{\mathscr D_v}(\alpha^2),\quad
	\Theta_a^X-\Theta^{\mathrm H}=\frac{2e_1e_2}{t_*\Ecal_{\rm part}^-}+O_{\mathscr D_v}(\alpha^2).
\end{equation*}
Here $M=t_*p$ and $v_{\rm rel}^-$ are the incoming angular momentum magnitude and relativistic relative speed in \eqref{eq:scatteringparameters}, and $\Ecal_{\rm part}^-$ is the incoming particle energy in \eqref{eq:Epm}. Thus for sufficiently weak coupling, the instantaneous relativistic deflection $|\Theta^{\mathrm H}|$ is smaller than both the retarded deflection $|\Theta_a^X|$ and the Newtonian relative deflection $|\Theta^{\mathrm K}|$.

The perturbative computation of the relativistic electromagnetic impulse through second order in the charge product goes back to Westpfahl~\cite{westpfahl} and was extended to higher orders by Saketh, Vines, Steinhoff and Buonanno~\cite{saketh}. The conservative electromagnetic scattering angle has also been studied by Bini and Damour~\cite{biniDamour2025} using the effective one-body formalism. In Appendix~\ref{sec:seconddeflection}, we recover the first two perturbative coefficients directly from our global scattering solutions and establish a remainder estimate. For fixed masses, incoming data and nonzero charges, under the scaling $e_a\mapsto\lambda e_a$, with $e_1,e_2$ denoting the unscaled charges, Proposition~\ref{prop:seconddeflection} gives, for both particles and all three retarded models,
\begin{equation*}
	\Theta_a^X=\frac{2\lambda^2e_1e_2}{Mv_{\rm rel}^-}
	-\frac{\pi\lambda^4e_1^2e_2^2(m_1+m_2)}{2M^2\Ecal_{\rm part}^-}+O(\lambda^6).
\end{equation*}
We obtain this expansion by computing the first variation of the retarded Lorentz force and controlling its integrated remainder for the Synge model. The improved outgoing velocity estimates then transfer the two coefficients to the \LL{} models. These coefficients agree with the perturbative retarded calculation in \cite[Eqs.~(3.2) and~(3.7)]{saketh} and with the conservative electromagnetic scattering angle in \cite[Eqs.~(3.4) and~(6.9)]{biniDamour2025}, after accounting for the different angle conventions.

\subsection*{Organization of the paper}
Section~\ref{sec:prelim} gives the retarded-field identities, conditional asymptotics and geometric consequences. Section~\ref{sec:global} constructs the incoming solutions and global modified scattering maps. Section~\ref{app:energy} treats radiation and net particle energy loss. Section~\ref{sec:hierarchy} compares the retarded models, proves the leading deflection formula and compares Synge scattering with the instantaneous Hamiltonian.  Appendix~\ref{sec:keplercomparators} constructs the conservative scattering maps. Appendix~\ref{sec:seconddeflection} computes the second-order deflection for two finite masses.
\subsection*{AI disclosure}
These results were obtained by combining ideas of the author with ChatGPT Sol and Astra, and Claude Fable. The author takes full responsibility for the paper.

\subsection*{Notation}
\begin{convention}
Here and throughout, the index convention is
\begin{equation}\label{eq:indices}
	a,b\in\{1,2\},\quad b=3-a, \quad \max_a=\max_{a\in\{1,2\}},\quad \sum_a=\sum_{a=1}^{2}.
\end{equation}
We write $\iii:=\sqrt{-1}$ for the imaginary unit.
\end{convention}
\begin{notation}
	For nonnegative quantities $f,g$, $f\lesssim g$ means $f\le Cg$ for a constant $C$ depending only on the fixed parameters specified in the relevant section or proof (absolute if none are specified); $f\gtrsim g$ means $g\lesssim f$, and $f\sim g$ means both. 
	
	A subscript, for example $\lesssim_{\beta}$, allows dependence only on the indicated fixed parameters; the same convention applies to $\gtrsim$, $\sim$ and $O$. In a proof we use a declared fixed-parameter set $\mathscr D$; constants with that subscript are independent of all free variables of the estimate (in particular time and trial functions). 
	
	The notation $f=O_{\mathscr D}(g)$ means $|f|\lesssim_{\mathscr D}|g|$ in the stated limit, with the threshold allowed to depend on $\mathscr D$. 
\end{notation}

For any particle-indexed pair $q_1,q_2$, we write $\underline q=(q_1,q_2)$. All particle-indexed definitions use \eqref{eq:indices}. The following list is a reference to definitions, not an additional set of hypotheses.
{\small
	\begin{longtable}{@{}>{\raggedright\arraybackslash}p{.28\linewidth}>{\raggedright\arraybackslash}p{.65\linewidth}@{}}\toprule
		Symbol & Meaning and definition\\\midrule\endfirsthead\toprule Symbol & Meaning and definition (continued)\\\midrule\endhead
		$a,b$ & Particle indices, $a=1,2$, $b=3-a$; \eqref{eq:indices}.\\
		$t,t',s_a$ & Coordinate time, retarded coordinate time \eqref{eq:null}, proper time \eqref{eq:propertime}.\\
		$\xx_a,\ve_a,\ww_a,\jerk_a$ & Position, velocity, acceleration, jerk; \eqref{eq:vaj}.\\
		$m_a,e_a,m_*,\gamma_a$ & Mass, charge, minimum mass, Lorentz factor; \eqref{eq:kin}, \eqref{eq:gamma}.\\
		$\pp_a,\Ecal_a$ & Momentum and energy; \eqref{eq:ep}, \eqref{eq:asymenergymomentum}.\\
		$r,R_{ab},\nn_{ab},(1-\nn_{ab}\cdot\ve_b(t'))$ & Simultaneous distance, retarded distance, direction, light-cone denominator; \eqref{eq:r}, \eqref{eq:nullquant}, \eqref{eq:lw}.\\
		$\EE_b,\HH_b$ & Retarded electric and magnetic fields and their parts; \eqref{eq:lw}.\\
		$\Lcal,\Qcal$ & Vector mappings; \eqref{eq:L}, \eqref{eq:Q}.\\
        $\ff^{\rm ext}_a,\ff^{\rm self}_a$ & Lorentz force and \LL{} self-force in the momentum equation \eqref{eq:fullp}; \eqref{eq:Lacc}, \eqref{eq:LLforce}.\\
        $\ww_a^{{\rm self},X}$ & Self-acceleration in model $X\in\{\mathrm F,\mathrm V,\mathrm S\}$; \eqref{eq:hmodels}, \eqref{eq:models}.\\
		$\gamma_{12}^\pm,\CC_a^\pm,\bvec_a^\pm$ & Relative Lorentz factor, log coefficient, asymptotic offset; \eqref{eq:relgamma}, \eqref{eq:C}, \eqref{eq:asymdata}.\\
		$L_*(t)$ & Logarithmic weight; \eqref{eq:logweight}.\\
		$v,t_*,t_c$ & Incoming relative speed, impact parameter and free closest-approach time; \eqref{eq:impact}.\\
		$\alpha,\tau$ & Dimensionless interaction and \LL{} parameters; \eqref{eq:smallparams}.\\
		$\Omega_{\underline{h}},W,\eta_a$ & Global analytic strip, weight, physical acceleration remainder; \eqref{eq:strip}, \eqref{eq:weight}.\\
		$T_a,\zeta,\chi$ & Global time scale and analytic parameter, relative rapidity; \eqref{eq:timeparam}.\\
		$\Delta_{XY}$ & Uniform real-trajectory comparison norm; \eqref{eq:distmodels}.\\
        $\uu_a$ & Modified velocity in the integral identity; \eqref{eq:Ydef}.\\\bottomrule
	\end{longtable}
}

\section{Preliminary identities and estimates}\label{sec:prelim}

\subsection*{Light-cone constraint and derivatives of the retarded fields}
\begin{lemma}[Existence, uniqueness and estimates for the retarded time]
	\label{lem:retbounds}
	$\xx_1,\xx_2\in C^1(I;\mathbb R^3)$, where $I\subset\mathbb R$ is an interval. Assume that
	\begin{equation*}
		\max_{a=1,2}\sup_{t\in I}|\ve_a(t)|=\beta<1.
	\end{equation*}
	Fix $t\in I$ with $r(t)=|\xx_a(t)-\xx_b(t)|>0$ (recall \eqref{eq:r}). If $(-\infty,t]\subset I$, then the retarded time equation \eqref{eq:null},
	\begin{equation*}
		t-t'=|\xx_a(t)-\xx_b(t')|
	\end{equation*}
	admits a unique solution $t'=t'_{ab}(t)\in I$ with $t'<t$. On a finite history a root, if it exists, is also unique. More precisely, for $u_1,u_2\in I$ with $u_1<u_2\le t$, the function $f_t(u)=t-u-|\xx_a(t)-\xx_b(u)|$ satisfies \eqref{eq:ft} below. Whenever the root exists, the following hold for the retarded distance $R_{ab}=t-t'$ (recall \eqref{eq:nullquant}).
    \begin{enumerate}[(i)]
    	\item We have
    	\begin{equation}\label{eq:retbounds}
    		\frac{r(t)}{1+\beta}\le R_{ab} \le \frac{r(t)}{1-\beta}.
    	\end{equation}
    	\item If $t,t'\in\operatorname{int} I$, the retarded time $t'$ is locally a continuously differentiable function of $t$, and (recall \eqref{eq:nullquant})
    	\begin{equation}\label{eq:retderivative}
    		\frac{\dd t'}{\dd t}=\frac{1-\nn_{ab}\cdot\ve_a(t)}{1-\nn_{ab}\cdot\ve_b(t')},
    	\end{equation}
    	In particular,
    	\begin{equation}\label{eq:retderivativebounds}
    		\frac{1-\beta}{1+\beta}\le \frac{\dd t'}{\dd t}\le \frac{1+\beta}{1-\beta}.
    	\end{equation}
    \end{enumerate}
\end{lemma}

\begin{proof}
	For fixed $t\in I$, define $f_t:(-\infty,t]\cap I\to \R$
	\begin{equation*}
		f_t(u)=t-u-|\xx_a(t)-\xx_b(u)|.
	\end{equation*}
	For $u_1<u_2\le t$, the reverse triangle inequality and the uniform velocity bound yield
	\begin{align}\label{eq:ft}
		f_t(u_2)-f_t(u_1)\le -(u_2-u_1)+|\xx_b(u_2)-\xx_b(u_1)|
		\le -(1-\beta)(u_2-u_1)<0.
	\end{align}
	Thus $f_t$ is strictly decreasing. Furthermore, $f_t(t)=-r(t)<0$ and thus by the triangle inequality,
	\begin{align*}
		f_t(u) \ge t-u-r(t)-|\xx_b(t)-\xx_b(u)|
		\ge (1-\beta)(t-u)-r(t).
	\end{align*}
	If $(-\infty,t]\subset I$, it follows that $\lim_{u\to-\infty}f_t(u)=+\infty$. Existence and uniqueness of $t'<t$ therefore follow from continuity and strict monotonicity of $f_t$. Strict monotonicity also gives uniqueness on finite histories whenever the root exists.
	
	Since $	|\xx_b(t)-\xx_b(t')|\le\beta(t-t')=\beta R_{ab}$, the triangle inequality gives
	\begin{align*}
		r(t)=\abs{\xx_b(t)-\xx_a(t)}&\le \abs{\xx_b(t')-\xx_a(t)}+|\xx_b(t)-\xx_b(t')|\le(1+\beta)R_{ab},\\
		R_{ab}=\abs{\xx_b(t')-\xx_a(t)}&\le \abs{\xx_b(t)-\xx_a(t)}+|\xx_b(t)-\xx_b(t')|\le r(t)+\beta R_{ab}.
	\end{align*}
	Rearranging these inequalities yields
	\eqref{eq:retbounds}.
	
	For $t,t'\in\operatorname{int} I$, define $F:I^2\to\R$ by
	\begin{equation*}
		F(t,u)=t-u-|\xx_a(t)-\xx_b(u)|.
	\end{equation*}
	At the retarded time $t'$, we have $F(t,t')=0$ and by calculation (recall \eqref{eq:nullquant})
	\begin{align*}
		\partial_t F(t,t') =1-\nn_{ab}\cdot\ve_a(t),\quad
		\partial_u F(t,t') =-1+\nn_{ab}\cdot\ve_b(t').
	\end{align*}
	As $\partial_u F(t,t')\le -(1-\beta)<0$, the implicit function theorem implies that $t'$ is a continuously differentiable function of $t$, with
	\begin{equation*}
		\frac{\dd t'}{\dd t}=-\frac{\partial_t F(t,t')}{\partial_u F(t,t')}=\frac{1-\nn_{ab}\cdot\ve_a(t)}{1-\nn_{ab}\cdot\ve_b(t')}.
	\end{equation*}
	Finally, the uniform velocity bound yields \eqref{eq:retderivativebounds}.
\end{proof}

\begin{lemma}[Derivatives of the retarded fields]\label{lem:fieldderivatives}
	Assume the hypotheses of Lemma~\ref{lem:retbounds} with $\xx_a\in C^2(I;\R^3)$, $a=1,2$. For the identities involving $\jerk$ or $\dot{\EE}_b^r,\dot{\HH}_b^r$, assume additionally $\xx_a\in C^3(I;\R^3)$. Let $a,b\in\{1,2\}$, $a\ne b$, and let $t'=t'_{ab}(t)$ be the retarded time defined in \eqref{eq:null}, with both $t$ and $t'$ in the interior of $I$. For simplicity, throughout this lemma we write
	\begin{equation*}
		R=R_{ab}(t),\quad \nn=\nn_{ab}(t),\quad \ve=\ve_b(t'),\quad \ww=\ww_b(t'),\quad \jerk=\jerk_b(t').
	\end{equation*}
	A dot denotes the total derivative with respect to the receiving time $t$, as in \eqref{eq:fieldderivatives}. In particular, $\dot\ve=\frac{\dd}{\dd t}\ve_b(t'_{ab}(t))$ and $\dot\ww=\frac{\dd}{\dd t}\ww_b(t'_{ab}(t))$, not differentiation with respect to $t'$ alone. By \eqref{eq:retderivative}, the following identities hold.
	\begin{align}\label{eq:fieldkin}
		&\dot R=1-\frac{\dd t'}{\dd t},\quad \dot\nn=\frac{1}{R}\left(\ve_a(t)-\frac{\dd t'}{\dd t}\ve-\nn\dot R\right),\quad
		\dot\ve=\frac{\dd t'}{\dd t}\ww,\quad \dot\ww=\frac{\dd t'}{\dd t}\jerk,\\
		&\frac{\dd}{\dd t}(1-\nn\cdot\ve)=-\dot\nn\cdot\ve-\frac{\dd t'}{\dd t}\nn\cdot\ww,\nonumber
	\end{align}
	
	The derivatives of the velocity and radiation parts of the electric field defined in \eqref{eq:lw} are given by
	\begin{align}\label{eq:dotEv}
		\dot{\EE}_b^v=&\frac{e_b}{(1-\nn\cdot\ve)^3R^2}\bigg[-2\frac{\dd t'}{\dd t}(\ve\cdot\ww)(\nn-\ve)
		+(1-\ve\cdot\ve)\left(\dot\nn-\frac{\dd t'}{\dd t}\ww\right)\\
		&+(1-\ve\cdot\ve)(\nn-\ve)\left(3\frac{\dot\nn\cdot\ve+\frac{\dd t'}{\dd t}\nn\cdot\ww}{1-\nn\cdot\ve}-2\frac{\dot R}{R}\right)\bigg],\nonumber
	\end{align}
	\begin{align}\label{eq:dotEr}
		\dot{\EE}_b^r=&\frac{e_b}{(1-\nn\cdot\ve)^3R}\bigg[\dot\nn\times((\nn-\ve)\times\ww)
		+\nn\times\left(\left(\dot\nn-\frac{\dd t'}{\dd t}\ww\right)\times\ww\right)\\
		&+\left(3\frac{\dot\nn\cdot\ve+\frac{\dd t'}{\dd t}\nn\cdot\ww}{1-\nn\cdot\ve}-\frac{\dot R}{R}\right)\nn\times((\nn-\ve)\times\ww)\bigg]\nonumber\\
		&+\frac{e_b}{(1-\nn\cdot\ve)^3R}\frac{\dd t'}{\dd t}\nn\times((\nn-\ve)\times\jerk).\nonumber
	\end{align}
	In particular, the only summand of $\dot{\EE}_b$ depending explicitly on the retarded jerk $\jerk_b(t')$ is the last term.
	The corresponding derivatives of the magnetic fields are
	\begin{equation}\label{eq:dotH}
		\dot{\HH}_b^v=\dot\nn\times\EE_b^v+\nn\times\dot{\EE}_b^v,\quad \dot{\HH}_b^r=\dot\nn\times\EE_b^r+\nn\times\dot{\EE}_b^r.
	\end{equation}
\end{lemma}

\begin{proof}
	Differentiating the identities $R=t-t'$ and $R\nn=\xx_a(t)-\xx_b(t')$ with respect to $t$, we obtain
	\begin{equation*}
		\dot R=1-\frac{\dd t'}{\dd t},\quad \dot R\nn+R\dot\nn=\ve_a(t)-\frac{\dd t'}{\dd t}\ve.
	\end{equation*}
	The first two identities of \eqref{eq:fieldkin} follow immediately. Since $\ve=\ve_b(t'_{ab}(t))$ and $\ww=\ww_b(t'_{ab}(t))$, the chain rule gives the next two identities. Consequently,
	\begin{equation*}
		\frac{\dd}{\dd t}(1-\nn\cdot\ve)=-\dot\nn\cdot\ve-\nn\cdot\dot\ve=-\dot\nn\cdot\ve-\frac{\dd t'}{\dd t}\nn\cdot\ww.
	\end{equation*}
	This proves \eqref{eq:fieldkin}.
	
	By the velocity field formula and the radiation field formula in \eqref{eq:lw}, using \eqref{eq:fieldkin}, we have \eqref{eq:dotEv} and \eqref{eq:dotEr}. \eqref{eq:dotH} then follows. 
\end{proof}

\subsection*{Pointwise bounds for the hierarchy}
In \eqref{eq:models}, only the self-acceleration $\ww_a^{{\rm self},X}$ in \eqref{eq:hmodels} depends explicitly on $X$ at a fixed trajectory. We first estimate the differences of these self-accelerations.
\begin{lemma}[Pointwise hierarchy estimates]\label{lem:pointwise}
Let the hypotheses of Lemma~\ref{lem:fieldderivatives} hold with $\{a,b\}=\{1,2\}$. Write $R=R_{ab}$ and $t'=t'_{ab}(t)$. Then
\begin{align}
 |\EE_b^v|+|\HH_b^v|&\lesssim_\beta |e_b|R^{-2},\label{eq:fieldboundv}\\
 |\EE_b^r|+|\HH_b^r|&\lesssim_\beta |e_b||\ww_b(t')|R^{-1}.\label{eq:fieldboundr}
\end{align}
If $\xx_a\in C^2(I;\R^3)$, $a=1,2$, then
\begin{equation}\label{eq:fielddotboundv}
 |\dot\EE_b^v|+|\dot\HH_b^v|\lesssim_\beta |e_b|(R^{-3}+|\ww_b(t')|R^{-2}).
\end{equation}
If $\xx_a\in C^3(I;\R^3)$, $a=1,2$, then
\begin{equation}\label{eq:fielddotboundr}
 |\dot\EE_b^r|+|\dot\HH_b^r|\lesssim_\beta |e_b|(|\jerk_b(t')|R^{-1}+|\ww_b(t')|R^{-2}+|\ww_b(t')|^2R^{-1}).
\end{equation} Under the $C^3$ assumption, at a fixed trajectory the difference of the full ($X=\rm F$) and velocity-field-reduced self-accelerations  ($X=\rm V$) in \eqref{eq:models} is
\begin{align}\label{eq:diff}
 \ww_a^{{\rm self},\mathrm{F}}-\ww_a^{{\rm self},\mathrm{V}}=\frac{2e_a^3}{3m_a^2}\Lcal(\ve_a;\dot{\EE}_b^r,\dot{\HH}_b^r)+\frac{2e_a^4}{3m_a^3\gamma_a}\left[\Qcal(\ve_a;\EE_b,\HH_b)-\Qcal(\ve_a;\EE_b^v,\HH_b^v)\right],
\end{align}
whose norm is bounded by
\begin{align}\label{eq:error}
 \abs{\ww_a^{{\rm self},\mathrm{F}}-\ww_a^{{\rm self},\mathrm{V}}}&\lesssim_\beta\frac{2e_a^2}{3m_a}\bigg[\frac{|e_1e_2|}{m_a}\left(\frac{|\jerk_b(t')|}{R}+\frac{|\ww_b(t')|}{R^2}+\frac{|\ww_b(t')|^2}{R}\right)\nonumber\\
 &\quad+\frac{|e_1e_2|^2}{m_a^2}\left(\frac{|\ww_b(t')|}{R^3}+\frac{|\ww_b(t')|^2}{R^2}\right)\bigg].
\end{align}
Under the $C^2$ assumption, the reduced self-acceleration satisfies
\begin{align}\label{eq:reducedbound}
 |\ww_a^{{\rm self},\mathrm{V}}|&\lesssim_\beta\frac{2e_a^2}{3m_a}\left[\frac{|e_1e_2|}{m_a}\left(R^{-3}+|\ww_b(t')|R^{-2}\right)+\frac{|e_1e_2|^2}{m_a^2}R^{-4}\right].
\end{align}
\end{lemma}
\begin{proof}
By \eqref{eq:hmodels} and \eqref{eq:models}, the velocity-field terms cancel in the derivative contribution by linearity of $\Lcal$ in its field arguments. This gives \eqref{eq:diff}. By Lemma~\ref{lem:retbounds}, $1-\nn_{ab}\cdot\ve_b(t')\ge1-\beta$ and $\dd t'/\dd t\lesssim_\beta1$. By \eqref{eq:fieldkin}, $|\dot R|\lesssim_\beta1$ and $|\dot\nn|\lesssim_\beta R^{-1}$. Inserting these in \eqref{eq:dotEv}--\eqref{eq:dotH} gives \eqref{eq:fielddotboundv} and \eqref{eq:fielddotboundr} under the respective regularity assumptions. The estimates \eqref{eq:fieldboundv} and \eqref{eq:fieldboundr} follow directly from \eqref{eq:lw}. Expanding the quadratic difference by \eqref{eq:Q} gives the mixed and radiation-square contributions in \eqref{eq:error}. The velocity-field square gives \eqref{eq:reducedbound}.
\end{proof}

\begin{remark}\label{rem:monomials}
	For use in the estimates below, write $R=R_{ab}$ and $\nn=\nn_{ab}$. Grouping the physical coefficients of the terms in \eqref{eq:models}, the coordinate-time right-hand sides of the three models are sums of the following monomials with bounded coefficients in $\nn,\ve_a,\ve_b,(1-\nn\cdot\ve_b)^{-1}$ and the Lorentz factors:
	\begin{equation}\label{eq:monomials}
		\begin{array}{c|c|c|c}
			\text{Prefactor}&\mathrm S&\mathrm V&\mathrm F\\\hline
			e_1e_2/m_a
			&R^{-2},\ \ww_b R^{-1}
			&\text{same as S}
			&\text{same as S}\\
			\frac{2e_a^2e_1e_2}{3m_a^2}
			&-
			&R^{-3},\ \ww_b R^{-2}
			&\text{terms in V},\ \ww_b^2 R^{-1},\ \jerk_b R^{-1}\\
			\frac{2e_a^2e_1^2e_2^2}{3m_a^3}
			&-
			&R^{-4}
			&\text{terms in V},\ \ww_b R^{-3},\ \ww_b^2 R^{-2}
		\end{array}
	\end{equation}
	Here $\ve_b,\ww_b,\jerk_b$ are evaluated at $t'_{ab}$, and quadratic expressions in $\ww_b$ denote bilinear contractions. The first row follows from \eqref{eq:lw} and \eqref{eq:L}, the second from \eqref{eq:fieldkin} and \eqref{eq:dotEv}--\eqref{eq:dotH}, and the third from \eqref{eq:Q}. The distinction between the three models follows from \eqref{eq:hmodels}.
\end{remark}

\subsection*{Asymptotic expansion and scattering data}\label{sec:data}
We prove Proposition~\ref{prop:conditional}, used in Theorem \ref{thm:global}, directly from real-variable decay hypotheses. The asymptotic coefficient and logarithmic scale are defined in \eqref{eq:C} and \eqref{eq:logweight}.

\begin{lemma}[Field of a uniformly moving source]\label{lem:uniform}
	Suppose particle $b$ has constant velocity $\ve_b$, $|\ve_b|<1$, and $r(t)>0$ as in \eqref{eq:r}, for $\{a,b\}=\{1,2\}$. If the retarded root in \eqref{eq:null} exists, the fields in \eqref{eq:lw} are
	\begin{equation}\label{eq:uniform}
		\EE_b=\frac{e_b(1-|\ve_b|^2)(\xx_a(t)-\xx_b(t))}{\big(|\xx_a(t)-\xx_b(t)|^2-|\ve_b\times(\xx_a(t)-\xx_b(t))|^2\big)^{3/2}},\quad \HH_b=\ve_b\times\EE_b.
	\end{equation}
\end{lemma}
\begin{proof}
	For a source with constant velocity, \eqref{eq:nullquant} gives $\xx_a(t)-\xx_b(t)=R_{ab}(\nn_{ab}-\ve_b)$. Consequently,
	\begin{equation*}
		|\xx_a(t)-\xx_b(t)|^2-|\ve_b\times(\xx_a(t)-\xx_b(t))|^2=R_{ab}^2(1-\nn_{ab}\cdot\ve_b)^2.
	\end{equation*}
	Since $\ww_b=0$, \eqref{eq:lw} gives $\EE_b=\EE_b^v$ and $\HH_b=\HH_b^v$. Substituting these identities into \eqref{eq:lw} yields the formula for $\EE_b$. The magnetic identity follows from $\nn_{ab}\times(\nn_{ab}-\ve_b)=\ve_b\times(\nn_{ab}-\ve_b)$.
\end{proof}

\begin{notation}
	We fix $t_*>0$ to be a reference time (see \eqref{eq:impact} and \ref{ass:nonzeroimpact}) making the logarithm dimensionless, and put
	\begin{equation}\label{eq:logweight}
		L_*(t)=1+\log(1+|t|/t_*).
	\end{equation}
\end{notation}
\begin{proposition}[Conditional scattering asymptotics]\label{prop:conditional}
	Fix $X\in\{\mathrm F,\mathrm V,\mathrm S\}$, $m_a>0$, $e_a\ne0$, $a=1,2$, and constants $0<\beta<1$, $c_r>0$, $a_0>0$ and $T_0>0$. Consider either of the following two cases:
	\begin{enumerate}[(i)]
		\item (Incoming case.) The trajectories $\xx_a\in C^2((-\infty,-T_0];\R^3)$, $a=1,2$, satisfy \eqref{eq:models} for all $t\le -T_0$.
		\item (Outgoing case.) There exists $t_h<T_0$ such that the trajectories $\xx_a\in C^2([t_h,\infty);\R^3)$, $a=1,2$, satisfy \eqref{eq:models} for all $t\ge T_0$, and the corresponding retarded times satisfy $t'_{ab}(t)\ge t_h$ for all $t\ge T_0$, $a,b\in\{1,2\}$, $a\ne b$.
	\end{enumerate}
	Let $I$ denote the interval of definition of $\xx_a$ in case (i) or (ii). If $X=\mathrm F$, assume additionally $\xx_a\in C^3(I;\R^3)$, $a=1,2$. Suppose that $\max_{a=1,2}|\ve_a(t)|\le\beta$ throughout $I$ and that
	\begin{equation}\label{eq:scatteringassumptions}
		r(t)\ge c_r|t|,\quad |\ww_a(t)|\le a_0|t|^{-2},\quad a=1,2,
	\end{equation}
	for all $\pm t\ge T_0$, where $-$ corresponds to (i) and $+$ to (ii). If $X=\mathrm F$, assume additionally that there exists $b_0>0$ such that
	\begin{equation}\label{eq:jerkassumption}
		|\jerk_a(t)|\le b_0|t|^{-2},\quad a=1,2,
	\end{equation}
	for all $\pm t\ge T_0$. Then the limits
	\begin{equation*}
	\ve_a^\pm=\lim_{t\to\pm\infty}\ve_a(t),\quad a=1,2,
	\end{equation*}
	exist, with $|\ve_a^\pm|\le\beta$ and $|\ve_1^\pm-\ve_2^\pm|\ge c_r$. 
	
	Define the corresponding Lorentz factors by
	\begin{equation}\label{eq:relgamma}
			\gamma_a^\pm:=(1-|\ve_a^\pm|^2)^{-1/2},\quad
			\gamma_{12}^\pm:=\gamma_1^\pm\gamma_2^\pm(1-\ve_1^\pm\cdot\ve_2^\pm)>1.
	\end{equation}
    and the logarithmic coefficients by
	\begin{equation}\label{eq:C}
		\CC_a^\pm:=\frac{e_1e_2\gamma_b^\pm(\ve_a^\pm-\ve_b^\pm)}{m_a((\gamma_{12}^\pm)^2-1)^{3/2}}.
	\end{equation}
    Then there exist $\bvec_a^\pm\in\R^3$, $a=1,2$, and constants $K>0$ and $T_1\ge T_0$ such that, for all $\pm t\ge T_1$,
	\begin{align}
		|\ww_a(t)\mp\CC_a^\pm/t^2|&\le K|t|^{-3}L_*(t),\label{eq:adecay}\\
		|\ve_a(t)-\ve_a^\pm\pm\CC_a^\pm/t|&\le K|t|^{-2}L_*(t),\label{eq:vdecay}\\
		|\xx_a(t)-\ve_a^\pm t\pm\CC_a^\pm\log(|t|/t_*)-\bvec_a^\pm|&\le K|t|^{-1}L_*(t).\label{eq:scat}
	\end{align}
	In particular, the asymptotic data at the corresponding end are given by
	\begin{equation}\label{eq:asymdata}
		\begin{aligned}
			\ve_a^\pm&=\lim_{t\to\pm\infty}\ve_a(t),\\
			\bvec_a^\pm&=\lim_{t\to\pm\infty}\left(\xx_a(t)-\ve_a^\pm t\pm\CC_a^\pm\log(|t|/t_*)\right).
		\end{aligned}
	\end{equation}
	The constants $K$ and $T_1$ may depend on $m_a$, $e_a$, $\beta$, $c_r$, $a_0$, $T_0$, $t_*$, $b_0$ when $X=\mathrm F$, the limiting velocities $\ve_a^\pm$ and the positions $\xx_a(\pm T_0)$, $a=1,2$, but are independent of $t$.
\end{proposition}

\begin{proof}
	Throughout the proof, $\mathscr D$ denotes the collection of fixed parameters and data specified in the statement. All particle indices satisfy \eqref{eq:indices}. We will also use the \emph{relative Lorentz factor}
	\begin{equation}\label{eq:gamma12}
		\gamma_{12}(t)=\gamma_1(t)\gamma_2(t)(1-\ve_1(t)\cdot\ve_2(t))=\frac{1-\ve_1(t)\cdot\ve_2(t)}{(1-\abs{\ve_1(t)}^2)^{1/2}(1-\abs{\ve_2(t)}^2)^{1/2}}.
	\end{equation}
	
	By \eqref{eq:scatteringassumptions}, $\int_{\pm t\ge T_0}|\ww_a(t)|\,\dd t<\infty$, so $\ve_a^\pm$ exists. Integrating once and then twice gives
	\begin{equation}\label{eq:preliminaryposition}
		|\ve_a(t)-\ve_a^\pm|\lesssim_{\mathscr D}|t|^{-1},\quad 
		|\xx_a(t)-\ve_a^\pm t|\lesssim_{\mathscr D}L_*(t).
	\end{equation}	
	By \eqref{eq:preliminaryposition}, $r(t)/|t|\to|\ve_1^\pm-\ve_2^\pm|\ge c_r$ by \eqref{eq:scatteringassumptions}. In particular $r(t)\sim_{\mathscr D}|t|$. Thus by \eqref{eq:retbounds},
	\begin{equation}\label{eq:Rt}
		R_{ab}(t)\sim_{\mathscr D}|t|.
	\end{equation}
	Moreover, integrating \eqref{eq:retderivativebounds} from $t=\pm T_0$ and using \eqref{eq:retbounds} there gives $t'_{ab}(t)\to\pm\infty$ as $t\to\pm\infty$ and 
	\begin{equation*}
		|t'_{ab}(t)|\sim_{\mathscr D}|t|.
	\end{equation*}
	
	 By \eqref{eq:null}, for the limiting free trajectories $\xx^{\pm}_a(t)=\ve_a^\pm t$, $a=1,2$, the corresponding retarded time has the form $\varrho_{ab}^\pm t$ for a constant $\varrho_{ab}^\pm>0$, where $\varrho_{ab}^\pm>0$ satisfies
	 \begin{equation*}
	 	t-\varrho_{ab}^\pm t=|\ve_a^\pm t-\ve_b^\pm\varrho_{ab}^\pm t|.
	 \end{equation*}
	 Using \eqref{eq:relgamma} and selecting the root satisfying $\varrho_{ab}^\pm t<t$, we obtain
	 \begin{equation}\label{eq:varrhoij}
	 	\varrho_{ab}^\pm=\frac{\gamma_b^\pm}{\gamma_a^\pm}\left(\gamma_{12}^\pm\mp\sqrt{(\gamma_{12}^\pm)^2-1}\right),
	 \end{equation}
	 with $0<\varrho_{ab}^+<1<\varrho_{ab}^-$.
Thus by \eqref{eq:ft}
	\begin{align*}
		&(1-\beta)|t'_{ab}(t)-\varrho_{ab}^\pm t|\\
		\le&\left||t-\varrho_{ab}^\pm t|-|\xx_a(t)-\xx_b(\varrho_{ab}^\pm t)|\right|=\left||\ve_a^\pm t-\ve_b^\pm\varrho_{ab}^\pm t|-|\xx_a(t)-\xx_b(\varrho_{ab}^\pm t)|\right|\\
		\le&|\xx_a(t)-\ve_a^\pm t|+|\xx_b(\varrho_{ab}^\pm t)-\ve_b^\pm\varrho_{ab}^\pm t|\lesssim_{\mathscr D}L_*(t),
	\end{align*}
	where the last inequality follows from \eqref{eq:preliminaryposition} and $\varrho_{ab}^\pm>0$. Hence
	\begin{equation}\label{eq:retardedasymptotics}
		|t'_{ab}(t)-\varrho_{ab}^\pm t|\lesssim_{\mathscr D}L_*(t).
	\end{equation}
	Let $\EE_{b,\pm}^v,\HH_{b,\pm}^v$ denote the fields generated by $\xx_b^\pm(t)=\ve_b^\pm t$ and evaluated along $\xx_a^\pm(t)=\ve_a^\pm t$. Let $R^\pm=(1-\varrho_{ab}^\pm)t$ and $\nn^\pm=(\ve_a^\pm-\varrho_{ab}^\pm\ve_b^\pm)t/R^\pm$. By \eqref{eq:Rt}, $R_{ab}\sim_{\mathscr D}R^\pm\sim_{\mathscr D}|t|$. Thus \eqref{eq:fieldboundv} gives
\begin{equation}\label{eq:velocityfieldbound}
 |\EE_b^v|+|\HH_b^v|+|\EE_{b,\pm}^v|+|\HH_{b,\pm}^v|\lesssim_{\mathscr D}|t|^{-2}.
\end{equation}
By \eqref{eq:retardedasymptotics}, $|R_{ab}-R^\pm|\lesssim_{\mathscr D}L_*(t)$, and by \eqref{eq:nullquant} and \eqref{eq:preliminaryposition}, $|R_{ab}\nn_{ab}-R^\pm\nn^\pm|\lesssim_{\mathscr D}L_*(t)$. Consequently,
\begin{equation*}
 |R_{ab}^{-2}-(R^\pm)^{-2}|\lesssim_{\mathscr D}|t|^{-3}L_*(t),\quad |\nn_{ab}-\nn^\pm|\lesssim_{\mathscr D}|t|^{-1}L_*(t).
\end{equation*}
Also $|\ve_b(t')-\ve_b^\pm|\lesssim_{\mathscr D}|t|^{-1}$ by \eqref{eq:preliminaryposition} and $|t'|\sim_{\mathscr D}|t|$. The coefficient of $e_b R_{ab}^{-2}$ in $\EE_b^v$ in \eqref{eq:lw} is bounded and Lipschitz for $|\nn_{ab}|=1$, $|\ve_b(t')|\le\beta$, with constant depending only on $\beta$. Applying these estimates to \eqref{eq:lw},
\begin{equation}\label{eq:preliminaryF}
 |\EE_{b,\pm}^v-\EE_b^v|+|\HH_{b,\pm}^v-\HH_b^v|\lesssim_{\mathscr D}|t|^{-3}L_*(t).
\end{equation}

We next compute the leading term of the acceleration as $t\to\pm\infty$. By Lemma~\ref{lem:uniform}, fields $\EE_{b,\pm}^v$ and $\HH_{b,\pm}^v$ are given by \eqref{eq:uniform}. Using the definitions \eqref{eq:relgamma} and \eqref{eq:gamma12}
we obtain, for $\pm t>0$,
\begin{equation}\label{eq:leadingelectric}
	\EE_{b,\pm}^v=\pm\frac{e_b(\gamma_a^\pm)^3\gamma_b^\pm(\ve_a^\pm-\ve_b^\pm)}{((\gamma_{12}^\pm)^2-1)^{3/2}t^2}.
\end{equation}
Since $\HH_{b,\pm}^v=\ve_b^\pm\times\EE_{b,\pm}^v$ and $\EE_{b,\pm}^v$ is parallel to $\ve_a^\pm-\ve_b^\pm$, the definition of $\Lcal$ gives
\begin{align*}
	\Lcal(\ve_a^\pm;\EE_{b,\pm}^v,\HH_{b,\pm}^v)&=\EE_{b,\pm}^v+\ve_a^\pm\times(\ve_b^\pm\times\EE_{b,\pm}^v)-(\ve_a^\pm\cdot\EE_{b,\pm}^v)\ve_a^\pm\\
	&=(1-\ve_a^\pm\cdot\ve_b^\pm)\EE_{b,\pm}^v-(\ve_a^\pm\cdot\EE_{b,\pm}^v)(\ve_a^\pm-\ve_b^\pm)\\
	&=(1-|\ve_a^\pm|^2)\EE_{b,\pm}^v=(\gamma_a^\pm)^{-2}\EE_{b,\pm}^v.
\end{align*}
Substituting \eqref{eq:leadingelectric} into the Lorentz contribution \eqref{eq:L} associated with the limiting free trajectories, we obtain by \eqref{eq:C}
\begin{align}\label{eq:freelorentz}
	\frac{e_a}{m_a\gamma_a^\pm}\Lcal(\ve_a^\pm;\EE_{b,\pm}^v,\HH_{b,\pm}^v)&=\pm\frac{e_1e_2\gamma_b^\pm(\ve_a^\pm-\ve_b^\pm)}{m_a((\gamma_{12}^\pm)^2-1)^{3/2}t^2}=\pm\frac{\CC_a^\pm}{t^2}.
\end{align}
Consequently, by \eqref{eq:L}, \eqref{eq:gamma}, \eqref{eq:freelorentz}, \eqref{eq:preliminaryposition}, \eqref{eq:preliminaryF} and \eqref{eq:velocityfieldbound}
\begin{equation}\label{eq:leadinglorentz}
	\left|\frac{e_a}{m_a\gamma_a(t)}\Lcal(\ve_a(t);\EE_b^v,\HH_b^v)\mp\frac{\CC_a^\pm}{t^2}\right|\lesssim_{\mathscr D}|t|^{-3}L_*(t).
\end{equation}
	
By \eqref{eq:scatteringassumptions}, \eqref{eq:Rt} and \eqref{eq:fieldboundr}, $|\EE_b^r|+|\HH_b^r|\lesssim_{\mathscr D}|t|^{-3}$. By \eqref{eq:reducedbound}, $|\ww_a^{{\rm self},\mathrm{V}}|\lesssim_{\mathscr D}|t|^{-3}$, whereas $\ww_a^{{\rm self},\mathrm{S}}=0$ by \eqref{eq:hmodels}. For $X=\mathrm F$, using additionally \eqref{eq:jerkassumption} in \eqref{eq:error} gives
\begin{equation*}
 |\ww_a^{{\rm self},\mathrm{F}}-\ww_a^{{\rm self},\mathrm{V}}|\lesssim_{\mathscr D}|t|^{-3}.
\end{equation*}
Hence \eqref{eq:models}, \eqref{eq:L} and \eqref{eq:leadinglorentz} give \eqref{eq:adecay} for all $X\in\{\mathrm F,\mathrm V,\mathrm S\}$. 
	Integrating \eqref{eq:adecay} from the corresponding infinite end and using
	\begin{equation*}
	\int_{|t|}^{\infty}u^{-3}L_*(u)\,\dd u\lesssim |t|^{-2}L_*(t)
	\end{equation*}
	gives \eqref{eq:vdecay}. Finally, we have
	\begin{equation*}
		\frac{\dd}{\dd t}\left(\xx_a(t)-\ve_a^\pm t\pm\CC_a^\pm\log(|t|/t_*)\right)=\ve_a(t)-\ve_a^\pm\pm\CC_a^\pm/t.
	\end{equation*}
	\eqref{eq:vdecay} and 
	\begin{equation*}
		\int_{|t|}^{\infty}u^{-2}L_*(u)\,\dd u\lesssim |t|^{-1}L_*(t),
	\end{equation*}
	implies the existence of the limit $\bvec_a^\pm$ in \eqref{eq:asymdata} and \eqref{eq:scat}. 
\end{proof}

\begin{notation}
	For trajectories satisfying the conclusions of Proposition~\ref{prop:conditional}, we denote the asymptotic energies and momenta by
	\begin{equation}\label{eq:asymenergymomentum}
		\Ecal_a^\pm=m_a\gamma_a^\pm,\quad \pp_a^\pm=m_a\gamma_a^\pm\ve_a^\pm,\quad a=1,2,
	\end{equation}
	where $\gamma_a^\pm$ is defined in \eqref{eq:relgamma}. The limiting particle energies are
	\begin{equation}\label{eq:Epm}
		\Ecal_{\rm part}^{\pm}:=\sum_{a=1}^2\Ecal_a^{\pm}=\lim_{t\to\pm\infty}\Ecal_{\rm part}(t),
	\end{equation}
	where $\Ecal_{\rm part}$ is defined in \eqref{eq:ep}. 
\end{notation}

\begin{remark}[Dependence on the reference time]
	The reference time $t_*$ in Proposition~\ref{prop:conditional} is not a dynamical parameter. Replacing $t_*$ by $\widetilde t_*>0$ changes the asymptotic offsets according to
	\begin{equation*}
	\widetilde{\bvec}_a^\pm=\bvec_a^\pm\mp\CC_a^\pm\log(\widetilde t_*/t_*),\quad a=1,2,
	\end{equation*}
	and leaves the trajectories unchanged. In the inverse scattering problem, the incoming data $(\ve_a^-,\bvec_a^-)_{a=1,2}$ are prescribed rather than obtained as limits of an existing solution.
\end{remark}

\subsection*{Geometric corollaries}
In the following corollaries, $\mathscr D$ denotes the fixed parameters and data of Proposition~\ref{prop:conditional}, together with any additional fixed parameters specified in the corresponding statement.

\begin{corollary}[Spatial proper-time expansion]\label{prop:cov}
	Assume the hypotheses of Proposition~\ref{prop:conditional} at one scattering end. Fix an origin for proper time $s_a$ as in \eqref{eq:propertime} and a reference proper-time scale $s_*>0$. For $a=1,2$, define (recall \eqref{eq:relgamma} and \eqref{eq:C})
	\begin{equation}\label{eq:propercoeff}
		\CC_{a,s}^{\pm}=\CC_a^\pm+(\gamma_a^\pm)^2\ve_a^\pm(\ve_a^\pm\cdot\CC_a^\pm).
	\end{equation}
	Then there exist $\bvec_{a,s}^\pm\in\R^3$ and constant $S_1>0$, depending only on the fixed data in Proposition~\ref{prop:conditional}, the proper-time origin and $s_*$, such that, for $a=1,2$ and $\pm s_a\ge S_1$,
	\begin{equation}\label{eq:cov}
		\left|\xx_a(t(s_a))-\gamma_a^\pm\ve_a^\pm s_a\pm\CC_{a,s}^\pm\log(|s_a|/s_*)-\bvec_{a,s}^\pm\right| \lesssim |s_a|^{-1}(1+\log(1+|s_a|/s_*)).
	\end{equation}
\end{corollary}
\begin{proof}
	By \eqref{eq:vdecay} and Taylor expansion of $\gamma_a^{-1}=\sqrt{1-|\ve_a|^2}$ about $\ve_a^\pm$, using the subluminal bound in Proposition~\ref{prop:conditional}, we have
\begin{align*}
	\frac{\dd s_a}{\dd t}&=\sqrt{1-|\ve_a(t)|^2}=\frac{1}{\gamma_a^\pm}\pm\frac{\gamma_a^\pm(\ve_a^\pm\cdot\CC_a^\pm)}{t}+O(|t|^{-2}L_*(t)).
\end{align*}
	Integrating, with the fixed proper-time origin, gives for some scalar constant
	\begin{equation*}
		s_a=\frac{t}{\gamma_a^\pm}\pm\gamma_a^\pm(\ve_a^\pm\cdot\CC_a^\pm)\log(|t|/t_*)+\mathrm{const}+O(|t|^{-1}L_*(t)).
	\end{equation*}
Thus
	\begin{align*}
		t=\gamma_a^\pm s_a\mp(\gamma_a^\pm)^2(\ve_a^\pm\cdot\CC_a^\pm)\log(|s_a|/s_*)+\mathrm{const}+O(|s_a|^{-1}(1+\log(1+|s_a|/s_*))).
	\end{align*}
	Substitution into \eqref{eq:scat}, with the constants absorbed into $\bvec_{a,s}^\pm$, yields the logarithmic coefficient \eqref{eq:propercoeff} and the remainder in \eqref{eq:cov}.
\end{proof}

\begin{definition}[Spatial asymptote]\label{def:spatialasymptote}
	An affine line $\ell_a^\pm\subset\R^3$ is called a spatial asymptote of the trajectory $\xx_a$ at the corresponding scattering end if
	\begin{equation*}
		\lim_{t\to\pm\infty}\operatorname{dist}(\xx_a(t),\ell_a^\pm)=0.
	\end{equation*}
\end{definition}

\begin{corollary}[Spatial asymptotes and common logarithmic time shift]\label{prop:spatial}
	Under the hypotheses of Proposition~\ref{prop:conditional}, at the scattering end the following statements hold.
	\begin{enumerate}[(i)]
		\item If $\ve_a^\pm\ne0$, a spatial asymptote exists if and only if $\CC_a^\pm$ is parallel to $\ve_a^\pm$. In this case it is unique and given by
		\begin{equation*}
			\ell_a^\pm=\bvec_a^\pm+\operatorname{span}\{\ve_a^\pm\}.
		\end{equation*}
		For $e_1e_2\ne0$, this condition is equivalent to the collinearity of $\ve_1^\pm$ and $\ve_2^\pm$. Otherwise, the displacement normal to $\ve_a^\pm$ grows logarithmically.
		\item If $\ve_a^\pm=0$ and $\CC_a^\pm\ne0$, the spatial asymptote is uniquely given by
		\begin{equation*}
			\ell_a^\pm=\bvec_a^\pm+\operatorname{span}\{\CC_a^\pm\}.
		\end{equation*}
		If $\ve_a^\pm=\CC_a^\pm=0$, every affine line through $\bvec_a^\pm$ is a spatial asymptote.
		\item In the centre-of-momentum (CM) frame of the chosen scattering end, characterized by $\pp_1^\pm+\pp_2^\pm=0$, both particles admit spatial asymptotes and the vectors $\CC_a^\pm$ are proportional to $\ve_a^\pm$ with the same scalar factor. Consequently, the logarithmic term in \eqref{eq:scat} is a common scalar time shift. The incoming and outgoing CM frames need not coincide for the retarded models.
	\end{enumerate}
\end{corollary}
\begin{proof}
	Suppose first $\ve_a^\pm\ne0$. By \eqref{eq:scat}, any line asymptote must have direction $\ve_a^\pm$, since the leading term is linear in $t$. The displacement orthogonal to this direction is the sum of a constant, the orthogonal projection of $\mp\CC_a^\pm\log(|t|/t_*)$ and an error $O_{\mathscr D}(|t|^{-1}L_*(t))$. Thus it tends to a finite limit exactly when $\CC_a^\pm$ is parallel to $\ve_a^\pm$; in that case $\bvec_a^\pm+\R\ve_a^\pm$ is a line asymptote. By \eqref{eq:C} and $e_1e_2\ne0$, this is equivalent to collinearity of $\ve_a^\pm$ and $\ve_b^\pm$. If $\ve_a^\pm=0$, then $\CC_a^\pm\ne0$ by the distinctness of the limiting velocities and $e_1e_2\ne0$, and \eqref{eq:scat} gives the asymptote $\bvec_a^\pm+\R\CC_a^\pm$.
	
	In the CM frame of the chosen end, write $p=|\pp_1^\pm|=|\pp_2^\pm|>0$. Then $m_a\gamma_a^\pm|\ve_a^\pm|=p$ and the velocities are antiparallel. Hence
	\begin{align*}
		\ve_a^\pm-\ve_b^\pm&=\frac{|\ve_1^\pm|+|\ve_2^\pm|}{|\ve_a^\pm|}\ve_a^\pm,\\
		\CC_a^\pm&=\frac{e_1e_2\gamma_a^\pm\gamma_b^\pm(|\ve_1^\pm|+|\ve_2^\pm|)}{p((\gamma_{12}^\pm)^2-1)^{3/2}}\ve_a^\pm.
	\end{align*}
	The scalar factor is independent of $a$. Substituting into \eqref{eq:scat} gives the common logarithmic time shift.
\end{proof}

\begin{corollary}[Energy-centroid cancellation]\label{prop:centroid}
	Assume the hypotheses of Proposition~\ref{prop:conditional} in a fixed inertial frame. Recalling the particle energy $\Ecal_{\rm part}$ in \eqref{eq:ep}, define
	\begin{equation}\label{eq:centroiddef}
		\XX_c(t)=\frac{\Ecal_1(t)\xx_1(t)+\Ecal_2(t)\xx_2(t)}{\Ecal_{\rm part}(t)}.
	\end{equation}
	Then the following identity holds and there exist $\XX_c^\pm\in\R^3$, $T_1>0$, depending only on the fixed data in Proposition~\ref{prop:conditional}, such that for $\pm t\ge T_1$,
	\begin{equation}\label{eq:cancel}
		\sum_{a=1}^{2}\Ecal_a^\pm\CC_a^\pm=0,\quad \left|\XX_c(t)-\frac{\pp_1^\pm+\pp_2^\pm}{\Ecal_1^\pm+\Ecal_2^\pm}t-\XX_c^\pm\right|\lesssim |t|^{-1}L_*(t).
	\end{equation}
\end{corollary}
\begin{proof}
	By \eqref{eq:asymenergymomentum} and \eqref{eq:C},
	\begin{equation*}
		\Ecal_a^\pm\CC_a^\pm=\frac{e_1e_2\gamma_a^\pm\gamma_b^\pm}{((\gamma_{12}^\pm)^2-1)^{3/2}}(\ve_a^\pm-\ve_b^\pm).
	\end{equation*}
	This expression changes sign under interchange of $a,b$, proving the first identity in \eqref{eq:cancel}. By \eqref{eq:ep} and \eqref{eq:vdecay}, Taylor expansion gives
	\begin{equation*}
		\Ecal_a(t)=\Ecal_a^\pm\mp\frac{m_a(\gamma_a^\pm)^3(\ve_a^\pm\cdot\CC_a^\pm)}{t}+O(|t|^{-2}L_*(t)).
	\end{equation*}
	Inserting this expansion and \eqref{eq:scat} into the numerator of \eqref{eq:centroiddef}, and using the first identity in \eqref{eq:cancel}, gives
	\begin{align*}
		\sum_a\Ecal_a(t)\xx_a(t)&=t\sum_a\pp_a^\pm+\sum_a\Ecal_a^\pm\bvec_a^\pm
		\mp\sum_a m_a(\gamma_a^\pm)^3(\ve_a^\pm\cdot\CC_a^\pm)\ve_a^\pm+O(|t|^{-1}L_*(t)).
	\end{align*}
	In the denominator, $\Ecal_{\rm part}(t)=\sum_a\Ecal_a^\pm\mp t^{-1}\sum_a m_a(\gamma_a^\pm)^3(\ve_a^\pm\cdot\CC_a^\pm)+O(|t|^{-2}L_*(t))$, with positive leading term. Expanding its reciprocal and multiplying by the preceding numerator proves \eqref{eq:cancel}, with the constant
	\begin{align*}
		\XX_c^\pm=\frac{\sum_a\Ecal_a^\pm\bvec_a^\pm}{\sum_a\Ecal_a^\pm}\mp\frac{1}{\sum_a\Ecal_a^\pm}\sum_a m_a(\gamma_a^\pm)^3(\ve_a^\pm\cdot\CC_a^\pm)\left(\ve_a^\pm-\frac{\pp_1^\pm+\pp_2^\pm}{\Ecal_1^\pm+\Ecal_2^\pm}\right).
	\end{align*}
\end{proof}

\section{Global weak-interaction scattering}\label{sec:global}
We prove Theorem~\ref{thm:global}. We will use the complex extensions of Convention~\ref{conv:D}. Unless otherwise indicated, implicit constants in this section depend only on the fixed data $\mathscr D$ in Notation~\ref{not:globaldata}.

\begin{definition}
	Given incoming asymptotic data $(\underline{\ve}^-,\underline{\bvec}^-)$ in the sense of \eqref{eq:asymdata}, with $|\ve_a^-|<1$, $a=1,2$, and $\ve_1^-\ne\ve_2^-$, we define the \emph{relative speed} $v$, the time $t_c$ of \emph{closest approach of the incoming reference lines}, and the \emph{impact parameter} $t_*$ (the corresponding time scale in units $c=1$) by
	\begin{equation}\label{eq:impact}
		\begin{gathered}
			v:=|\ve_1^--\ve_2^-|>0,\quad t_c:=-\frac{(\bvec_1^--\bvec_2^-)\cdot(\ve_1^--\ve_2^-)}{v^2},\\
			t_*:=\inf_{t\in\R}|\bvec_1^--\bvec_2^-+t(\ve_1^--\ve_2^-)|=|\bvec_1^--\bvec_2^-+t_c(\ve_1^--\ve_2^-)|.
		\end{gathered}
	\end{equation}
\end{definition}

\begin{assumption}\label{ass:nonzeroimpact}
	The masses and charges satisfy $m_a>0$, $e_a\ne0$, $a=1,2$. The incoming data satisfy $|\ve_a^-|<1$, $\ve_1^-\ne\ve_2^-$ and the impact parameter $t_*$ in \eqref{eq:impact} is positive.
\end{assumption}
\begin{convention}\label{conv:globalcentering}
	Under Assumption~\ref{ass:nonzeroimpact}, after a common time translation, fix $t_c=0$. We choose the reference time in \eqref{eq:asymdata} to be this $t_*$.
	
	We choose the incoming centre-of-momentum frame, so that
	\begin{equation}\label{eq:zeromomentum}
		\sum_{a=1}^2 m_a\gamma_a^-\ve_a^-=0.
	\end{equation}
	Such an inertial frame always exists by a Lorentz transformation of the incoming data. All subsequent estimates are formulated in the chosen frame. After a common spatial translation we assume $\bvec_1^-=-\bvec_2^-$. By $t_c=0$ in \eqref{eq:impact} and the incoming zero-momentum condition, we have $|\bvec_1^--\bvec_2^-|=t_*$ and $(\bvec_1^--\bvec_2^-)\cdot\ve_a^-=0$, $a=1,2$. 
\end{convention}

\begin{remark}[Impact parameter]
	The impact parameter $t_*$ defined in \eqref{eq:impact} is the minimum distance between the incoming reference lines, rather than the minimum distance between the interacting trajectories. By \eqref{eq:C}, $\CC_1^--\CC_2^-$ is parallel to $\ve_1^--\ve_2^-$. Hence changing the reference time $t_*$ in \eqref{eq:asymdata} changes $\bvec_1^--\bvec_2^-$ only in the direction of $\ve_1^--\ve_2^-$ and therefore leaves $t_*$ unchanged. In particular, the choice of $t_*$ is well defined.
\end{remark}

\begin{definition}
	We define the dimensionless coupling parameter $\alpha$ and the dimensionless radiation-reaction parameter $\tau$ by 
	\begin{equation}\label{eq:smallparams}
		\alpha:=\frac{|e_1e_2|}{m_*t_*},\quad \tau:=\max_{a=1,2}\frac{2e_a^2}{3m_at_*}.
	\end{equation}
\end{definition}

\begin{notation}\label{not:globaldata}
	We fix
	\begin{equation*}
		\mathscr D_v:=(m_1,m_2,\ve_1^-,\ve_2^-).
	\end{equation*} 
	We will choose the strip parameters $h_0,h_1$ by $\mathscr D_v$, and
	\begin{equation*}
		\mathscr D:=(\mathscr D_v,h_0,h_1).
	\end{equation*} 
\end{notation}

\begin{definition}[Incoming free lines and fields]
	For the incoming data of Convention~\ref{conv:globalcentering}, define the incoming free lines $\underline{\xx}^-=(\xx_1^-,\xx_2^-)$, their ordered displacement and the transverse unit vector by
	\begin{equation}\label{eq:comparisonfreegeometry}
		\begin{gathered}
			\xx_a^-(t):=\ve_a^-t+\bvec_a^-,\quad \widehat{\boldsymbol b}:=\frac{\bvec_a^--\bvec_b^-}{t_*},\\
			\xx_{ab}^-(t):=\xx_a^-(t)-\xx_b^-(t)=(\ve_a^--\ve_b^-)t+t_*\widehat{\boldsymbol b}.
		\end{gathered}
	\end{equation}
	Here $\widehat{\boldsymbol b}$ depends on the ordered pair $(a,b)$. By Convention~\ref{conv:globalcentering}, $\widehat{\boldsymbol b}\cdot\ve_a^-=\widehat{\boldsymbol b}\cdot\ve_b^-=0$ and $|\xx_{ab}^-(t)|=\sqrt{t_*^2+v^2t^2}\sim_{\mathscr D_v}t_*+|t|$. We denote the fields generated by the free line of particle $b$ at particle $a$ by $(\EE_b^-,\HH_b^-)$. By \eqref{eq:uniform},
	\begin{equation}\label{eq:EHb}
		\EE_b^-(t)=\frac{e_b\gamma_b^-\xx_{ab}^-(t)}{(t_*^2+(\gamma_b^-)^2v^2t^2)^{3/2}},\quad
		\HH_b^-(t)=\ve_b^-\times\EE_b^-(t).
	\end{equation}
	Define the corresponding Lorentz acceleration by
	\begin{equation}\label{eq:firstvariationacc}
		\ww_a^-(t):=\frac{e_a}{m_a\gamma_a^-}\Lcal(\ve_a^-;\EE_b^-(t),\HH_b^-(t)).
	\end{equation}
\end{definition}

\begin{convention}\label{conv:D}
We extend scalar and cross products complex bilinearly. In particular, the velocity squares in \eqref{eq:gamma} and \eqref{eq:lw} mean $\ve\cdot\ve$, without conjugation. The estimates use the usual Euclidean norm on $\C^3$. The algebraic estimates in Lemma~\ref{lem:pointwise} hold with $|R|$ in place of $R$ whenever $\ve_a$, $\ve_b(t')$, $\nn_{ab}$, $(1-\nn_{ab}\cdot\ve_b(t'))^{-1}$, $\gamma_a$ and $\gamma_a^{-1}$ are uniformly bounded. We use the branches of the Lorentz factors in \eqref{eq:gamma} which are positive on the real axis.
\end{convention}

\subsection*{Analytic class and reconstruction}

\begin{definition}\label{def:globaltime}
	We define $\chi>0$ by $\chi:=\mathrm{arcosh}\gamma_{12}^-$ (recall \eqref{eq:relgamma}) and define for $a=1,2$
	\begin{equation}\label{eq:timeparam}
		t_a(\zeta):=T_a\sinh\zeta,\quad \text{where}\quad T_a:=t_*\gamma_a^-/\sinh\chi.
	\end{equation}
	For a trajectory parametrized by $t_a$, we write $\xx_a(\zeta)$, $\ve_a(\zeta)$, $\ww_a(\zeta)$, $\jerk_a(\zeta)$ for the corresponding coordinate-time quantities at $t=t_a(\zeta)$, or their holomorphic extensions when $\zeta$ is complex. Primes will denote derivatives with respect to the displayed complex argument, e.g., $\xx_a'=t_a'\ve_a$, $\ve_a'=t_a'\ww_a$ and $\ww_a'=t_a'\jerk_a$.
\end{definition}
\begin{lemma}[Free retarded translation]\label{lem:freetranslation}
	For the incoming free lines in \eqref{eq:comparisonfreegeometry} and the time parametrization \eqref{eq:timeparam}, let $\zeta_{ab}^{0}(\zeta)$ denote the parameter of particle $b$ corresponding to the retarded coordinate time $t'_{ab}$ as in \ref{lem:retbounds} at the receiving coordinate time $t=t_a(\zeta)$, that is,
	\begin{equation*}
		t'_{ab}=t_b(\zeta_{ab}^{0}(\zeta)),\quad \zeta\in\R.
	\end{equation*}
	Then $\zeta_{ab}^{0}(\zeta)$ satisfies
	\begin{equation*}
		t_a(\zeta)-t_b(\zeta_{ab}^{0}(\zeta))=|\ve_a^-t_a(\zeta)+\bvec_a^--\ve_b^-t_b(\zeta_{ab}^{0}(\zeta))-\bvec_b^-|,
	\end{equation*}
	and is given by
	\begin{equation}\label{eq:translation}
		\zeta_{ab}^{0}(\zeta)=\zeta-\chi,\quad a,b\in\{1,2\},\quad a\ne b.
	\end{equation}
	In particular, $\zeta_{ab}^{0}$ admits a holomorphic extension to $\C$.
\end{lemma}
\begin{proof}
	For real $\zeta$, set $s_a^0=t_a(\zeta)/\gamma_a^- =t_*\sinh\zeta/\sinh\chi$ and $s_b^0=t_b(\zeta_{ab}^{0}(\zeta))/\gamma_b^-$ on the free lines. Expanding the scalar equation $(t_a-t_b)^2=|\ve_a^-t_a-\ve_b^-t_b+\bvec_a^--\bvec_b^-|^2$ gives $(s_a^0)^2+(s_b^0)^2-2\gamma_{12}^-\,s_a^0s_b^0-t_*^2=0$. The smaller root for $s_b^0$ is the retarded one: at $\zeta=0$ it gives a negative source time, and the time difference cannot vanish since the free equal-time separation is positive. Thus $s_b^0=\gamma_{12}^-\,s_a^0-\sqrt{t_*^2+((\gamma_{12}^-)^2-1)(s_a^0)^2}$. This then gives \eqref{eq:translation}. The same extends holomorphically to complex $\zeta$.
\end{proof}

\begin{figure}[htbp]
	\centering
	\includegraphics[width=0.45\textwidth]{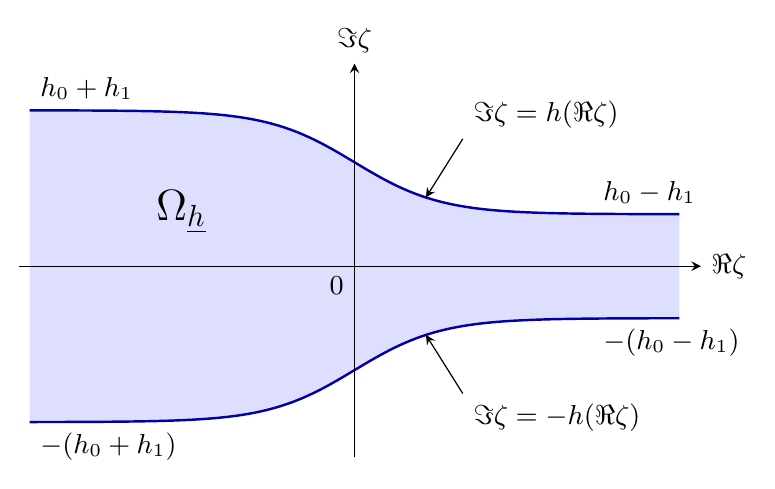}
	\caption{The analytic domain $\Omega_{\underline{h}}$ in the complex $\zeta$-plane.}
	\label{fig:globaldomain}
\end{figure}

\begin{definition}\label{def:globaldomain}
	We choose $\underline{h}=(h_0,h_1)$ with $0<h_1<h_0$ and $h_0+h_1$ sufficiently small in terms of $\mathscr D_v$ later. We first define the function
	\begin{equation*}
		h(u):=h_0-h_1\tanh(u/4),\quad u\in\R.
	\end{equation*}
	We then define
	\begin{equation}\label{eq:strip}
		\Omega_{\underline{h}}:=\{\zeta\in\C:\abs{\Im\zeta}<h(\Re\zeta)\}.
	\end{equation}
	The domain is illustrated in Figure~\ref{fig:globaldomain}.
\end{definition}
\begin{lemma}[Interior margin]\label{lem:globalmargin}
	For $\zeta\in\Omega_{\underline{h}}$ and $c\in[-2\chi,-\chi/2]$ (recall \ref{def:globaltime}), we have
	\begin{equation*}
		\operatorname{dist}(\zeta+c,\partial \Omega_{\underline{h}})\gtrsim_{\mathscr D}e^{-\abs{\Re\zeta}/2}.
	\end{equation*}
	Moreover,
	\begin{equation}\label{eq:margin}
	|t_a'(\zeta)|\sim_{\mathscr D}t_*e^{\abs{\Re\zeta}},\quad a=1,2.
	\end{equation}
\end{lemma}
\begin{proof}
	By \eqref{eq:strip},
	\begin{equation*}
		h(\Re\zeta+c)-h(\Re\zeta)=\int_{\Re\zeta+c}^{\Re\zeta}\frac{h_1}{4}\operatorname{sech}^2\frac{s}{4}\,\dd s\sim_{\mathscr D}e^{-\abs{\Re\zeta}/2}.
	\end{equation*}
	Since the two boundary graphs of $\partial \Omega_{\underline{h}}$ have bounded slope, the vertical margin implies the first estimate. The second follows from \eqref{eq:timeparam}, since $t_a'(\zeta)=T_a\cosh\zeta$ and $|\cosh\zeta|\sim_{\mathscr D}e^{\abs{\Re\zeta}}$ for $\abs{\Im\zeta}<h_0+h_1<\pi/2$.
\end{proof}
\begin{definition}\label{def:globalball}
	For a pair $\underline{\eta}=(\eta_1,\eta_2)$ of holomorphic acceleration remainders $\eta_a:\Omega_{\underline{h}}\to\C^3$, define the dimensionless norm
	\begin{equation}\label{eq:weight}
		W(u)=\begin{cases}(1+\abs{u})e^{3u},&u\le0,\\ e^{-2u},&u\ge0,\end{cases}\quad \norm{\underline{\eta}}=\max_{a=1,2}\sup_{\zeta\in\Omega_{\underline{h}}}\frac{t_*|\eta_a(\zeta)|}{W(\Re\zeta)}.
	\end{equation}
	For $\underline{c}\geq 1$, let
	\begin{equation}\label{eq:globalball}
		\Bcal_{\underline{c},\alpha}:=\{\underline{\eta}:\eta_a:\Omega_{\underline{h}}\to\C^3\text{ holomorphic},\ \eta_a(\R)\subset\R^3,\ a=1,2,\ \norm{\underline{\eta}}\le \underline{c}\alpha\}.
	\end{equation}
 $\Bcal_{\underline{c},\alpha}$ is complete with respect to the metric induced by its norm. 
\end{definition}
\begin{remark}[Choice of the weight]\label{rem:globalnorm}
	By \eqref{eq:timeparam}, for $z=t_a(\zeta)$, $\zeta\in\Omega_{\underline{h}}$, we have
	\begin{equation*}
		\Re z=T_a\sinh(\Re\zeta)\cos(\Im\zeta),\quad |z|^2=T_a^2(\sinh^2(\Re\zeta)+\sin^2(\Im\zeta)).
	\end{equation*}
	Since $T_a\sim_{\mathscr D}t_*$ and $\abs{\Im\zeta}<h_0+h_1<\pi/2$, $\Re z$ and $\Re\zeta$ have the same sign. Moreover,
	\begin{equation*}
		t_*+|z|\sim_{\mathscr D}t_*e^{\abs{\Re\zeta}},\quad L_*(|z|)\sim_{\mathscr D}1+\abs{\Re\zeta}.
	\end{equation*}
	Consequently, the weight in \eqref{eq:weight}, expressed in complex coordinate time, satisfies
	\begin{equation*}
		W(\Re\zeta)\sim_{\mathscr D}\begin{cases}
			\dfrac{t_*^3L_*(|z|)}{(t_*+|z|)^3},&\Re z\le0,\\[6pt]
			\dfrac{t_*^2}{(t_*+|z|)^2},&\Re z\ge0.
		\end{cases}
	\end{equation*}
	Thus the norm in \eqref{eq:weight} is equivalent to
	\begin{align*}
		\max_{a=1,2}\max\Bigg\{
		\sup_{\substack{z\in t_a(\Omega_{\underline{h}})\\\Re z\le0}}
		\frac{(t_*+|z|)^3|\eta_a(t_a^{-1}(z))|}{t_*^2L_*(|z|)},
		\sup_{\substack{z\in t_a(\Omega_{\underline{h}})\\\Re z\ge0}}
		\frac{(t_*+|z|)^2|\eta_a(t_a^{-1}(z))|}{t_*}
		\Bigg\}.
	\end{align*}
	
	The logarithmic factor in the incoming weight is dictated by the long-range character of the electromagnetic interaction as in \eqref{eq:adecay}, which originates from the mutual Lorentz force. The chosen weight also ensures the convergence of both reconstruction integrals and gives the decay orders in \eqref{eq:adecay}, \eqref{eq:vdecay} and \eqref{eq:scat}.
	For the outgoing remainder, only quadratic decay is imposed.
\end{remark}

\begin{remark}\label{rem:real}
	The reason for introducing the complex domain $\Omega_{\underline{h}}$ is that, for $X=\mathrm F$, the self-acceleration $\ww_a^{{\rm self},\mathrm{F}}$ in \eqref{eq:hmodels} depends on $\jerk_b(t')$ through $\dot{\EE}_b^r$ and $\dot{\HH}_b^r$ as discussed in \ref{lem:fieldderivatives}. Since $\jerk_b(t')$ involves $\eta_b'(t')$, the contraction estimate requires control of $\eta_b'(t')-\widetilde\eta_b'(\widetilde t')$ in terms of $\norm{\underline{\eta}-\underline{\widetilde\eta}}$, which cannot in general be obtained with the norm \eqref{eq:weight} restricted to the real domain. The choice of $\Omega_{\underline{h}}$ in \eqref{eq:strip} ensures that the retarded argument lies sufficiently far from $\partial\Omega_{\underline{h}}$, allowing us to obtain the required derivative estimates by Cauchy's estimates without strengthening the norm \eqref{eq:weight}.
	
	For the reduced models the corresponding real-space construction is discussed in Remark~\ref{rem:real2}.
\end{remark}

\begin{definition}\label{def:globalreconstruct}
	Given the incoming data in \ref{conv:globalcentering}, let $\CC_a^-$ be given by \eqref{eq:C}. In accordance with the incoming expansion \eqref{eq:scat}, we define $\xx_a^0,\ve_a^0,\ww_a^0:\Omega_{\underline{h}}\to\C^3$, $a=1,2$, by (recall \eqref{eq:timeparam} and \eqref{eq:impact})
	\begin{align}\label{eq:reference}
		\xx_a^0(\zeta)&:=\ve_a^-t_a(\zeta)-\CC_a^-\zeta+\bvec_a^-+\CC_a^-\log(T_a/(2t_*)),\nonumber\\
		\ve_a^0(\zeta)&:=\frac{(\xx_a^0)'(\zeta)}{t_a'(\zeta)}=\ve_a^- - \frac{\CC_a^-}{T_a\cosh\zeta},\\
		\ww_a^0(\zeta)&:=\frac{(\ve_a^0)'(\zeta)}{t_a'(\zeta)}=\frac{\CC_a^-\sinh\zeta}{T_a^2\cosh^3\zeta}.\nonumber
	\end{align}
	For each $\underline{\eta}\in\Bcal_{\underline{c},\alpha}$, define $\ww_a=\ww_a[\underline{\ve}^-,\underline{\bvec}^-;\underline{\eta}]:\Omega_{\underline{h}}\to\C^3$ by
	\begin{equation}\label{eq:globalacceleration}
		\ww_a(\zeta):=\ww_a^0(\zeta)+\eta_a(\zeta),\quad a=1,2,
	\end{equation}
	and the corresponding velocities $\ve_a=\ve_a[\underline{\ve}^-,\underline{\bvec}^-;\underline{\eta}]:\Omega_{\underline{h}}\to\C^3$ and trajectories $\xx_a=\xx_a[\underline{\ve}^-,\underline{\bvec}^-;\underline{\eta}]:\Omega_{\underline{h}}\to\C^3$ by
	\begin{align}\label{eq:reconstruct}
		\ve_a(\zeta)&:=\ve_a^0(\zeta)+\int_{-\infty+\iii\Im\zeta}^{\zeta}\eta_a(w)t_a'(w)\,\dd w,\\
		\xx_a(\zeta)&:=\xx_a^0(\zeta)+\int_{-\infty+\iii\Im\zeta}^{\zeta}(t_a(\zeta)-t_a(w))\eta_a(w)t_a'(w)\,\dd w.\nonumber
	\end{align}
	Here the integration paths are again horizontal. The corresponding coordinate jerk is
	\begin{equation}\label{eq:globaljerk}
		\jerk_a(\zeta):=\frac{\ww_a'(\zeta)}{t_a'(\zeta)}=\frac{(\ww_a^0)'(\zeta)+\eta_a'(\zeta)}{t_a'(\zeta)}.
	\end{equation}
\end{definition}
\begin{lemma}[Reconstruction estimates]\label{lem:trial}
	Let $\underline{\eta},\underline{\widetilde\eta}\in\Bcal_{\underline{c},\alpha}$ and $\underline{c}\alpha\le1$. The integrals in \eqref{eq:reconstruct} converge absolutely and locally uniformly in $\Omega_{\underline{h}}$, and the reconstructed quantities are holomorphic in $\Omega_{\underline{h}}$ and real on $\R$, with the derivative identities in Definition~\ref{def:globaltime}. Moreover, for $a=1,2$, the following hold.
	\begin{enumerate}[(i)]
		\item  For $\zeta\in\Omega_{\underline{h}}$.
		\begin{equation}\label{eq:globaltrialbounds}
			|\ve_a(\zeta)-\ve_a^-|\lesssim_{\mathscr D}\underline{c}\alpha,\quad |\ww_a(\zeta)|\lesssim_{\mathscr D}\underline{c}\alpha t_*^{-1}e^{-2\abs{\Re\zeta}}.
		\end{equation}
		\item 	There exist $\ve_a^+=\lim_{u\to+\infty}\ve_a(u)\in\R^3$ with
		\begin{align}\label{eq:tailtrial}
			&|\ve_a^+-\ve_a^-|\lesssim_{\mathscr D}\underline{c}\alpha,\quad |\ve_a(\zeta)-\ve_a^\pm|\lesssim_{\mathscr D}\underline{c}\alpha e^{-\abs{\Re\zeta}},\\
			&|\xx_a(\zeta)-\ve_a^\pm t_a(\zeta)-\bvec_a^-|\lesssim_{\mathscr D}\underline{c}\alpha t_*(1+\abs{\Re\zeta}), \quad \pm\Re\zeta\geq 0.\nonumber
		\end{align}
		\item Writing $\Delta$ for differences at the same argument between the quantities reconstructed from $\underline{\eta}$ and $\underline{\widetilde\eta}$, we have
		\begin{equation}\label{eq:trialdiff}
			|\Delta\ve_a(\zeta)|+t_*^{-1}e^{-\abs{\Re\zeta}}|\Delta\xx_a(\zeta)|\lesssim_{\mathscr D}\norm{\underline{\eta}-\underline{\widetilde\eta}}\times\begin{cases}(1+\abs{\Re\zeta})e^{-2\abs{\Re\zeta}},&\Re\zeta\le0,\\1,&\Re\zeta\ge0.\end{cases}
		\end{equation}
	\end{enumerate}	
\end{lemma}
\begin{proof}
	Since $h$ in \eqref{eq:strip} is decreasing, $\zeta-c\in \Omega_{\underline{h}}$ for every $c\ge0$. By \eqref{eq:weight} and \eqref{eq:margin}, the velocity integrand at $w\in\Omega_{\underline{h}}$ with $u=\Re w\le0$ in \eqref{eq:reconstruct} is bounded by $C_{\mathscr D}\underline{c}\alpha(1+|u|)e^{2u}$. By \eqref{eq:timeparam}, $|t_a(w)|\lesssim_{\mathscr D}t_*e^{-u}$ there, so the position integrand in \eqref{eq:reconstruct} is also absolutely integrable at the incoming end, and locally uniformly in $\zeta$. By integration by parts and passage to the limit, it gives $\xx_a'=t_a'\ve_a$ and $\ve_a'=t_a'\ww_a$. Reality on $\R$ follows from \eqref{eq:reference} and \eqref{eq:globalball}.
	
	By \eqref{eq:C} and \eqref{eq:smallparams}, $|\CC_a^-|\lesssim_{\mathscr D_v}\alpha t_*$. Thus \eqref{eq:reference} gives $|\ve_a^0-\ve_a^-|\lesssim_{\mathscr D}\alpha e^{-\abs{\Re\zeta}}$ and $|\ww_a^0|\lesssim_{\mathscr D}\alpha t_*^{-1}e^{-2\abs{\Re\zeta}}$. The acceleration bound in \eqref{eq:globaltrialbounds} follows by \eqref{eq:globalacceleration} and \eqref{eq:weight}, since $W(\Re\zeta)\lesssim e^{-2\abs{\Re\zeta}}$.
	
	By \eqref{eq:reconstruct}, \eqref{eq:weight} and \eqref{eq:margin}, for $\Re\zeta\le0$,
	\begin{align*}
		|\Delta\ve_a(\zeta)|&\lesssim_{\mathscr D}\norm{\underline{\eta}-\underline{\widetilde\eta}}\int_{-\infty}^{\Re\zeta}(1+|u|)e^{2u}\,\dd u\lesssim_{\mathscr D}\norm{\underline{\eta}-\underline{\widetilde\eta}}(1+\abs{\Re\zeta})e^{-2\abs{\Re\zeta}},\\
		|\Delta\xx_a(\zeta)|&\lesssim_{\mathscr D}\norm{\underline{\eta}-\underline{\widetilde\eta}}t_*\int_{-\infty}^{\Re\zeta}(e^{-\Re\zeta}+e^{-u})(1+|u|)e^{2u}\,\dd u\lesssim_{\mathscr D}\norm{\underline{\eta}-\underline{\widetilde\eta}}t_*(1+\abs{\Re\zeta})e^{-\abs{\Re\zeta}}.
	\end{align*}
	For $\Re\zeta\ge0$, split the integrals in \eqref{eq:reconstruct} at $\Re w=0$. On $u=\Re w\ge0$, by \eqref{eq:reconstruct}, \eqref{eq:weight} and \eqref{eq:margin}, the difference of the velocity integrands is bounded by $C_{\mathscr D}\norm{\underline{\eta}-\underline{\widetilde\eta}}e^{-u}$, and $|t_a(\zeta)-t_a( w)|\lesssim_{\mathscr D}t_*(e^{\abs{\Re\zeta}}+e^{|u|})$. Together with the preceding incoming integrals this proves \eqref{eq:trialdiff}. Taking $\underline{\widetilde\eta}=0$ gives the corresponding bounds on $\ve_a-\ve_a^0$ and $\xx_a-\xx_a^0$, and proves the velocity bound in \eqref{eq:globaltrialbounds}. The incoming estimates in \eqref{eq:tailtrial} for minus sign now also follow from \eqref{eq:reference}. 
	
	The integral of $\eta_a t_a'$ over the real axis is absolutely convergent at both ends by \eqref{eq:weight} and \eqref{eq:margin}, thus the integral
	\begin{equation*}
		\ve_a^+=\ve_a^-+\int_{\R}\eta_a(u)t_a'(u)\,\dd u.
	\end{equation*}
	is well defined and
	\begin{equation*}
		|\ve_a^+-\ve_a^-|\lesssim_{\mathscr D}\underline{c}\alpha.
	\end{equation*}
	For $\Re\zeta\ge0$, by \eqref{eq:weight} and \eqref{eq:margin}, $|\eta_a(w)t_a'(w)|\lesssim_{\mathscr D}\underline{c}\alpha e^{-\Re w}$ whenever $w\in\Omega_{\underline{h}}$ and $\Re w\ge0$. The vertical segment from $\Re\zeta$ to $\zeta$ lies in $\Omega_{\underline{h}}$ and has length at most $h_0+h_1$. Hence
	\begin{equation*}
		\left|\int_{\Re\zeta}^{\zeta}\eta_a(w)t_a'(w)\,\dd w\right|\lesssim_{\mathscr D}\underline{c}\alpha e^{-\Re\zeta}.
	\end{equation*}
	By Cauchy's theorem and the decay at the incoming end, the integral in \eqref{eq:reconstruct} equals the integral on the real axis up to $\Re\zeta$ plus this vertical integral. Thus, by \eqref{eq:reference} and \eqref{eq:reconstruct},
	\begin{align*}
		\ve_a(\zeta)-\ve_a^+=-\frac{\CC_a^-}{T_a\cosh\zeta}-\int_{\Re\zeta}^{+\infty}\eta_a(u)t_a'(u)\,\dd u+\int_{\Re\zeta}^{\zeta}\eta_a(w)t_a'(w)\,\dd w.
	\end{align*}
	Estimating the three terms gives the outgoing velocity estimate in \eqref{eq:tailtrial}, uniformly in $\zeta$ with $\Re\zeta\ge0$.
	
	By the derivative identity $\xx_a'=t_a'\ve_a$ and $t_a(0)=0$, we have
	\begin{align*}
		\xx_a(\zeta)-\ve_a^+t_a(\zeta)-\bvec_a^-&=\xx_a(0)-\bvec_a^-+\int_0^{\Re\zeta}(\ve_a(u)-\ve_a^+)t_a'(u)\,\dd u+\int_{\Re\zeta}^\zeta(\ve_a(w)-\ve_a^+)t_a'(w)\,\dd w.
	\end{align*}
	By \eqref{eq:reference} and \eqref{eq:trialdiff} with $\underline{\widetilde\eta}=0$, $|\xx_a(0)-\bvec_a^-|\lesssim_{\mathscr D}\underline{c}\alpha t_*$. By the outgoing velocity estimate in \eqref{eq:tailtrial} and \eqref{eq:margin}, the integrands in both integrals are bounded by $C_{\mathscr D}\underline{c}\alpha t_*$. Since the lengths of the integration paths are $\Re\zeta$ and $\abs{\Im\zeta}\le h_0+h_1$, respectively, we obtain
	\begin{equation*}
		|\xx_a(\zeta)-\ve_a^+t_a(\zeta)-\bvec_a^-|\lesssim_{\mathscr D}\underline{c}\alpha t_*(1+\abs{\Re\zeta}),\quad \Re\zeta\ge0.
	\end{equation*}
	This completes the proof of \eqref{eq:tailtrial}.
\end{proof}

\subsection*{Estimates of the retarded fields and contraction}

\begin{lemma}[Retarded argument]\label{lem:root}
	Let $\underline{\eta}\in\Bcal_{\underline{c},\alpha}$, with the trajectories in Definition~\ref{def:globalreconstruct}, and let $\zeta\in\Omega_{\underline{h}}$ and $\{a,b\}=\{1,2\}$. Define
	\begin{equation}\label{eq:globalnull}
		Q(\zeta,w):=(t_a(\zeta)-t_b(w))^2-(\xx_a(\zeta)-\xx_b(w))\cdot(\xx_a(\zeta)-\xx_b(w)),\quad w\in \Omega_{\underline{h}}.
	\end{equation}
	There exists $\delta_0=\delta_0(\mathscr D)>0$ such that if $\underline{c}\alpha\le\delta_0$, there is a holomorphic map $\zeta_{ab}:\Omega_{\underline{h}}\to\Omega_{\underline{h}}$ satisfying $Q(\zeta,\zeta_{ab}(\zeta))=0$. It is a simple root, and for real $\zeta$ it gives the unique retarded time $t'_{ab}=t_b(\zeta_{ab}(\zeta))$ at $t=t_a(\zeta)$ as in \ref{lem:retbounds} . Moreover, the following hold.
	\begin{enumerate}[(i)]
		\item Writing $\zeta_{ab}$ for $\zeta_{ab}(\zeta)$, we have
		\begin{align}\label{eq:shift}
			&|\zeta_{ab}(\zeta)-\zeta-c_{ab}^\pm|\lesssim_{\mathscr D}\underline{c}\alpha(1+\abs{\Re\zeta})e^{-\abs{\Re\zeta}},\quad \text{ when } \pm \Re\zeta\ge0,\\
		\text{where}\quad	&c_{ab}^-=-\chi,\quad |c_{ab}^++\chi|\lesssim_{\mathscr D}\underline{c}\alpha,\nonumber
		\end{align}
		and
		\begin{equation}\label{eq:rootmargin}
			\operatorname{dist}(\zeta_{ab}(\zeta),\partial \Omega_{\underline{h}})\gtrsim_{\mathscr D}e^{-\abs{\Re\zeta}/2}.
		\end{equation}
		\item\label{item:rootR} 	Writing $\zeta_{ab}$ for $\zeta_{ab}(\zeta)$, we set $R_{ab}=t_a(\zeta)-t_b(\zeta_{ab})$  and $\nn_{ab}=(\xx_a(\zeta)-\xx_b(\zeta_{ab}))/R_{ab}$. Then
		\begin{align}\label{eq:rootgeometry}
			\quad |R_{ab}|\sim_{\mathscr D}t_*e^{\abs{\Re\zeta}},\quad
			|\nn_{ab}|&\lesssim_{\mathscr D}1,\quad |1-\nn_{ab}\cdot\ve_b(\zeta_{ab})|\gtrsim_{\mathscr D}1.
		\end{align}
		\item For $\underline{\eta},\underline{\widetilde\eta}\in\Bcal_{\underline{c},\alpha}$, the corresponding retarded arguments satisfy
		\begin{equation}\label{eq:rootdiff}
			|\zeta_{ab}(\zeta)-\widetilde\zeta_{ab}(\zeta)|\lesssim_{\mathscr D}\norm{\underline{\eta}-\underline{\widetilde\eta}}\times
			\begin{cases}(1+\abs{\Re\zeta})e^{-2\abs{\Re\zeta}},&\Re\zeta\le0,\\1,&\Re\zeta\ge0.\end{cases}
		\end{equation}
	\end{enumerate}	
\end{lemma}
\begin{proof}
	Let $Q^-$ be given by \eqref{eq:globalnull} with $\xx_a(\zeta)$ and $\xx_b(w)$ replaced by $\ve_a^-t_a(\zeta)+\bvec_a^-$ and $\ve_b^-t_b(w)+\bvec_b^-$, respectively. By the calculation in Lemma~\ref{lem:freetranslation} (also recall \ref{def:globaltime}),
	\begin{equation}\label{eq:Q0zeta}
		Q^-(\zeta,w)=\frac{t_*^2}{\sinh^2\chi}(\sinh^2\zeta+\sinh^2 w-2\cosh\chi\sinh\zeta\sinh w)-t_*^2.
	\end{equation}
	By \eqref{eq:translation},
	\begin{equation*}
		Q^-(\zeta,\zeta-\chi)=0,\quad \partial_w Q^-(\zeta,\zeta-\chi)=-\frac{2t_*^2\cosh\zeta\cosh(\zeta-\chi)}{\sinh\chi}.
	\end{equation*}
	In particular, 
	\begin{equation}\label{eq:globalnullfirst}
		|\partial_w Q^-(\zeta,\zeta-\chi)|\sim_{\mathscr D}t_*^2e^{2\abs{\Re\zeta}}.
	\end{equation}
	Differentiating \eqref{eq:globalnull} twice with respect to $w$ at fixed $\zeta$, we obtain
	\begin{align*}
		\partial_w^2 Q(\zeta,w)&=2(t_b'(w))^2-2(t_a(\zeta)-t_b(w))t_b''(w)\\
		&\quad-2\xx_b'(w)\cdot\xx_b'(w)+2(\xx_a(\zeta)-\xx_b(w))\cdot\xx_b''(w).
	\end{align*}
	For $|w-(\zeta-\chi)|\le1$, we have $\abs{\Re w-\Re\zeta}\le1+\chi$, and hence $e^{\abs{\Re w}}\sim_{\mathscr D}e^{\abs{\Re\zeta}}$. By \eqref{eq:timeparam} and \eqref{eq:tailtrial},
	\begin{equation*}
		|t_a(\zeta)-t_b(w)|+|t_b'(w)|+|t_b''(w)|+|\xx_a(\zeta)-\xx_b(w)|\lesssim_{\mathscr D}t_*e^{\abs{\Re\zeta}}.
	\end{equation*}
	Moreover, using $\xx_b'=t_b'\ve_b$, $\xx_b''=(t_b')^2\ww_b+t_b''\ve_b$ and \eqref{eq:globaltrialbounds}, together with $\underline{c}\alpha\le1$, we obtain
	\begin{equation*}
		|\xx_b'(w)|+|\xx_b''(w)|\lesssim_{\mathscr D}t_*e^{\abs{\Re\zeta}}.
	\end{equation*}
	Substituting these estimates into the expression for $\partial_w^2 Q$ gives
	\begin{equation}\label{eq:globalnullsecond}
		|\partial_w^2 Q(\zeta,w)|\lesssim_{\mathscr D}t_*^2e^{2\abs{\Re\zeta}},\quad w\in\Omega_{\underline{h}},\quad |w-(\zeta-\chi)|\le1.
	\end{equation}
	
	We consider first for $\Re\zeta\le0$. We choose 
\begin{equation*}
	w_-=\zeta-\chi.
\end{equation*}
 Since $\Re w_-=\Re\zeta-\chi<0$ and $1+\abs{\Re w_-}\sim_{\mathscr D}1+\abs{\Re\zeta}$, by the incoming estimates in \eqref{eq:tailtrial},
	\begin{align*}
		\abs{(\xx_a(\zeta)-\xx_b(w_-))-(\ve_a^-t_a(\zeta)+\bvec_a^--\ve_b^-t_b(w_-)-\bvec_b^-)}\lesssim_{\mathscr D}\underline{c}\alpha t_*(1+\abs{\Re\zeta}).
	\end{align*}
	Moreover, by \eqref{eq:timeparam} and Convention~\ref{conv:globalcentering},
	\begin{equation*}
		\abs{\ve_a^-t_a(\zeta)+\bvec_a^--\ve_b^-t_b(w_-)-\bvec_b^-}\lesssim_{\mathscr D}t_*e^{\abs{\Re\zeta}}.
	\end{equation*}
	The two estimates then give
	\begin{equation*}
		\abs{\xx_a(\zeta)-\xx_b(w_-)}\lesssim_{\mathscr D}t_*e^{\abs{\Re\zeta}}.
	\end{equation*}
	Since $Q^-(\zeta,w_-)=0$ by \eqref{eq:translation}, we have
	\begin{equation*}
		\abs{Q(\zeta,w_-)}=\abs{Q(\zeta,w_-)-Q^-(\zeta,w_-)}\lesssim_{\mathscr D}\underline{c}\alpha t_*^2(1+\abs{\Re\zeta})e^{\abs{\Re\zeta}}.
	\end{equation*}
	Differentiating \eqref{eq:globalnull} with respect to $w$ at fixed $\zeta$ and using $\xx_b'=t_b'\ve_b$, we obtain
	\begin{align*}
		&\partial_w Q(\zeta,w_-)-\partial_w Q^-(\zeta,w_-)
		=2t_b'(w_-)(\xx_a(\zeta)-\xx_b(w_-))\cdot(\ve_b(w_-)-\ve_b^-)\\
		&+2t_b'(w_-)\big[(\xx_a(\zeta)-\ve_a^-t_a(\zeta)-\bvec_a^-)-(\xx_b(w_-)-\ve_b^-t_b(w_-)-\bvec_b^-)\big]\cdot\ve_b^-.
	\end{align*}
	By \eqref{eq:margin}, \eqref{eq:tailtrial} and the preceding estimates, we have
	\begin{align*}
		|\partial_w Q(\zeta,w_-)-\partial_w Q^-(\zeta,w_-)|
		&\lesssim_{\mathscr D}\underline{c}\alpha t_*^2(1+\abs{\Re\zeta})e^{\abs{\Re\zeta}}\lesssim_{\mathscr D}\underline{c}\alpha t_*^2e^{2\abs{\Re\zeta}}.
	\end{align*}
	
We now consider the case $\Re\zeta\ge0$. By \eqref{eq:varrhoij} and \eqref{eq:tailtrial}, for sufficiently small $\underline{c}\alpha$ there is a unique $\varrho_{ab}^+\in(0,1)$ satisfying $1-\varrho_{ab}^+=|\ve_a^+-\varrho_{ab}^+\ve_b^+|$. Define $c_{ab}^+=\log(\varrho_{ab}^+T_a/T_b)$ and choose 
\begin{equation*}
	w_+=\zeta+c_{ab}^+.
\end{equation*}
 By \eqref{eq:varrhoij} and \eqref{eq:timeparam}, when $\ve_a^+=\ve_a^-$, $a=1,2$, we have $c_{ab}^+=-\chi$. The same formulas and \eqref{eq:tailtrial} give
\begin{equation}\label{eq:cpm}
	|w^+-w^-|=|c_{ab}^+-c_{ab}^-|=|c_{ab}^++\chi|\lesssim_{\mathscr D}\underline{c}\alpha.
\end{equation}
 In particular, $c_{ab}^+\in[-2\chi,-\chi/2]$ for sufficiently small $\underline{c}\alpha$. Let $Q^+$ be defined analogously to $Q^-$, with $\ve_a^-$ and $\ve_b^-$ replaced by $\ve_a^+$ and $\ve_b^+$, respectively. Using the outgoing estimates in \eqref{eq:tailtrial} instead of the incoming ones for the case $\Re w_+\geq 0$, the same arguments as in the first case give
\begin{align*}
	\abs{Q(\zeta,w_+)-Q^+(\zeta,w_+)}&\lesssim_{\mathscr D}\underline{c}\alpha t_*^2(1+\abs{\Re\zeta})e^{\abs{\Re\zeta}},\\
	\abs{\partial_w Q(\zeta,w_+)-\partial_w Q^+(\zeta,w_+)}&\lesssim_{\mathscr D}\underline{c}\alpha t_*^2(1+\abs{\Re\zeta})e^{\abs{\Re\zeta}}.
\end{align*}
If $\Re w_+<0$, then $\Re\zeta$ and $\Re w_+$ belong to bounded intervals, and the same estimates follow from \eqref{eq:globaltrialbounds} and \eqref{eq:tailtrial}, using $\abs{\ve_b^+-\ve_b^-}\lesssim_{\mathscr D}\underline{c}\alpha$.

It remains to compare $Q^+(\zeta,w_+)$ with $Q^-(\zeta,\zeta-\chi)$. 
Since $T_be^{c_{ab}^+}=\varrho_{ab}^+T_a$, $c_{ab}^-=-\chi$, by \ref{def:globaltime} and the explicit expression for $Q^{\pm}$ from \eqref{eq:Q0zeta}, substituting $w=\zeta+c_{ab}^\pm$, we obtain
\begin{align*}
	&Q^\pm(\zeta,\zeta+c_{ab}^\pm)
	= (\bvec_a^--\bvec_b^-)\cdot(T_be^{c_{ab}^\pm}\ve_b^\pm-T_a\ve_a^\pm)e^\zeta\\
	&-\frac{T_a^2}{2}(1-\abs{\ve_a^\pm}^2)-\frac{T_b^2}{2}(1-\abs{\ve_b^\pm}^2)+T_aT_b(1-\ve_a^\pm\cdot\ve_b^\pm)\cosh c_{ab}^\pm-t_*^2\\
	&+(\bvec_a^--\bvec_b^-)\cdot(T_a\ve_a^\pm-T_be^{-c_{ab}^\pm}\ve_b^\pm)e^{-\zeta}\\
	&+\frac{1}{4}\big[T_a^2(1-\abs{\ve_a^\pm}^2)+T_b^2e^{-2c_{ab}^\pm}(1-\abs{\ve_b^\pm}^2)-2T_aT_be^{-c_{ab}^\pm}(1-\ve_a^\pm\cdot\ve_b^\pm)\big]e^{-2\zeta},
\end{align*}
in particular, the coefficient of $e^{2\zeta}$ is $0$. As above, $c_{ab}^\pm\in[-2\chi,-\chi/2]$, thus by \eqref{eq:tailtrial} and \eqref{eq:cpm}, $T_a,T_b\sim_{\mathscr D}t_*$ and $\abs{\bvec_a^--\bvec_b^-}=t_*$ in \eqref{eq:impact}, subtracting the preceding expansions for $Q^+$ and $Q^-$ gives
\begin{align*}
	\abs{Q^+(\zeta,w_+)-Q^-(\zeta,w_-)}
	&\lesssim_{\mathscr D}\underline{c}\alpha t_*^2e^{\abs{\Re\zeta}},
\end{align*}
where we used $\Re\zeta\ge0$. Differentiating $Q^\pm(\zeta,w)$ with respect to $w$ at fixed $\zeta$, we obtain
\begin{align*}
	\partial_w Q^\pm(\zeta,w)
	&=2t_b'(w)\big[(1-\abs{\ve_b^\pm}^2)t_b(w)-(1-\ve_a^\pm\cdot\ve_b^\pm)t_a(\zeta)+(\bvec_a^--\bvec_b^-)\cdot\ve_b^\pm\big].
\end{align*}
By \eqref{eq:timeparam} and \eqref{eq:cpm}, we have
\begin{align*}
	\abs{t_b(w_+)-t_b(w_-)}+\abs{t_b'(w_+)-t_b'(w_-)}\lesssim_{\mathscr D}\underline{c}\alpha t_*e^{\abs{\Re\zeta}}.
\end{align*}
Together with \eqref{eq:timeparam}, \eqref{eq:margin} and \eqref{eq:tailtrial}, we conclude that
\begin{equation*}
	\abs{\partial_w Q^+(\zeta,w_+)-\partial_w Q^0(\zeta,w_-)}\lesssim_{\mathscr D}\underline{c}\alpha t_*^2e^{2\abs{\Re\zeta}}.
\end{equation*}
Combining the preceding estimates and using $Q^-(\zeta,w_-)=0$, we obtain again,
\begin{align*}
	&\abs{Q(\zeta,w_+)}\lesssim_{\mathscr D}\underline{c}\alpha t_*^2(1+\abs{\Re\zeta})e^{\abs{\Re\zeta}},\\
	&\abs{\partial_w Q(\zeta,w_+)-\partial_w Q^-(\zeta,w_-)}\lesssim_{\mathscr D}\underline{c}\alpha t_*^2e^{2\abs{\Re\zeta}}.
\end{align*}
	
	Combining the preceding estimates for the two cases, we obtain
	\begin{align}\label{eq:globalnullresidual}
		\abs{Q(\zeta,w_\pm)}&\lesssim_{\mathscr D}\underline{c}\alpha t_*^2(1+\abs{\Re\zeta})e^{\abs{\Re\zeta}},\\
		\abs{\partial_w Q(\zeta,w_\pm)-\partial_w Q^-(\zeta,w_-)}&\lesssim_{\mathscr D}\underline{c}\alpha t_*^2e^{2\abs{\Re\zeta}},\quad \pm\Re\zeta\ge0.\nonumber
	\end{align}
	By \eqref{eq:globalnullfirst}, the second estimate in \eqref{eq:globalnullresidual} implies, for sufficiently small $\underline{c}\alpha$,
	\begin{equation}\label{eq:globalnulllower}
		\abs{\partial_w Q(\zeta,w_\pm)}\gtrsim_{\mathscr D}t_*^2e^{2\abs{\Re\zeta}},\quad \pm\Re\zeta\ge0.
	\end{equation}
	
	For any $K>0$ we define
	\begin{equation}\label{eq:rhozeta}
		\rho(\zeta):=K\underline{c}\alpha(1+\abs{\Re\zeta})e^{-\abs{\Re\zeta}}.
	\end{equation}
	Since $w_\pm=\zeta+c_{ab}^\pm$, $c_{ab}^\pm\in[-2\chi,-\chi/2]$, and $(1+\abs{\Re\zeta})e^{-\abs{\Re\zeta}/2}$ is bounded on $\R$, by \ref{lem:globalmargin}, for sufficiently small $\underline{c}\alpha$ the closed disk $\abs{w-w_\pm}\le\rho(\zeta)$ lies in $\Omega_{\underline{h}}$, and
	\begin{equation*}
		\operatorname{dist}(w,\partial\Omega_{\underline{h}})\gtrsim_{\mathscr D}e^{-\abs{\Re\zeta}/2},\quad \text{ when }\abs{w-w_\pm}\le\rho(\zeta).
	\end{equation*}
	Moreover, by \eqref{eq:cpm}, decreasing $\underline{c}\alpha$ further if necessary, both disks lie in $\abs{w-w_-}\le1$, so that \eqref{eq:globalnullsecond} applies.	
	By Taylor's formula and \eqref{eq:globalnullsecond}, for $\abs{w-w_\pm}=\rho(\zeta)$,
	\begin{align*}
		&\abs{Q(\zeta,w)-\partial_w Q(\zeta,w_\pm)(w-w_\pm)}\le\abs{Q(\zeta,w_\pm)}+C_{\mathscr D}t_*^2e^{2\abs{\Re\zeta}}\rho(\zeta)^2.
	\end{align*}
	By \eqref{eq:globalnullresidual}, \eqref{eq:globalnulllower} and the definition of $\rho(\zeta)$ in \eqref{eq:rhozeta}, we obtain
	\begin{align*}
		&\frac{\abs{Q(\zeta,w)-\partial_w Q(\zeta,w_\pm)(w-w_\pm)}}{\abs{\partial_w Q(\zeta,w_\pm)(w-w_\pm)}}\\
		&\lesssim_{\mathscr D}\frac{\underline{c}\alpha(1+\abs{\Re\zeta})e^{-\abs{\Re\zeta}}}{\rho(\zeta)}+\rho(\zeta)=\frac{1}{K}+K\underline{c}\alpha(1+\abs{\Re\zeta})e^{-\abs{\Re\zeta}}.
	\end{align*}
	Choosing first $K$ sufficiently large and then $\underline{c}\alpha$ sufficiently small, we conclude that
	\begin{equation*}
		\abs{Q(\zeta,w)-\partial_w Q(\zeta,w_\pm)(w-w_\pm)}<\abs{\partial_w Q(\zeta,w_\pm)(w-w_\pm)},\quad \text{ when } \abs{w-w_\pm}=\rho(\zeta).
	\end{equation*}
	Hence, by Rouch\'e's theorem, $Q(\zeta,\cdot)$ has exactly one zero counted with multiplicity in the disk $\abs{w-w_\pm}<\rho(\zeta)$. Tthe holomorphic implicit function theorem gives a holomorphic root $\zeta_{ab}^\pm(\zeta)$ on the corresponding open half of $\Omega_{\underline{h}}$, satisfying by \eqref{eq:rhozeta}
	\begin{equation*}
		\abs{\zeta_{ab}^\pm(\zeta)-\zeta-c_{ab}^\pm}\lesssim_{\mathscr D}\underline{c}\alpha(1+\abs{\Re\zeta})e^{-\abs{\Re\zeta}},\quad \text{ when } \pm\Re\zeta>0.
	\end{equation*}
	
	It remains to show that the two holomorphic roots define a single holomorphic map on $\Omega_{\underline{h}}$. For $\abs{\Re\zeta}<1$, both $\Re\zeta$ and $\Re w_-$ belong to bounded intervals. Thus, by \eqref{eq:globaltrialbounds} and \eqref{eq:tailtrial}, the estimates in \eqref{eq:globalnullresidual} with centre $w_-$ hold throughout this region, including $\Re\zeta>0$, and reduce to
	\begin{equation*}
		\abs{Q(\zeta,w_-)}\lesssim_{\mathscr D}\underline{c}\alpha t_*^2,\quad \abs{\partial_w Q(\zeta,w_-)-\partial_w Q^-(\zeta,w_-)}\lesssim_{\mathscr D}\underline{c}\alpha t_*^2.
	\end{equation*}
	By \ref{lem:globalmargin}, $\operatorname{dist}(w_-,\partial\Omega_{\underline{h}})$ is bounded below by a positive constant depending only on $\mathscr D$ in this region. Hence, choosing a fixed sufficiently small radius depending only on $\mathscr D$, the same Taylor estimate and Rouch\'e argument show that $Q(\zeta,\cdot)$ has exactly one simple zero in the corresponding disk centred at $w_-$ for every $\abs{\Re\zeta}<1$. Since $\abs{w_+-w_-}\lesssim_{\mathscr D}\underline{c}\alpha$ and $\rho(\zeta)\lesssim_{\mathscr D}\underline{c}\alpha$, this disk contains the respective roots $\zeta_{ab}^\pm(\zeta)$ whenever they are defined, for sufficiently small $\underline{c}\alpha$. By uniqueness of the zero in this disk and the holomorphic implicit function theorem, the two roots therefore admit a common holomorphic extension across $\Re\zeta=0$. Consequently, they define a holomorphic map $\zeta_{ab}:\Omega_{\underline{h}}\to\Omega_{\underline{h}}$ satisfying $Q(\zeta,\zeta_{ab}(\zeta))=0$. The estimates for $\zeta_{ab}^\pm$ and the distance of the corresponding disks from $\partial\Omega_{\underline{h}}$ give \eqref{eq:shift} and the distance bound in \eqref{eq:rootmargin}.
	
	We now prove (ii). By Lemma~\ref{lem:freetranslation}, for real $\zeta$ the delay $t_a(\zeta)-t_b(w_-)=t_a(\zeta)-t_b(\zeta-\chi)$ is positive. Moreover, by Convention~\ref{conv:globalcentering} and \eqref{eq:impact}, we have $(\bvec_a^--\bvec_b^-)\cdot(\ve_a^--\ve_b^-)=0$, $\abs{\bvec_a^--\bvec_b^-}=t_*$ and $\abs{\ve_a^--\ve_b^-}=v$. Hence 
	\begin{align*}
		\abs{(\ve_a^--\ve_b^-)t_a(\zeta)+\bvec_a^--\bvec_b^-}
		=\sqrt{t_*^2+v^2t_a(\zeta)^2}
		\sim_{\mathscr D}t_*\cosh\zeta
		\sim_{\mathscr D}t_*e^{\abs{\zeta}},
	\end{align*}
	where we used \eqref{eq:timeparam}. Consequently, by Lemma~\ref{lem:freetranslation} and \eqref{eq:retbounds},
	\begin{equation}\label{eq:R0ab}
		t_a(\zeta)-t_b(w_-)\sim_{\mathscr D}t_*e^{\abs{\zeta}},\quad \zeta\in\R.
	\end{equation}
	For complex $\zeta$, by \eqref{eq:timeparam} and $w_-=\zeta-\chi$, we have
	\begin{equation*}
		t_a(\zeta)-t_b(w_-)=(T_a-T_b\cosh\chi)\sinh\zeta+T_b\sinh\chi\cosh\zeta.
	\end{equation*}
	Since the coefficients of $\sinh\zeta$ and $\cosh\zeta$ are real,
	\begin{equation*}
		\Re(t_a(\zeta)-t_b(w_-))=\cos(\Im\zeta)(t_a(\Re\zeta)-t_b(\Re\zeta-\chi)).
	\end{equation*}
	Thus, using $\abs{\Im\zeta}<h_0+h_1<\pi/2$ and the preceding two equations for the upper and lower bounds, we obtain
	\begin{equation}\label{eq:globalfreedelay}
		\abs{t_a(\zeta)-t_b(w_-)}\sim_{\mathscr D}t_*e^{\abs{\Re\zeta}},\quad \zeta\in\Omega_{\underline{h}}.
	\end{equation}
	By \eqref{eq:shift} and \eqref{eq:cpm},
	\begin{equation*}
		\abs{\zeta_{ab}-w_-}\le\abs{\zeta_{ab}-w_\pm}+\abs{w_\pm-w_-}\lesssim_{\mathscr D}\underline{c}\alpha.
	\end{equation*}
	Consequently, by \eqref{eq:timeparam}, and recall $R_{ab}=t_a(\zeta)-t_b(\zeta_{ab})$
	\begin{align}\label{eq:Rab}
		\abs{R_{ab}-(t_a(\zeta)-t_b(w_-))}&=\abs{t_b(\zeta_{ab})-t_b(w_-)}\lesssim_{\mathscr D}t_*e^{\abs{\Re\zeta}}\abs{\zeta_{ab}-w_-}\lesssim_{\mathscr D}\underline{c}\alpha t_*e^{\abs{\Re\zeta}}.
	\end{align}
	Together with \eqref{eq:globalfreedelay}, this gives the first estimate in \eqref{eq:rootgeometry} for sufficiently small $\underline{c}\alpha$. By \eqref{eq:shift}, $\abs{\Re\zeta_{ab}-\Re\zeta}\lesssim_{\mathscr D}1$. Consequently, by \eqref{eq:timeparam}, \eqref{eq:tailtrial} and $\abs{\bvec_a^--\bvec_b^-}=t_*$,
	\begin{align*}
		&\abs{\xx_a(\zeta)-\xx_b(\zeta_{ab})}
		\le\abs{\xx_a(\zeta)-\ve_a^\pm t_a(\zeta)-\bvec_a^-}+\abs{\xx_b(\zeta_{ab})-\ve_b^\pm t_b(\zeta_{ab})-\bvec_b^-}\\
		&+\abs{\ve_a^\pm}\abs{t_a(\zeta)}+\abs{\ve_b^\pm}\abs{t_b(\zeta_{ab})}+\abs{\bvec_a^--\bvec_b^-}\\
		&\lesssim_{\mathscr D}\underline{c}\alpha t_*(1+\abs{\Re\zeta}+\abs{\Re\zeta_{ab}})+\abs{t_a(\zeta)}+\abs{t_b(\zeta_{ab})}+t_*\\
		&\lesssim_{\mathscr D}t_*e^{\abs{\Re\zeta}}+\underline{c}\alpha t_*(1+\abs{\Re\zeta})\lesssim_{\mathscr D}t_*e^{\abs{\Re\zeta}},
	\end{align*}
Dividing by $\abs{R_{ab}}$ gives the second estimate in \eqref{eq:rootgeometry}.
	
	By \eqref{eq:globalnullsecond}, \eqref{eq:shift} and the construction of the root in the disk centred at $w_\pm$,
	\begin{align*}
		\abs{\partial_w Q(\zeta,\zeta_{ab})-\partial_w Q(\zeta,w_\pm)}
		&\lesssim_{\mathscr D}t_*^2e^{2\abs{\Re\zeta}}\abs{\zeta_{ab}-w_\pm}\lesssim_{\mathscr D}\underline{c}\alpha t_*^2(1+\abs{\Re\zeta})e^{\abs{\Re\zeta}}.
	\end{align*}
	Since $(1+\abs{\Re\zeta})e^{-\abs{\Re\zeta}}\le1$, by \eqref{eq:globalnulllower}, for sufficiently small $\underline{c}\alpha$,
	\begin{equation}\label{eq:globalrootderivative}
		\abs{\partial_w Q(\zeta,\zeta_{ab})}\gtrsim_{\mathscr D}t_*^2e^{2\abs{\Re\zeta}}.
	\end{equation}
	Differentiating \eqref{eq:globalnull} with respect to $w$ at fixed $\zeta$ and evaluating at $w=\zeta_{ab}$, using $\xx_b'=t_b'\ve_b$, we obtain
	\begin{equation}\label{eq:globalnullderivative}
		\partial_w Q(\zeta,\zeta_{ab})=-2R_{ab}t_b'(\zeta_{ab})(1-\nn_{ab}\cdot\ve_b(\zeta_{ab})).
	\end{equation}
	By \eqref{eq:margin}, \eqref{eq:shift} and the first estimate in \eqref{eq:rootgeometry}, we have
	\begin{equation*}
		\abs{R_{ab}t_b'(\zeta_{ab})}\sim_{\mathscr D}t_*^2e^{2\abs{\Re\zeta}}.
	\end{equation*}
	Together with \eqref{eq:globalrootderivative} and \eqref{eq:globalnullderivative}, this gives the last estimate in \eqref{eq:rootgeometry} and completes the proof of (ii).
	
	For real $\zeta$, the centres $w_\pm$ are real, and $Q(\zeta,\overline{w})=\overline{Q(\zeta,w)}$ by the reality of the reconstructed quantities on $\R$. By uniqueness of the root in the corresponding disk, $\zeta_{ab}(\zeta)$ is real. Moreover, by \eqref{eq:R0ab} and \eqref{eq:Rab}, $R_{ab}>0$ for sufficiently small $\underline{c}\alpha$. Since $Q(\zeta,\zeta_{ab})=0$, we therefore have
	\begin{equation*}
		t_a(\zeta)-t_b(\zeta_{ab})=\abs{\xx_a(\zeta)-\xx_b(\zeta_{ab})}.
	\end{equation*}
	By \eqref{eq:globaltrialbounds}, the real velocities are uniformly bounded by a constant smaller than $1$ for sufficiently small $\underline{c}\alpha$. Hence, by Lemma~\ref{lem:retbounds}, $t_b(\zeta_{ab}(\zeta))$ is the unique retarded time at $t=t_a(\zeta)$.
	
	It remains to prove (iii). Consider
	\begin{equation*}
		\underline{\eta}_s=(1-s)\underline{\widetilde\eta}+s\underline{\eta}\in\Bcal_{\underline{c},\alpha},\quad 0\le s\le1,
	\end{equation*}
	and denote the corresponding quantities by a subscript $s$. By \eqref{eq:reconstruct}, $\partial_s\xx_{a,s}=\xx_a-\widetilde{\xx}_a$, $a=1,2$. Differentiating $Q_s(\zeta,w)$ with respect to $s$ at fixed $\zeta$ and $w$, we obtain
	\begin{align*}
		\partial_s Q_s(\zeta,w)&=-2(\xx_{a,s}(\zeta)-\xx_{b,s}(w))\big[(\xx_a-\widetilde{\xx}_a)(\zeta)-(\xx_b-\widetilde{\xx}_b)(w)\big].
	\end{align*}
	By \eqref{eq:rootgeometry},
	\begin{equation*}
		\abs{\xx_{a,s}(\zeta)-\xx_{b,s}(\zeta_{ab,s})}=\abs{R_{ab,s}\nn_{ab,s}}\lesssim_{\mathscr D}t_*e^{\abs{\Re\zeta}}.
	\end{equation*}
	Moreover, by \eqref{eq:trialdiff} and \eqref{eq:shift},
	\begin{align*}
		&\abs{(\xx_a-\widetilde{\xx}_a)(\zeta)-(\xx_b-\widetilde{\xx}_b)(\zeta_{ab,s})}\lesssim_{\mathscr D}t_*\norm{\underline{\eta}-\underline{\widetilde\eta}}\times\begin{cases}(1+\abs{\Re\zeta})e^{-\abs{\Re\zeta}},&\Re\zeta\le0,\\ e^{\abs{\Re\zeta}},&\Re\zeta\ge0.\end{cases}
	\end{align*}
	Here we used that $\abs{\Re\zeta_{ab,s}-\Re\zeta}\lesssim_{\mathscr D}1$. Consequently,
	\begin{equation*}
		\abs{\partial_s Q_s(\zeta,\zeta_{ab,s})}\lesssim_{\mathscr D}t_*^2\norm{\underline{\eta}-\underline{\widetilde\eta}}\times\begin{cases}1+\abs{\Re\zeta},&\Re\zeta\le0,\\ e^{2\abs{\Re\zeta}},&\Re\zeta\ge0.\end{cases}
	\end{equation*}
	The centres of the root disks depend continuously on $s$ by \eqref{eq:reconstruct}, \eqref{eq:tailtrial} and the definition of $c_{ab}^+$. By uniqueness of the root in these disks and the implicit function theorem, $\zeta_{ab,s}(\zeta)$ is continuously differentiable in $s$. Differentiating $Q_s(\zeta,\zeta_{ab,s}(\zeta))=0$ with respect to $s$, by \eqref{eq:globalrootderivative} and the preceding estimate, we have
	\begin{equation}\label{eq:zetaabs}
		\abs{\partial_s\zeta_{ab,s}}=\abs{\frac{\partial_s Q_s(\zeta,\zeta_{ab,s})}{\partial_w Q_s(\zeta,\zeta_{ab,s})}}\lesssim_{\mathscr D}\norm{\underline{\eta}-\underline{\widetilde\eta}}\times\begin{cases}(1+\abs{\Re\zeta})e^{-2\abs{\Re\zeta}},&\Re\zeta\le0,\\1,&\Re\zeta\ge0.\end{cases}
	\end{equation}
	Integrating over $0\le s\le1$ gives \eqref{eq:rootdiff}.
\end{proof}

\begin{remark}\label{rem:zetaabs}
		Consider the interpolation $\underline{\eta}_s$ in the proof of Lemma~\ref{lem:root} and the corresponding $\zeta_{ab,s}$. By \eqref{eq:rootmargin},
		a closed disk of radius $c_{\mathscr D}e^{-\abs{\Re\zeta}/2}$ about every $\zeta_{ab,s}$ lies in $\Omega_{\underline{h}}$, with $e^{\abs{\Re w}}\sim_{\mathscr D}e^{\abs{\Re\zeta}}$ and $W(\Re w)\sim_{\mathscr D}W(\Re\zeta)$ for every $w$ in the disk by \eqref{eq:shift}. Moreover, by \eqref{eq:margin} and \eqref{eq:shift}, $\abs{t_b'(\zeta_{ab,s})}\sim_{\mathscr D}t_*e^{\abs{\Re\zeta}}$.
\end{remark}

For $\underline{\eta}\in\Bcal_{\underline{c},\alpha}$ we use the quantities in Definition~\ref{def:globalreconstruct} and the retarded arguments in Lemma~\ref{lem:root}. In the following, $\underline{c}\alpha$ is sufficiently small in terms of $\mathscr D$. By \eqref{eq:globaltrialbounds}, $1-\ve_a(\zeta)\cdot\ve_a(\zeta)$ is uniformly close to $(\gamma_a^-)^{-2}>0$, so that the Lorentz factors are holomorphic. Implicit differentiation of \eqref{eq:globalnull} gives \eqref{eq:retderivative} with $t=t_a(\zeta)$, $t'=t_b(\zeta_{ab}(\zeta))$ and coordinate-time derivatives given by Definition~\ref{def:globaltime}. Hence the formulas in Lemma~\ref{lem:fieldderivatives} extend holomorphically to $\Omega_{\underline{h}}$ under Convention~\ref{conv:D}. 
\begin{lemma}[Estimates at retarded arguments]\label{lem:delayed}
	Let $\underline{\eta},\underline{\widetilde\eta}\in\Bcal_{\underline{c},\alpha}$ satisfy the hypotheses of Lemma~\ref{lem:root}. Write $\Delta$ for differences at the same receiving argument $\zeta$ and at the respective retarded arguments $\zeta_{ab}(\zeta)$ and $\widetilde\zeta_{ab}(\zeta)$, abbreviated to $\zeta_{ab}$ and $\widetilde\zeta_{ab}$. Then
	\begin{equation}\label{eq:globalretardedgeometry}
		\begin{aligned}
			&|\Delta\ve_a(\zeta)|+|\Delta\ve_b(\zeta_{ab})|+|\Delta\nn_{ab}|+\frac{|\Delta R_{ab}|}{t_*e^{\abs{\Re\zeta}}}\lesssim_{\mathscr D}\norm{\underline{\eta}-\underline{\widetilde\eta}}\times\begin{cases}(1+\abs{\Re\zeta})e^{-2\abs{\Re\zeta}},&\Re\zeta\le0,\\1,&\Re\zeta\ge0.\end{cases}
		\end{aligned}
	\end{equation}
	Moreover,
	\begin{equation}\label{eq:globaldelayedbounds}
		|\ww_b(\zeta_{ab})|\lesssim_{\mathscr D}(t_*)^{-1}\underline{c}\alpha e^{-2\abs{\Re\zeta}},\quad |\jerk_b(\zeta_{ab})|\lesssim_{\mathscr D}(t_*)^{-2}\underline{c}\alpha e^{-5\abs{\Re\zeta}/2},
	\end{equation}
	and the differences of $\ww_b$ and $\jerk_b$ at the respective retarded arguments satisfy
	\begin{align}\label{eq:deltaj}
		|\Delta\ww_b(\zeta_{ab})|&\lesssim_{\mathscr D}(t_*)^{-1}\norm{\underline{\eta}-\underline{\widetilde\eta}}\times\begin{cases}W(\Re\zeta),&\Re\zeta\le0,\\e^{-2\abs{\Re\zeta}}+\underline{c}\alpha e^{-3\abs{\Re\zeta}/2},&\Re\zeta\ge0,\end{cases}\\
		|\Delta\jerk_b(\zeta_{ab})|&\lesssim_{\mathscr D}(t_*)^{-2}\norm{\underline{\eta}-\underline{\widetilde\eta}}\times\begin{cases}W(\Re\zeta),&\Re\zeta\le0,\\e^{-5\abs{\Re\zeta}/2}+\underline{c}\alpha e^{-2\abs{\Re\zeta}},&\Re\zeta\ge0.\end{cases}\nonumber
	\end{align}
\end{lemma}
\begin{proof}
	We use the interpolation $\underline{\eta}_s$ in the proof of Lemma~\ref{lem:root}.

	 By \eqref{eq:timeparam}, $\partial_s R_{ab,s}=-t_b'(\zeta_{ab,s})\partial_s\zeta_{ab,s}$. By \eqref{eq:reconstruct} and Definition~\ref{def:globaltime},
	\begin{align*}
		\frac{\dd}{\dd s}\xx_{b,s}(\zeta_{ab,s})&=(\xx_b-\widetilde{\xx}_b)(\zeta_{ab,s})+t_b'(\zeta_{ab,s})\ve_{b,s}(\zeta_{ab,s})\partial_s\zeta_{ab,s},\\
		\frac{\dd}{\dd s}\ve_{b,s}(\zeta_{ab,s})&=(\ve_b-\widetilde{\ve}_b)(\zeta_{ab,s})+t_b'(\zeta_{ab,s})\ww_{b,s}(\zeta_{ab,s})\partial_s\zeta_{ab,s}.
	\end{align*}
	 By \eqref{eq:globaltrialbounds} and \ref{rem:zetaabs}, $ \abs{t_b'(\zeta_{ab,s})\ww_{b,s}(\zeta_{ab,s})}\lesssim_{\mathscr D}\underline{c}\alpha e^{-\abs{\Re\zeta}}$, thus integrating the identity for $\partial_s(\ve_{b,s}(\zeta_{ab,s}))$ gives
	\begin{align*}
		\abs{\Delta\ve_b(\zeta_{ab})}&\lesssim_{\mathscr D}\int_0^1\abs{(\ve_b-\widetilde{\ve}_b)(\zeta_{ab,s})}\,\dd s+\underline{c}\alpha e^{-\abs{\Re\zeta}}\int_0^1\abs{\partial_s\zeta_{ab,s}}\,\dd s.
	\end{align*}
	By \eqref{eq:globaltrialbounds} and \ref{rem:zetaabs} again, $\abs{t_b'(\zeta_{ab,s})\ve_{b,s}(\zeta_{ab,s})}\lesssim_{\mathscr D}t_*e^{\abs{\Re\zeta}}$. As $R_{ab}\nn_{ab}=\xx_a(\zeta)-\xx_b(\zeta_{ab})$ by \ref{lem:root}\ref{item:rootR}, integrating the position displacements corresponding identity gives
	\begin{align*}
		\frac{\abs{\Delta(R_{ab}\nn_{ab})}}{t_*e^{\abs{\Re\zeta}}}
		\lesssim_{\mathscr D}\frac{\abs{(\xx_a-\widetilde{\xx}_a)(\zeta)}}{t_*e^{\abs{\Re\zeta}}}\quad+\int_0^1\frac{\abs{(\xx_b-\widetilde{\xx}_b)(\zeta_{ab,s})}}{t_*e^{\abs{\Re\zeta}}}\,\dd s+\int_0^1\abs{\partial_s\zeta_{ab,s}}\,\dd s.
	\end{align*}	
	By \ref{lem:root}\ref{item:rootR}, integrating the identity for $\partial_s R_{ab,s}$ over $0\le s\le1$, we obtain $\Delta R_{ab}=-\int_0^1t_b'(\zeta_{ab,s})\partial_s\zeta_{ab,s}\,\dd s$.
	By \eqref{eq:shift} and \eqref{eq:margin},
	\begin{equation*}
		\abs{\Delta R_{ab}}\lesssim_{\mathscr D}t_*e^{\abs{\Re\zeta}}\int_0^1\abs{\partial_s\zeta_{ab,s}}\,\dd s.
	\end{equation*}	
By \ref{rem:zetaabs}, the weights in \eqref{eq:trialdiff} evaluated at $\zeta$ and $\zeta_{ab,s}$ are comparable and uniform in $s$. If their real parts have different signs, both belong to bounded intervals and the corresponding weights are still comparable. Hence by \eqref{eq:trialdiff}, the estimate for $\partial_s\zeta_{ab,s}$ in \eqref{eq:zetaabs} and $\underline{c}\alpha\le1$, the preceding estimates give the estimates for $	\abs{\Delta\ve_b(\zeta_{ab})}$, $\abs{\Delta R_{ab}}$, $\abs{\Delta(R_{ab}\nn_{ab})}$ in \eqref{eq:globalretardedgeometry} then follow.	
	Finally, the identity $\Delta(R_{ab}\nn_{ab})=R_{ab}\Delta\nn_{ab}+\Delta R_{ab}\widetilde{\nn}_{ab}$ gives
	\begin{equation*}
		\Delta\nn_{ab}=\frac{\Delta(R_{ab}\nn_{ab})}{R_{ab}}-\frac{\Delta R_{ab}}{R_{ab}}\widetilde{\nn}_{ab}.
	\end{equation*}
	By \eqref{eq:rootgeometry}, $\abs{R_{ab}}\sim_{\mathscr D}t_*e^{\abs{\Re\zeta}}$ and $\abs{\widetilde{\nn}_{ab}}\lesssim_{\mathscr D}1$, and 
	\begin{equation*}
		\abs{\Delta\nn_{ab}}\lesssim_{\mathscr D}\frac{\abs{\Delta(R_{ab}\nn_{ab})}+\abs{\Delta R_{ab}}}{t_*e^{\abs{\Re\zeta}}}.
	\end{equation*}
	The estimate for $\abs{\Delta\nn_{ab}}$ in \eqref{eq:globalretardedgeometry} follows. Together with the estimate for $\Delta\ve_a(\zeta)$ in \eqref{eq:trialdiff}, this proves \eqref{eq:globalretardedgeometry}.
	
 Cauchy's estimates applied to \eqref{eq:globaltrialbounds} give
	\begin{align}\label{eq:globalcauchy}
		|\ww_{b,s}'(\zeta_{ab,s})|\lesssim_{\mathscr D}\underline{c}\alpha t_*^{-1}e^{-3\abs{\Re\zeta}/2},\quad
		|\ww_{b,s}''(\zeta_{ab,s})|\lesssim_{\mathscr D}\underline{c}\alpha t_*^{-1}e^{-\abs{\Re\zeta}}.
	\end{align}
	By \eqref{eq:globaltrialbounds} and \ref{rem:zetaabs},
	\begin{equation*}
		\abs{\ww_{b,s}(\zeta_{ab,s})}\lesssim_{\mathscr D}\underline{c}\alpha t_*^{-1}e^{-2\abs{\Re\zeta_{ab,s}}}\lesssim_{\mathscr D}\underline{c}\alpha t_*^{-1}e^{-2\abs{\Re\zeta}}.
	\end{equation*}
	Moreover, by \ref{rem:zetaabs}, \eqref{eq:globaljerk} and the first estimate in \eqref{eq:globalcauchy},
	\begin{align*}
		\abs{\jerk_{b,s}(\zeta_{ab,s})}
		=\frac{\abs{\ww_{b,s}'(\zeta_{ab,s})}}{\abs{t_b'(\zeta_{ab,s})}}\lesssim_{\mathscr D}\underline{c}\alpha t_*^{-2}e^{-5\abs{\Re\zeta}/2}.
	\end{align*}
	Taking $s=1$ in the preceding two estimates proves \eqref{eq:globaldelayedbounds}. On the other hand, differentiating \eqref{eq:globaljerk} with respect to $w$, we obtain
	\begin{equation*}
		\jerk_{b,s}'(w)=\frac{\ww_{b,s}''(w)}{t_b'(w)}-\frac{\ww_{b,s}'(w)t_b''(w)}{(t_b'(w))^2}.
	\end{equation*}
	By \eqref{eq:timeparam} and \eqref{eq:shift}, $\abs{t_b''(\zeta_{ab,s})}=\abs{t_b(\zeta_{ab,s})}\lesssim_{\mathscr D}t_*e^{\abs{\Re\zeta}}$. Thus, by \eqref{eq:globalcauchy} and \eqref{eq:margin}
	\begin{equation}\label{eq:globaljerkderivative}
		\abs{\jerk_{b,s}'(\zeta_{ab,s})}\lesssim_{\mathscr D}\underline{c}\alpha t_*^{-2}\left(e^{-2\abs{\Re\zeta}}+e^{-5\abs{\Re\zeta}/2}\right)\lesssim_{\mathscr D}\underline{c}\alpha t_*^{-2}e^{-2\abs{\Re\zeta}}.
	\end{equation}
	
	By \ref{rem:zetaabs}, \eqref{eq:globalacceleration} and \eqref{eq:weight}, 
	\begin{equation*}
		\abs{(\ww_b-\widetilde{\ww}_b)(\zeta_{ab,s})}\lesssim_{\mathscr D}t_*^{-1}W(\Re\zeta)\norm{\underline{\eta}-\underline{\widetilde\eta}}.
	\end{equation*}
	Moreover, applying Cauchy's estimate to $\eta_b-\widetilde{\eta}_b$ on the same disk gives
	\begin{equation*}
		\abs{(\eta_b'-\widetilde{\eta}_b')(\zeta_{ab,s})}\lesssim_{\mathscr D}t_*^{-1}W(\Re\zeta)e^{\abs{\Re\zeta}/2}\norm{\underline{\eta}-\underline{\widetilde\eta}}.
	\end{equation*}
	By \ref{rem:zetaabs} and \eqref{eq:globaljerk} we then obtain
	\begin{equation*}
		\abs{(\jerk_b-\widetilde{\jerk}_b)(\zeta_{ab,s})}\lesssim_{\mathscr D}t_*^{-2}W(\Re\zeta)e^{-\abs{\Re\zeta}/2}\norm{\underline{\eta}-\underline{\widetilde\eta}}.
	\end{equation*}
	Now by \eqref{eq:reconstruct}, differentiating with respect to $s$ gives
	\begin{align*}
		\partial_s(\ww_{b,s}(\zeta_{ab,s}))&=(\ww_b-\widetilde{\ww}_b)(\zeta_{ab,s})+\ww_{b,s}'(\zeta_{ab,s})\partial_s\zeta_{ab,s},\\
		\partial_s(\jerk_{b,s}(\zeta_{ab,s}))&=(\jerk_b-\widetilde{\jerk}_b)(\zeta_{ab,s})+\jerk_{b,s}'(\zeta_{ab,s})\partial_s\zeta_{ab,s}.
	\end{align*}
	Integrating over $0\le s\le1$ and using the preceding estimates, we obtain
	\begin{align*}
		\abs{\Delta\ww_b(\zeta_{ab})}&\lesssim_{\mathscr D}t_*^{-1}W(\Re\zeta)\norm{\underline{\eta}-\underline{\widetilde\eta}}+\int_0^1\abs{\ww_{b,s}'(\zeta_{ab,s})}\abs{\partial_s\zeta_{ab,s}}\,\dd s,\\
		\abs{\Delta\jerk_b(\zeta_{ab})}&\lesssim_{\mathscr D}t_*^{-2}W(\Re\zeta)e^{-\abs{\Re\zeta}/2}\norm{\underline{\eta}-\underline{\widetilde\eta}}+\int_0^1\abs{\jerk_{b,s}'(\zeta_{ab,s})}\abs{\partial_s\zeta_{ab,s}}\,\dd s.
	\end{align*}	
	By \eqref{eq:globalcauchy} and the estimate for $\partial_s\zeta_{ab,s}$ in \eqref{eq:zetaabs}, we can estimate 
	\begin{align*}
		\int_0^1\abs{\ww_{b,s}'(\zeta_{ab,s})}\abs{\partial_s\zeta_{ab,s}}\,\dd s
		\lesssim_{\mathscr D}\underline{c}\alpha t_*^{-1}\norm{\underline{\eta}-\underline{\widetilde\eta}}\begin{cases}(1+\abs{\Re\zeta})e^{-7\abs{\Re\zeta}/2},&\Re\zeta\le0,\\e^{-3\abs{\Re\zeta}/2},&\Re\zeta\ge0.\end{cases}
	\end{align*}
	Consequently, by the definition of $W$ in \eqref{eq:weight}, we have the first estimate in \eqref{eq:deltaj}.
Similarly, by \eqref{eq:globaljerkderivative} and \eqref{eq:zetaabs},
	\begin{align*}
		\int_0^1\abs{\jerk_{b,s}'(\zeta_{ab,s})}\abs{\partial_s\zeta_{ab,s}}\,\dd s
		\lesssim_{\mathscr D}\underline{c}\alpha t_*^{-2}\norm{\underline{\eta}-\underline{\widetilde\eta}}\begin{cases}(1+\abs{\Re\zeta})e^{-4\abs{\Re\zeta}},&\Re\zeta\le0,\\e^{-2\abs{\Re\zeta}},&\Re\zeta\ge0.\end{cases}
	\end{align*}
	By \eqref{eq:weight}, we complete the proof of \eqref{eq:deltaj}.
\end{proof}

\begin{definition}\label{def:globalmap}
	For each $X\in\{\mathrm F,\mathrm V,\mathrm S\}$ and $\underline{\eta}\in\Bcal_{\underline{c},\alpha}$, define $\Phi^X=(\Phi^X_1,\Phi^X_2)$ by
	\begin{equation}\label{eq:fixedmap}
		\begin{aligned}
			\Phi_a^X(\underline{\eta})(\zeta)&=\frac{e_a}{m_a\gamma_a(\zeta)}\Lcal(\ve_a(\zeta);\EE_b,\HH_b)+\ww_a^{{\rm self},X}-\ww_a^0(\zeta),\quad \{a,b\}=\{1,2\}.
		\end{aligned}
	\end{equation}
	Here $\ww^{{\rm self},X}_a$ is given by \eqref{eq:hmodels}. The right-hand side of \eqref{eq:models} is evaluated on the reconstructed worldlines \eqref{eq:reconstruct}, at receiving time \eqref{eq:timeparam} and the retarded argument in Lemma~\ref{lem:root}. The reference acceleration $\ww_a^0(\zeta)$ is given by \eqref{eq:reference}. By Lemmas~\ref{lem:trial} and \ref{lem:root}, $\Phi_a^X(\underline{\eta})$ is holomorphic in $\Omega_{\underline{h}}$ and real on $\R$. By \eqref{eq:globalacceleration}, a fixed point of $\Phi^X$ gives a solution of \eqref{eq:models} on the real axis.
\end{definition}

\begin{lemma}[Contraction estimates]\label{lem:contraction}
	Under the hypotheses of Lemma~\ref{lem:root}, suppose $0\le\tau\le1$. There exist $C,C_0>0$ depending only on $\mathscr D$ such that, for $\underline{c}\alpha$ sufficiently small, $\underline{\eta},\underline{\widetilde\eta}\in\Bcal_{\underline{c},\alpha}$ and $X\in\{\mathrm F,\mathrm V,\mathrm S\}$,
	\begin{align}\label{eq:contraction}
		\norm{\Phi^X(0)}&\le C_0\alpha,\quad
		\norm{\Phi^X(\underline{\eta})-\Phi^X(\underline{\widetilde\eta})}\le C\alpha(1+\tau+\tau \alpha)\norm{\underline{\eta}-\underline{\widetilde\eta}}.
	\end{align}
\end{lemma}
\begin{proof}
First take $\underline{\eta}=0$. Then $\xx_a=\xx_a^0$, $\ve_a=\ve_a^0$ and $\ww_a=\ww_a^0$, $a=1,2$, by \eqref{eq:globalacceleration} and \eqref{eq:reconstruct}. Since $0\in\Bcal_{1,\alpha}$, all estimates in Lemmas~\ref{lem:trial}, \ref{lem:root} and \ref{lem:delayed} can be applied with $\underline{c}=1$.

We first consider sufficiently negative $\Re\zeta$, e.g. $\Re\zeta\le -5$. As in the proof of Proposition~\ref{prop:conditional}, we compare the reconstructed trajectories with the homogeneous incoming free lines $\ve_a^-t$, $a=1,2$. By \eqref{eq:varrhoij}, the retarded coordinate time on these free lines at $t=t_a(\zeta)$ is $\varrho_{ab}^-t_a(\zeta)$. On the other hand, by \eqref{eq:translation}, the retarded coordinate time on the incoming free lines with offsets in \eqref{eq:comparisonfreegeometry} is $t_b(\zeta-\chi)$. Recall by \eqref{eq:varrhoij} and \eqref{eq:timeparam}, we have $\varrho_{ab}^-=\frac{\gamma_b^-}{\gamma_a^-}e^\chi=\frac{T_b}{T_a}e^\chi$.
Consequently, by \eqref{eq:timeparam}, the difference of the two retarded time is
\begin{align*}
	t_b(\zeta-\chi)-\varrho_{ab}^-t_a(\zeta)
	=\frac{T_b}{2}(e^{\zeta-\chi}-e^{-\zeta+\chi})-\frac{T_b}{2}e^\chi(e^\zeta-e^{-\zeta})
	=-T_b\sinh\chi\,e^\zeta.
\end{align*}
Since by \eqref{eq:timeparam} $T_b\sim_{\mathscr D}t_*$, this gives
\begin{equation*}
	\abs{t_b(\zeta-\chi)-\varrho_{ab}^-t_a(\zeta)}\lesssim_{\mathscr D}t_*e^{-\abs{\Re\zeta}}.
\end{equation*}
Moreover, by \eqref{eq:shift} with $\underline{c}=1$ and \eqref{eq:timeparam},
\begin{align*}
	\abs{t_b(\zeta_{ab})-t_b(\zeta-\chi)}
	\lesssim_{\mathscr D}t_*e^{\abs{\Re\zeta}}\abs{\zeta_{ab}-(\zeta-\chi)}
	\lesssim_{\mathscr D}\alpha t_*(1+\abs{\Re\zeta}).
\end{align*}
Combining the two estimates for the retarded coordinate times gives
\begin{align*}
	\abs{t_b(\zeta_{ab})-\varrho_{ab}^-t_a(\zeta)}
	\lesssim_{\mathscr D}t_*(1+\abs{\Re\zeta}).
\end{align*}
As in the proof of Proposition~\ref{prop:conditional}, we write
\begin{equation*}
	R^-=(1-\varrho_{ab}^-)t_a(\zeta),\quad \nn^-=\frac{(\ve_a^--\varrho_{ab}^-\ve_b^-)t_a(\zeta)}{R^-}.
\end{equation*}
By \eqref{eq:timeparam}, \eqref{eq:varrhoij} and \eqref{eq:rootgeometry},
\begin{equation}\label{eq:RabR-}
	\abs{R_{ab}}\sim_{\mathscr D}\abs{R^-}\sim_{\mathscr D}t_*e^{\abs{\Re\zeta}}.
\end{equation}
As in \ref{lem:root}\ref{item:rootR}, $R_{ab}=t_a(\zeta)-t_b(\zeta_{ab})$, the preceding comparison of the retarded coordinate times gives
\begin{equation*}
	\abs{R_{ab}-R^-}=\abs{t_b(\zeta_{ab})-\varrho_{ab}^-t_a(\zeta)}\lesssim_{\mathscr D}t_*(1+\abs{\Re\zeta}).
\end{equation*}
We next compare the corresponding position displacements. By \eqref{eq:tailtrial} with $\underline{c}=1$,
\begin{align*}
	\abs{\xx_a(\zeta)-\ve_a^-t_a(\zeta)-\bvec_a^-}
	+
	\abs{\xx_b(\zeta_{ab})-\ve_b^-t_b(\zeta_{ab})-\bvec_b^-}
	\lesssim_{\mathscr D}\alpha t_*(1+\abs{\Re\zeta}),
\end{align*}
where we again used \ref{rem:zetaabs}. By the definitions of $R_{ab}\nn_{ab}=\xx_a(\zeta)-\xx_b(\zeta_{ab})$ in \ref{lem:root}\ref{item:rootR} and $R^-\nn^-=(\ve_a^--\varrho_{ab}^-\ve_b^-)t_a(\zeta)$, we have
\begin{align*}
	R_{ab}\nn_{ab}-R^-\nn^-
	=&\xx_a(\zeta)-\ve_a^-t_a(\zeta)-\bvec_a^--(\xx_b(\zeta_{ab})-\ve_b^-t_b(\zeta_{ab})-\bvec_b^-)\\
	&+\bvec_a^--\bvec_b^- -\ve_b^-(t_b(\zeta_{ab})-\varrho_{ab}^-t_a(\zeta)).
\end{align*}
Consequently, by the preceding estimates and $\abs{\bvec_a^--\bvec_b^-}=t_*$,
\begin{equation*}
	\abs{R_{ab}\nn_{ab}-R^-\nn^-}\lesssim_{\mathscr D}t_*(1+\abs{\Re\zeta}).
\end{equation*}
Using
\begin{equation*}
	\nn_{ab}-\nn^-=\frac{R_{ab}\nn_{ab}-R^-\nn^-}{R_{ab}}-\frac{R_{ab}-R^-}{R_{ab}}\nn^-,
\end{equation*}
and the preceding bounds on $R_{ab}$, $R^-$ and their difference, we obtain
\begin{equation*}
	\abs{\nn_{ab}-\nn^-}\lesssim_{\mathscr D}(1+\abs{\Re\zeta})e^{-\abs{\Re\zeta}}.
\end{equation*}
Similarly,
\begin{align*}
	\abs{R_{ab}^{-2}-(R^-)^{-2}}
	&=\frac{\abs{R_{ab}-R^-}\abs{R_{ab}+R^-}}{\abs{R_{ab}}^2\abs{R^-}^2}
	\lesssim_{\mathscr D}t_*^{-2}(1+\abs{\Re\zeta})e^{-3\abs{\Re\zeta}}.
\end{align*}
Finally, by \eqref{eq:tailtrial} with $\underline{c}=1$ and \eqref{eq:shift},
\begin{equation*}
	\abs{\ve_a(\zeta)-\ve_a^-}+\abs{\ve_b(\zeta_{ab})-\ve_b^-}\lesssim_{\mathscr D}\alpha e^{-\abs{\Re\zeta}}.
\end{equation*}

We again use that $\EE_{b,-}^v$ and $\HH_{b,-}^v$ denote the velocity fields of the homogeneous incoming free lines $\ve_a^-t$, $a=1,2$.. By \eqref{eq:lw}, the coefficients of $e_bR_{ab}^{-2}$ in $\EE_b^v$ and $\HH_b^v$ depend on $\nn_{ab}$ and $\ve_b(\zeta_{ab})$, and their denominators are bounded away from zero by \eqref{eq:rootgeometry}. Thus, as in the derivation of \eqref{eq:preliminaryF}, by the three preceding inequalities and \eqref{eq:RabR-}
\begin{align*}
	&\abs{\EE_b^v-\EE_{b,-}^v}+\abs{\HH_b^v-\HH_{b,-}^v}\\
	\lesssim_{\mathscr D}&|e_b|\abs{R_{ab}^{-2}-(R^-)^{-2}}+|e_b|\abs{R^-}^{-2}\big(\abs{\nn_{ab}-\nn^-}+\abs{\ve_b(\zeta_{ab})-\ve_b^-}\big)\\
	\lesssim_{\mathscr D}&|e_b|t_*^{-2}(1+\abs{\Re\zeta})e^{-3\abs{\Re\zeta}}.
\end{align*}
Moreover, by \eqref{eq:lw} and the bounds on $R_{ab}$ and $R^-$ in \eqref{eq:RabR-},
\begin{equation*}
	\abs{\EE_b^v}+\abs{\HH_b^v}+\abs{\EE_{b,-}^v}+\abs{\HH_{b,-}^v}\lesssim_{\mathscr D}|e_b|t_*^{-2}e^{-2\abs{\Re\zeta}}.
\end{equation*}
Consequently, by \eqref{eq:L}, the preceding estimates for fields and for $\ve_a(\zeta)-\ve_a^-$, (recall \eqref{eq:smallparams} and \eqref{eq:weight})
\begin{align*}
	&\abs{\frac{e_a}{m_a\gamma_a(\zeta)}\Lcal(\ve_a(\zeta);\EE_b^v,\HH_b^v)-\frac{e_a}{m_a\gamma_a^-}\Lcal(\ve_a^-;\EE_{b,-}^v,\HH_{b,-}^v)}\\
	&\lesssim_{\mathscr D}\frac{|e_1e_2|}{m_at_*^2}(1+\abs{\Re\zeta})e^{-3\abs{\Re\zeta}}
	\lesssim_{\mathscr D}\alpha t_*^{-1}W(\Re\zeta).
\end{align*}
By the holomorphic continuation of \eqref{eq:freelorentz} with the minus sign and \eqref{eq:reference}, we therefore obtain
\begin{align*}
	&\abs{\frac{e_a}{m_a\gamma_a(\zeta)}\Lcal(\ve_a(\zeta);\EE_b^v,\HH_b^v)-\ww_a^0}\\
	\lesssim&\abs{\frac{e_a}{m_a\gamma_a(\zeta)}\Lcal(\ve_a(\zeta);\EE_b^v,\HH_b^v)+\frac{\CC_a^-}{t_a(\zeta)^2}}+\abs{\ww_a^0+\frac{\CC_a^-}{t_a(\zeta)^2}}\lesssim_{\mathscr D}\alpha t_*^{-1}W(\Re\zeta).
\end{align*}

	We now consider the remaining region $\Re\zeta\ge-10$. Unlike the region $\Re\zeta\le-5$, here $W(\Re\zeta)\sim e^{-2\abs{\Re\zeta}}$ by \eqref{eq:weight}. 
	Therefore, it suffices to estimate the contribution of the monomial $R^{-2}$ and the reference acceleration separately. By Remark~\ref{rem:monomials}, \eqref{eq:rootgeometry} and \eqref{eq:smallparams},
	\begin{align*}
		\abs{\frac{e_a}{m_a\gamma_a(\zeta)}\Lcal(\ve_a;\EE_b^v,\HH_b^v)}
		\lesssim_{\mathscr D}\frac{\abs{e_1e_2}}{m_a}\abs{R}^{-2}
		\lesssim_{\mathscr D}\alpha t_*^{-1}e^{-2\abs{\Re\zeta}}.
	\end{align*}
	Moreover, by \eqref{eq:reference},
	\begin{equation*}
		\abs{\ww_a^0(\zeta)}\lesssim_{\mathscr D}\alpha t_*^{-1}e^{-2\abs{\Re\zeta}}.
	\end{equation*}
Thus for all $\zeta\in\Omega_{\underline{h}}$, we now have
	\begin{equation*}
		\abs{\frac{e_a}{m_a\gamma_a(\zeta)}\Lcal(\ve_a(\zeta);\EE_b^v,\HH_b^v)-\ww_a^0}\lesssim_{\mathscr D}\alpha t_*^{-1}W(\Re\zeta).
	\end{equation*}
	
	 Use the notation of Remark~\ref{rem:monomials}, with $\ve_b,\ww_b,\jerk_b$ evaluated at $\zeta_{ab}$. By \eqref{eq:rootgeometry} and \eqref{eq:globaldelayedbounds} with $\underline{c}=1$,
	\begin{equation*}
		|R|\sim_{\mathscr D}t_*e^{\abs{\Re\zeta}},\quad |\ww_b|\lesssim_{\mathscr D}\alpha t_*^{-1}e^{-2\abs{\Re\zeta}},\quad |\jerk_b|\lesssim_{\mathscr D}\alpha t_*^{-2}e^{-5\abs{\Re\zeta}/2}.
	\end{equation*}
	The term with $R^{-2}$ in the first row of \eqref{eq:monomials} has been controlled as the velocity fields estimated above. By $\alpha\le1$, the remaining monomials in the three rows satisfy, respectively,
	\begin{align*}
		|\ww_b|\,|R|^{-1}&\lesssim_{\mathscr D}\alpha t_*^{-2}e^{-3\abs{\Re\zeta}},\\
		|R|^{-3}+|\ww_b|\,|R|^{-2}+|\ww_b|^2|R|^{-1}+|\jerk_b|\,|R|^{-1}&\lesssim_{\mathscr D}t_*^{-3}e^{-3\abs{\Re\zeta}},\\
		|R|^{-4}+|\ww_b|\,|R|^{-3}+|\ww_b|^2|R|^{-2}&\lesssim_{\mathscr D}t_*^{-4}e^{-4\abs{\Re\zeta}}.
	\end{align*}
	Multiplying these estimates by the respective absolute values of the physical prefactors in \eqref{eq:monomials}, and recall \eqref{eq:smallparams}, the preceding estimates give 
\begin{equation*}
	|\Phi_a^X(0)(\zeta)|\lesssim_{\mathscr D}\alpha(1+\alpha+\tau+\tau \alpha)t_*^{-1}W(\Re\zeta).
\end{equation*}
  Taking the norm defined in \eqref{eq:weight} and using $\alpha,\tau\le 1$, this gives the first estimate in \eqref{eq:contraction}.

	For the second estimate, use $\Delta$ as in Lemma~\ref{lem:delayed} and we consider the monomials in Remark~\ref{rem:monomials}. By \eqref{eq:rootgeometry} and \eqref{eq:globalretardedgeometry},
	\begin{equation*}
		|\Delta(R^{-k})|\lesssim_{\mathscr D}t_*^{-k}e^{-k\abs{\Re\zeta}}\norm{\underline{\eta}-\underline{\widetilde\eta}}\times\begin{cases}(1+\abs{\Re\zeta})e^{-2\abs{\Re\zeta}},&\Re\zeta\le0,\\1,&\Re\zeta\ge0,\end{cases}\quad k=1,2,3,4.
	\end{equation*}
	In particular, for $k=2,3,4$, by \eqref{eq:weight}
	\begin{equation*}
		|\Delta(R^{-k})|\lesssim_{\mathscr D}t_*^{-k}W(\Re\zeta)\norm{\underline{\eta}-\underline{\widetilde\eta}}.
	\end{equation*}
	By \eqref{eq:weight}, \eqref{eq:deltaj} and \eqref{eq:rootgeometry},
	\begin{align*}
		|R^{-1}\Delta\ww_b|+
		t_*|R^{-1}\Delta\jerk_b|
		\lesssim_{\mathscr D}t_*^{-2}W(\Re\zeta)\norm{\underline{\eta}-\underline{\widetilde\eta}}.
	\end{align*}
	 The same estimates hold with $\widetilde R^{-1}$ in place of $R^{-1}$. Thus, using \eqref{eq:globaldelayedbounds}, the estimate for $\Delta(R^{-k})$ and the product rule for differences, we obtain
	\begin{align*}
		|\Delta(\ww_b R^{-k})|&\lesssim_{\mathscr D}t_*^{1-k}|R^{-1}\Delta\ww_b|+t_*^{-1}\underline{c}\alpha e^{-2\abs{\Re\zeta}}|\Delta(R^{-k})|\\
		&\lesssim_{\mathscr D}t_*^{-k-1}W(\Re\zeta)\norm{\underline{\eta}-\underline{\widetilde\eta}},\quad k=1,2,3,\\
		|\Delta(\ww_b^2 R^{-k})|&\lesssim_{\mathscr D}t_*^{-k}\underline{c}\alpha e^{-2\abs{\Re\zeta}}|R^{-1}\Delta\ww_b|+t_*^{-2}(\underline{c}\alpha)^2e^{-4\abs{\Re\zeta}}|\Delta(R^{-k})|\\
		&\lesssim_{\mathscr D}t_*^{-k-2}W(\Re\zeta)\norm{\underline{\eta}-\underline{\widetilde\eta}},\quad k=1,2,\\
		|\Delta(\jerk_b R^{-1})|&\lesssim_{\mathscr D}|R^{-1}\Delta\jerk_b|+t_*^{-2}\underline{c}\alpha e^{-5\abs{\Re\zeta}/2}|\Delta(R^{-1})|\\
		&\lesssim_{\mathscr D}t_*^{-3}W(\Re\zeta)\norm{\underline{\eta}-\underline{\widetilde\eta}}.
	\end{align*}
	Here, in the terms involving $\Delta(R^{-k})$, the additional exponential factors from \eqref{eq:globaldelayedbounds} ensure that the bounds hold also for $k=1$. 

	Since $\ww_a^0$ cancels in the difference in \eqref{eq:fixedmap}, using again $|e_1e_2|/m_a\le \alpha t_*$ and $\frac{2e_a^2}{3m_a}\le\tau t_*$ from \eqref{eq:smallparams}, by the columns of \eqref{eq:monomials}, we obtain for all three models
	\begin{align*}
		&|\Phi_a^X(\underline{\eta})(\zeta)-\Phi_a^X(\underline{\widetilde\eta})(\zeta)|\lesssim_{\mathscr D}t_*^{-1}W(\Re\zeta)\norm{\underline{\eta}-\underline{\widetilde\eta}}\times\begin{cases}\alpha,&X=\mathrm S,\\\alpha(1+\tau+\tau \alpha),&X=\mathrm V,\mathrm F.\end{cases}
	\end{align*}
	Taking the norm \eqref{eq:weight} proves the second estimate of \eqref{eq:contraction}.
\end{proof}

\subsection*{Global modified scattering map}

\begin{theorem}[Global modified scattering]\label{thm:global}
	Let the incoming data, masses and charges satisfy Convention~\ref{conv:globalcentering}, with $\alpha,\tau$ given by \eqref{eq:smallparams}. There exist $\alpha_0>0$, $\underline{c}\ge1$, strip parameters $0<h_1<h_0$ and $\beta<1$, depending only on $\mathscr D_v$ in Notation~\ref{not:globaldata}, such that if $0<\alpha\le \alpha_0$ and $0\le\tau\le1$, then for each $X\in\{\mathrm F,\mathrm V,\mathrm S\}$ the system \eqref{eq:models} has a global real-analytic solution with the prescribed incoming data. It is unique in the class of trajectories reconstructed from $\Bcal_{\underline{c},\alpha}$ by \eqref{eq:reconstruct}, in the time and spatial coordinates fixed in Convention~\ref{conv:globalcentering}. For every $t\in\R$ and $a=1,2$,
	\begin{align}\label{eq:globaldecay}
		r(t)&\ge\tfrac12\sqrt{t_*^2+v^2t^2},\quad |\ve_a(t)|\le\beta,\quad |\ve_a(t)-\ve_a^-|\lesssim_{\mathscr{D}_v} \alpha,\\
		|\ww_a(t)|&\lesssim_{\mathscr{D}_v} \alpha t_*^{-1}(1+|t|/t_*)^{-2},\quad |\jerk_a(t)|\lesssim_{\mathscr{D}_v} \alpha t_*^{-2}(1+|t|/t_*)^{-3}.\nonumber
	\end{align}
	Moreover, for $t/t_*$ sufficiently negative,
	\begin{equation*}
		|\jerk_a(t)-2\CC_a^-/t^3|\lesssim_{\mathscr D_v}\alpha t_*^2|t|^{-4}L_*(t),\quad 
	\end{equation*}
	The limits $\ve_a^+=\lim_{t\to+\infty}\ve_a(t)$ are distinct and bounded by $\beta$. The expansions \eqref{eq:adecay}--\eqref{eq:scat} hold at both infinite ends with the reference time fixed in Convention~\ref{conv:globalcentering}, the prescribed incoming data and uniquely determined outgoing data. The constants for these expansions are as in Proposition~\ref{prop:conditional}. 
\end{theorem}
\begin{proof}
	Fix $h_0,h_1$ as in Definition~\ref{def:globaldomain}. By Lemma~\ref{lem:contraction}, take $\underline{c}$ big enough and then $\alpha_0=\alpha_0(\mathscr D_v)\in(0,1]$ sufficiently small such that $\underline{c}\alpha$ satisfies the hypotheses of Lemmas~\ref{lem:root} and \ref{lem:contraction}. Then \eqref{eq:contraction} gives, for $\underline{\eta}\in\Bcal_{\underline{c},\alpha}$ with $\alpha_0$ sufficiently small such that $C\alpha(1+\tau+\tau \alpha)\le 1/2$,
	\begin{equation*}
		\norm{\Phi^X(\underline{\eta})}\le\norm{\Phi^X(0)}+\tfrac12\norm{\underline{\eta}}\le \underline{c}\alpha.
	\end{equation*}
	Hence $\Phi^X$ maps $\Bcal_{\underline{c},\alpha}$ into itself and is a contraction. By completeness of $\Bcal_{\underline{c},\alpha}$, Banach's fixed-point theorem yields a unique $\underline{\eta}^X\in\Bcal_{\underline{c},\alpha}$ with $\Phi^X(\underline{\eta}^X)=\underline{\eta}^X$. Lemmas~\ref{lem:trial} and \ref{lem:root} together with \eqref{eq:globalacceleration} and \eqref{eq:fixedmap} give a real-analytic solution of \eqref{eq:models} on $\R$. Conversely, for a solution in the stated class, \eqref{eq:models} gives the same fixed-point identity on $\R$, and hence on $\Omega_{\underline{h}}$ by holomorphicity. This proves uniqueness in that class.
	
	By \eqref{eq:globaltrialbounds}, for sufficiently small $\alpha_0$ we have $\max_a|\ve_a|\le\beta<1$ and $|\ve_a-\ve_a^-|\le C\alpha$. By \eqref{eq:tailtrial} and $|\ve_a^+-\ve_a^-|\lesssim_{\mathscr D}\underline{c}\alpha$, at equal real coordinate time,
	\begin{equation*}
		|\xx_a(t)-\ve_a^-t-\bvec_a^-|\lesssim_{\mathscr D}\underline{c}\alpha(t_*+|t|).
	\end{equation*}
	Convention~\ref{conv:globalcentering} with $\alpha_0$ further decreased in terms of $\mathscr D_v$ gives the first estimate of \eqref{eq:globaldecay}. By \eqref{eq:strip}, applying Cauchy's estimate to \eqref{eq:globaltrialbounds} on the disks centered at real-axis with some uniform radius gives $|\ww_a'(u)|\lesssim_{\mathscr D}\alpha t_*^{-1}e^{-2\abs{u}}$. Together with \eqref{eq:margin}, \eqref{eq:globaljerk} and $t_*e^{\abs{u}}\sim_{\mathscr D}t_*+|t_a(u)|$ on $\R$ by \ref{def:globaltime}, this yields the acceleration and jerk estimates in \eqref{eq:globaldecay}.
	
	By \eqref{eq:weight} and \eqref{eq:margin}, Cauchy's estimate again for sufficiently negative real $u$ gives
	\begin{equation*}
		\frac{|\eta_a'(u)|}{|t_a'(u)|}\lesssim_{\mathscr D_v}\alpha t_*^{-2}(1+\abs{u})e^{-4\abs{u}}.
	\end{equation*}
	On the other hand, by \eqref{eq:reference}, the derivative of $\ww_a^0$ to $t$ differs from $2\CC_a^-/t_a^3$ by $O_{\mathscr D_v}(\alpha t_*^{-2}e^{-5\abs{u}})$ there. Thus \eqref{eq:globaljerk}, \eqref{eq:timeparam} and \eqref{eq:logweight} give for $t/t_*$ sufficiently negative
	\begin{equation*}
		|\jerk_a(t)-2\CC_a^-/t^3|\lesssim_{\mathscr D_v}\alpha t_*^{-2}(1+\abs{u})e^{-4\abs{u}}\lesssim_{\mathscr D_v}\alpha t_*^2|t|^{-4}L_*(t).
	\end{equation*}
	
	By Lemma~\ref{lem:trial}, $\ve_a^+$ exist and $\abs{\ve_a^+-\ve_a^-}\leq C\alpha$. Therefore by \ref{conv:globalcentering} $\ve_1^+\neq \ve_2^+$ and $\abs{\ve_a^+}\leq \beta$ for sufficiently small $\alpha_0$. By \eqref{eq:reference}, for real $u\to-\infty$,
	\begin{equation*}
		\xx_a^0(u)-\ve_a^-t_a(u)-\CC_a^-\log(-t_a(u)/t_*)\longrightarrow\bvec_a^-.
	\end{equation*}
	By \eqref{eq:trialdiff} with $\underline{\widetilde\eta}=0$, $|\xx_a(u)-\xx_a^0(u)|\lesssim_{\mathscr D}\underline{c}\alpha t_*(1+\abs{u})e^{-\abs{u}}\to0$. Thus the incoming data are the prescribed ones. Finally, \eqref{eq:globaldecay} verifies the hypotheses of Proposition~\ref{prop:conditional} on both ends, and that proposition gives \eqref{eq:adecay}--\eqref{eq:scat} with the reference time fixed in Convention~\ref{conv:globalcentering}. Since $h_0,h_1$ and $\underline{c}$ are fixed in terms of $\mathscr D_v$, all constants and thresholds in this theorem have the asserted dependence.
\end{proof}
\begin{remark}[Real-space construction for the reduced models]\label{rem:real2}
	For $X\in\{\mathrm V,\mathrm S\}$, the right-hand side of \eqref{eq:models} depends on $\ww_b(t')$ but not on $\jerk_b(t')$. Thus the construction in this section can also be carried out entirely in real coordinate time, using the restriction of the weight in \eqref{eq:weight} to the real axis, in the equivalent form given by Remark~\ref{rem:globalnorm}.
	The decay requirements on the acceleration remainders therefore remain unchanged. Instead of holomorphicity, we impose local Lipschitz regularity of the accelerations together with the bound
	\begin{equation*}
		|\jerk_a(t)|\lesssim_{\mathscr D_v}\frac{\underline c\alpha t_*}{(t_*+|t|)^3}\quad\text{a.e.}
	\end{equation*}
	The retarded arguments can then be estimated directly using Lemma~\ref{lem:retbounds}, and the estimates for the delayed accelerations follow by integrating the jerk between the corresponding retarded times. The preservation of the jerk bound follows by differentiating the right-hand side of \eqref{eq:models}. The reconstruction, incoming cancellation and contraction arguments remain essentially unchanged. This yields global scattering solutions and uniqueness in the corresponding real weighted Lipschitz class, without establishing real analyticity by this construction. The analytic construction, in contrast, yields real-analytic trajectories and covers all three models (see Remark~\ref{rem:real}).
\end{remark}

\begin{definition}[Modified scattering map]\label{def:globalscattering}
	Fix $m_a,e_a$, $a=1,2$, and $X\in\{\mathrm F,\mathrm V,\mathrm S\}$. For incoming data satisfying Theorem~\ref{thm:global}, let $\underline{\eta}^X\in\Bcal_{\underline{c},\alpha}$ be the unique fixed point of \eqref{eq:fixedmap}, and let $(\underline{\ve}^{+,X},\underline{\bvec}^{+,X})$ be the outgoing data of its reconstructed trajectories given by \eqref{eq:asymdata}. The modified scattering map is defined by
	\begin{equation}\label{eq:globalscattering}
		\mathcal S^X(\underline{\ve}^-,\underline{\bvec}^-):=(\underline{\ve}^{+,X},\underline{\bvec}^{+,X}),
	\end{equation}
	with the same reference time $t_*$ in both the incoming and outgoing data.
\end{definition}
\subsection*{Spatial symmetries}
\begin{corollary}[Planarity]\label{cor:planarity}
	Let the incoming velocities satisfy the zero-momentum condition \eqref{eq:zeromomentum}. For a solution constructed by Theorem~\ref{thm:global}, define the affine subspace
	\begin{equation*}
		\Pi=\bvec_1^-+\operatorname{span}\{\ve_1^-,\bvec_2^--\bvec_1^-\}.
	\end{equation*}
	Then $\xx_a(t)\in\Pi$ for $a=1,2$ and all $t$ in the interval of construction. 
\end{corollary}
\begin{proof}
	By \eqref{eq:zeromomentum}, limiting velocities $\ve_1^-\ne0$ and $\ve_2^-\ne0$ are parallel to each other. By \eqref{eq:C}, so are the logarithmic coefficients $\CC_a^-$. Therefore reflection in any plane containing $\Pi$ fixes the incoming reference lines and their logarithmic corrections in \eqref{eq:reference}. Under a spatial orthogonal transformation the electric field transforms as a polar vector and the magnetic field as an axial vector; hence \eqref{eq:lw}, \eqref{eq:L}, \eqref{eq:Q} and \eqref{eq:fieldderivatives} imply that all three equations \eqref{eq:models} are invariant under the reflection. The null constraint is unchanged because it uses Euclidean distances. The reflected acceleration remainders lie in the same ball \eqref{eq:globalball} since the transformation preserves the Euclidean norms and the reference trajectories. By uniqueness in the corresponding analytic class in Theorem~\ref{thm:global}, the solution is fixed by the reflection. 
\end{proof}
\begin{corollary}[Inversion and interchange]\label{rem:inversion}
	If $m_1=m_2$, $e_1=\pm e_2$, $\ve_2^-=-\ve_1^-$ and $\bvec_2^-=-\bvec_1^-$, the solutions of Theorems~\ref{thm:global}, under their respective hypotheses, satisfy $\xx_2(t)=-\xx_1(t)$ throughout the interval of construction.
\end{corollary}
\begin{proof}
	The transformation $(\xx_1,\xx_2)\mapsto(-\xx_2,-\xx_1)$ preserves \eqref{eq:models} by \eqref{eq:lw}, \eqref{eq:L}, \eqref{eq:Q} and \eqref{eq:hmodels}, since the masses and \LL{} times agree and the charge product is unchanged. It fixes the incoming data and preserves the weighted norms; analytic uniqueness again gives the assertion.
\end{proof}
\section{Electromagnetic energy at infinity and net particle energy loss}\label{app:energy}
We establish the spatial limits of the cross-field energy and an integrated balance for the \LL{} models, and use these to prove strict net particle energy loss for small coupling.
 
 \begin{notation}
 	In this section, superscript $X$ identifies the solution of model $X$ in \eqref{eq:hmodels} furnished by Theorem~\ref{thm:global}. Recall the data $\mathscr D_v$ from Notation~\ref{not:globaldata}; unless otherwise indicated, the implicit constants depend only on $\mathscr D_v$.
 \end{notation}

\subsection*{Spatial field energy and the radiation profile}

\begin{definition}\label{def:spatialenergy}
	For a solution of Theorem~\ref{thm:global}, let $\EE_a(t,\xx)$ and $\HH_a(t,\xx)$ denote the full retarded fields generated by particle $a$ at an arbitrary spatial point $\xx\ne\xx_a(t)$, with the decomposition in \eqref{eq:lw}. Recalling the particle-energy sum $\Ecal_{\rm part}$ in \eqref{eq:ep}, we define the interaction energy and the particle-plus-interaction energy by
	\begin{align}\label{eq:appenergy}
		\Ecal_{\rm int}(t)&:=\frac{1}{4\pi}\int_{\R^3}(\EE_1\cdot\EE_2+\HH_1\cdot\HH_2)(t,\xx)\,\dd^3\xx,\\
		\Ecal(t)&:=\Ecal_{\rm part}(t)+\Ecal_{\rm int}(t).\nonumber
	\end{align}
	
	Recall the limiting particle energies $\Ecal_{\rm part}^{\pm}$ from \eqref{eq:Epm}.
\end{definition}

\begin{lemma}[Retarded time at null infinity]\label{lem:nullinfinity}
	Under the hypotheses of Theorem~\ref{thm:global}, for every $t\in\R$ and $\nn\in\mathbb S^2$ there exists a unique $\ttilde'_a=\ttilde'_a(t,\nn)\in\R$ satisfying
	\begin{equation}\label{eq:nulltime}
		t=\ttilde'_a-\nn\cdot\xx_a(\ttilde'_a).
	\end{equation}
	Moreover, for each fixed $\nn\in\mathbb S^2$, the map $t\mapsto \ttilde'_a(t,\nn)$ is real-analytic, strictly increasing and satisfies
	\begin{equation}\label{eq:nulltimederivative}
		\frac{\partial \ttilde'_a}{\partial t}=\frac{1}{1-\nn\cdot\ve_a(\ttilde'_a)},\quad \frac{1}{1+\beta}\le\frac{\partial \ttilde'_a}{\partial t}\le\frac{1}{1-\beta},
	\end{equation}
	where $\beta<1$ is the uniform velocity bound in \eqref{eq:globaldecay}.
\end{lemma}
\begin{proof}
	For fixed $\nn\in\mathbb S^2$, the function $u\mapsto u-\nn\cdot\xx_a(u)$ is real-analytic and satisfies
	\begin{equation*}
		1-\beta\le\frac{\dd}{\dd u}(u-\nn\cdot\xx_a(u))=1-\nn\cdot\ve_a(u)\le1+\beta.
	\end{equation*}
	Since $1-\beta>0$, this function is strictly increasing and tends to $\pm\infty$ as $u\to\pm\infty$. Hence it maps $\R$ bijectively onto $\R$. The real-analytic inverse function theorem and differentiation of \eqref{eq:nulltime} give \eqref{eq:nulltimederivative}.
\end{proof}

\begin{definition}[Radiation profile]\label{def:radiationprofile}
	For $(t,\nn)\in\R\times\mathbb S^2$, with $\ttilde'_a=\ttilde'_a(t,\nn)$ given by Lemma~\ref{lem:nullinfinity}, define the radiation profile of particle $a$ by
	\begin{equation}\label{eq:appprofile}
		\boldsymbol{\mathcal A}_a(t,\nn)=e_a\frac{\nn\times((\nn-\ve_a(\ttilde'_a))\times\ww_a(\ttilde'_a))}{(1-\nn\cdot\ve_a(\ttilde'_a))^3}.
	\end{equation}
	
	We then define the total radiated energy and its interference contribution by
	\begin{align}\label{eq:appradiation}
		\Ecal_{\rm rad}&=\frac{1}{4\pi}\int_{\R\times\mathbb S^2}|\boldsymbol{\mathcal A}_1+\boldsymbol{\mathcal A}_2|^2\,\dd t\,\dd\nn,\quad
		\Ecal_{\rm rad}^{12}=\frac{1}{2\pi}\int_{\R\times\mathbb S^2}\boldsymbol{\mathcal A}_1\cdot\boldsymbol{\mathcal A}_2\,\dd t\,\dd\nn.
	\end{align}
	Here $\dd\nn$ denotes surface measure on $\mathbb S^2$. 
\end{definition}
\begin{remark}
	The radiation profile $\boldsymbol{\mathcal A}_a$ is the rescaled radiation electric field at future null infinity. More precisely, for fixed $(t,\nn)\in\R\times\mathbb S^2$,
	\begin{align}\label{eq:radiationprofilelimit}
		\lim_{R_0\to\infty}R_0\EE_a^r(R_0+t,R_0\nn)&=\boldsymbol{\mathcal A}_a(t,\nn),\\
		\lim_{R_0\to\infty}R_0\HH_a^r(R_0+t,R_0\nn)&=\nn\times\boldsymbol{\mathcal A}_a(t,\nn).\nonumber
	\end{align}
	Indeed, let $t'_{a,R_0}=t'_{a,R_0}(t,\nn)$ denote the retarded time at the observation point $(R_0+t,R_0\nn)$, determined by 
	\begin{equation*}
		R_0+t-t'_{a,R_0}=|R_0\nn-\xx_a(t'_{a,R_0})|.
	\end{equation*}
	For fixed $(t,\nn)$, using \eqref{eq:nulltime}, we obtain
	\begin{align*}
		R_0+t-\ttilde'_a-|R_0\nn-\xx_a(\ttilde'_a)|&=t-\ttilde'_a+\nn\cdot\xx_a(\ttilde'_a)+O(R_0^{-1})=O(R_0^{-1}).
	\end{align*}
	Moreover, by \eqref{eq:globaldecay},
	\begin{equation*}
		\frac{\dd}{\dd u}\bigl(R_0+t-u-|R_0\nn-\xx_a(u)|\bigr)=-1+\frac{R_0\nn-\xx_a(u)}{|R_0\nn-\xx_a(u)|}\cdot\ve_a(u)\le-(1-\beta).
	\end{equation*}
	Hence, by the mean value theorem,
	\begin{equation*}
		|t'_{a,R_0}-\ttilde'_a|\lesssim R_0^{-1}.
	\end{equation*}
	Consequently, $\xx_a(t'_{a,R_0})\in\R^3$ is bounded for $R_0\to\infty$, and the retarded distance and direction satisfy
	\begin{align*}
		\frac{|R_0\nn-\xx_a(t'_{a,R_0})|}{R_0}\longrightarrow1,\quad
		\frac{R_0\nn-\xx_a(t'_{a,R_0})}{|R_0\nn-\xx_a(t'_{a,R_0})|}\longrightarrow\nn,
	\end{align*}
	 \eqref{eq:lw} then gives \eqref{eq:radiationprofilelimit}.
\end{remark}

\begin{lemma}[Spatial energy limits]\label{lem:spatialenergylimits}
	For every solution of Theorem~\ref{thm:global}, the integral in \eqref{eq:appenergy} converges absolutely for each $t\in\R$, and the quantities in \eqref{eq:appradiation} are finite. Moreover,
	\begin{equation}\label{eq:appintlimits}
		\lim_{t\to-\infty}\Ecal_{\rm int}(t)=0,\quad \lim_{t\to+\infty}\Ecal_{\rm int}(t)=\Ecal_{\rm rad}^{12}.
	\end{equation}
	Moreover,
	\begin{equation}\label{eq:appraddecomposition}
		\Ecal_{\rm rad}=\sum_{a=1}^2\int_{\R}\Ical_a(t)\,\dd t+\Ecal_{\rm rad}^{12},\quad 0\le\Ecal_{\rm rad}\lesssim_{\mathscr D_v}\frac{(e_1^2+e_2^2)\alpha^2}{t_*},
	\end{equation}
	where
	\begin{equation}\label{eq:applienard}
		\Ical_a(t)=\frac{2e_a^2}{3}\gamma_a^6(t)(|\ww_a(t)|^2-|\ve_a(t)\times\ww_a(t)|^2),
	\end{equation}
\end{lemma}
\begin{proof}
	We consider the integral in \eqref{eq:appenergy}.
	By \eqref{eq:globaldecay}, $|\ve_a|\le\beta<1$, $|\ww_a(t)|\lesssim_{\mathscr D_v}\alpha t_*(t_*+|t|)^{-2}$ and $r(t)\gtrsim_{\mathscr D_v}t_*+|t|$. At a spatial point $\xx\ne\xx_a(t)$, write $t'=t'_a$ for its retarded time, $R=R_a:=t-t'_a$ and $\nn=\nn_a:=(\xx-\xx_a(t'))/R$. The proof of \eqref{eq:retbounds} applies with the receiving point fixed, giving $R\sim_\beta|\xx-\xx_a(t)|$. Hence \eqref{eq:lw}, \eqref{eq:fieldboundv} and \eqref{eq:fieldboundr} imply
	\begin{align}\label{eq:appspatialbounds}
		|\EE_a^v|+|\HH_a^v|\lesssim_\beta |e_a||\xx-\xx_a(t)|^{-2},\quad
		|\EE_a^r|+|\HH_a^r|\lesssim_\beta |e_a||\ww_a(t')||\xx-\xx_a(t)|^{-1}.
	\end{align}
	Near either particle the fields of the other are bounded, so the terms in the integrand in \eqref{eq:appenergy} are locally integrable. At spatial infinity of $\xx$ with $t$ in a fixed compact interval, $t'=t-R\to-\infty$, \eqref{eq:globaldecay} and \eqref{eq:appspatialbounds} give $|\EE_a^r|+|\HH_a^r|=O(|\xx|^{-3})$, while the velocity fields are $|\EE_a^v|+|\HH_a^v|=O(|\xx|^{-2})$. Thus all terms are absolutely integrable.
	
	By \ref{lem:retbounds}, for a fixed $t$, we use the retarded spatial coordinates $\xx=\xx_a(t'_a)+(t-t'_a)\nn$, $t'_a<t$, $\nn\in\mathbb S^2$. 
	A calculation of the Jacobian gives for $t'=t'_a$
	\begin{equation*}
		\dd^3\xx=(t-t')^2(1-\nn\cdot\ve_a(t'))\,\dd t'\,\dd\nn.
	\end{equation*}
	Substitution of \eqref{eq:lw} yields
	\begin{equation*}
		\frac{1}{4\pi}\int_{\R^3}|\EE_a^r(t,\xx)|^2\,\dd^3\xx=\frac{e_a^2}{4\pi}\int_{-\infty}^t\int_{\mathbb S^2}\frac{|\nn\times((\nn-\ve_a(t'))\times\ww_a(t'))|^2}{(1-\nn\cdot\ve_a(t'))^5}\,\dd\nn\,\dd t'.
	\end{equation*}
	By the angular integration of the Liénard radiation formula (see \cite[Section~73, (73.6) and (73.11)]{LandauLifshitzII}) or direct calculation, we have by \eqref{eq:applienard}
	\begin{equation*}
		\frac{e_a^2}{4\pi}\int_{\mathbb S^2}\frac{|\nn\times((\nn-\ve_a)\times\ww_a)|^2}{(1-\nn\cdot\ve_a)^5}\,\dd\nn=\frac{2e_a^2}{3}\gamma_a^6(|\ww_a|^2-|\ve_a\times\ww_a|^2)=\Ical_a.
	\end{equation*}
	Since $\HH_a^r=\nn\times\EE_a^r$ and $\nn\cdot\EE_a^r=0$, we conclude that
	\begin{equation}\label{eq:appradnorm}
		\frac{1}{4\pi}\int_{\R^3}|\EE_a^r(t,\xx)|^2\,\dd^3\xx=\frac{1}{4\pi}\int_{\R^3}|\HH_a^r(t,\xx)|^2\,\dd^3\xx=\int_{-\infty}^t\Ical_a(t')\,\dd t'.
	\end{equation}
	By \eqref{eq:smallparams} and \eqref{eq:globaldecay},
	\begin{equation}\label{eq:appindividualradbound}
		0\le\Ical_a(t')\lesssim_{\mathscr D_v}e_a^2\alpha^2t_*^2(t_*+|t'|)^{-4},\quad \int_{-\infty}^t\Ical_a(t')\,\dd t'\lesssim_{\mathscr D_v}e_a^2\alpha^2t_*^2(t_*+|t|)^{-3}\quad(t\le0).
	\end{equation}
	It follows from \eqref{eq:appradnorm} that the radiation-radiation terms in \eqref{eq:appenergy} tend to zero as $t\to-\infty$.
	
	We now treat the velocity-velocity and mixed terms in \eqref{eq:appenergy}. Scaling and translation give
	\begin{equation*}
		\int_{\R^3}\frac{\dd^3\xx}{|\xx-\xx_1(t)|^2|\xx-\xx_2(t)|^2}=\frac{1}{r(t)}\int_{\R^3}\frac{\dd^3\xx}{|\xx|^{2}|\xx-(1,0,0)|^{2}}.
	\end{equation*}
	By \eqref{eq:appspatialbounds} and \eqref{eq:globaldecay}, the velocity-velocity terms in \eqref{eq:appenergy} therefore vanish at both infinite ends. For $t\le0$, $|t'|=|t|+R$. By \eqref{eq:appspatialbounds} and \eqref{eq:globaldecay}, $|\EE_a^r|+|\HH_a^r|\lesssim_{\mathscr D_v}|e_a|\alpha t_*(t_*+|t|)^{-1}|\xx-\xx_a(t)|^{-2}$. So the same convolution estimate proves that the mixed terms in \eqref{eq:appenergy} vanish as $t\to-\infty$.
	
	For $t\to+\infty$, choose $\epsilon>0$ small enough that the ball $B_{a,t}:=\{\xx\in\R^3:|\xx-\xx_a(t)|\leq\varepsilon t\}$ is separated from $\xx_b(t)$ by a distance comparable to $t$, and lies in $|\xx|\le\beta' t$ for some $\beta'<1$. Such a choice follows from \eqref{eq:globaldecay} and $|\xx_a(t)|\le |\xx_a(0)|+\beta t$. On this ball the retarded time $t'_b$ of particle $b$ satisfies
	\begin{align*}
		t-t'_b=|\xx-\xx_b(t'_b)|
		\leq|\xx|+|\xx_b(0)|
		+|\xx_b(t'_b)-\xx_b(0)|\leq\beta't+\beta|t'_b|+|\xx_b(0)|,
	\end{align*}
	 which implies $t'\gtrsim_{\mathscr D_v} t$ for all sufficiently large $t$. 
	 Now by \eqref{eq:appspatialbounds} and \eqref{eq:globaldecay}, in $B_{a,t}$,
	 \begin{align*}
	 	|\EE_b^r|+|\HH_b^r|\lesssim_{\mathscr D_v}|e_b|\alpha t_*t^{-3}.
	 \end{align*}
	 Consequently, by \eqref{eq:appspatialbounds}
	 \begin{align*}
	 	\int_{B_{a,t}}\bigl(|\EE_a^v\cdot\EE_b^r|+|\HH_a^v\cdot\HH_b^r|\bigr)\,\dd^3\xx\lesssim_{\mathscr D_v}|e_1e_2|\alpha t_*t^{-3}
	 	\int_{B_{a,t}}\frac{\dd^3\xx}{|\xx-\xx_a(t)|^2}
	 	\lesssim_{\mathscr D_v}|e_1e_2|\alpha t_*t^{-2}.
	 \end{align*}	 
	 On the complement $B_{a,t}^c=\R^3\setminus B_{a,t}$, by \eqref{eq:appspatialbounds}, \eqref{eq:appradnorm} and \eqref{eq:appindividualradbound},
	 \begin{align*}
	 	&\norm{\EE_a^v}_{L^2(B_t^c)}^2+\norm{\HH_a^v}_{L^2(B_t^c)}^2
	 	\lesssim_{\mathscr D_v}e_a^2t^{-1}\\
	 	&\norm{\EE_b^r}_{L^2(\R^3)}^2	+\norm{\HH_b^r}_{L^2(\R^3)}^2
	 	=8\pi\int_{-\infty}^t\Ical_b(t')\,\dd t'\lesssim_{\mathscr D_v}e_b^2\alpha^2t_*^{-1}.
	 \end{align*}
	 Thus,
	 \begin{align*}
	 	\int_{B_t^c}\bigl(|\EE_a^v\cdot\EE_b^r|+|\HH_a^v\cdot\HH_b^r|\bigr)\,\dd^3\xx\lesssim_{\mathscr D_v}
	 	|e_1e_2|\alpha t_*^{-1/2}t^{-1/2}.
	 \end{align*}
	 Combining the estimates on $B_t$ and $B_t^c$, we conclude
	 \begin{equation*}
	 	\lim_{t\to+\infty}\int_{\R^3}\bigl(|\EE_a^v\cdot\EE_b^r|+|\HH_a^v\cdot\HH_b^r|\bigr)\,\dd^3\xx=0.
	 \end{equation*}
	
	 It remains to identify the outgoing limit of the radiation-radiation terms in \eqref{eq:appenergy}. For $T>0$ and $(t,\nn)\in\R\times\mathbb S^2$, define
	\begin{equation*}
		(\widetilde\EE_{a,T}^r,\widetilde\HH_{a,T}^r)(t,\nn):=\begin{cases}
			(T-t)(\EE_a^r,\HH_a^r)(T,(T-t)\nn),&t<T,\\
			(0,0),&t\geq T.
		\end{cases}
	\end{equation*}
	For fixed $(t,\nn)$, taking $R_0=T-t$ in \eqref{eq:radiationprofilelimit} gives, as $T\to+\infty$,
	\begin{equation}\label{eq:appfarfield}
		\widetilde\EE_{a,T}^r(t,\nn)\longrightarrow\boldsymbol{\mathcal A}_a(t,\nn),\quad \widetilde\HH_{a,T}^r(t,\nn)\longrightarrow\nn\times\boldsymbol{\mathcal A}_a(t,\nn).
	\end{equation}
	We claim that both limits in \eqref{eq:appfarfield} hold strongly in $L^2(\R\times\mathbb S^2)$. Indeed, using the spherical coordinates $\xx=(T-t)\nn$ with $t<T$ and $\dd^3\xx=(T-t)^2\,\dd t\,\dd\nn$, we obtain by \eqref{eq:appradnorm}
	\begin{align*}
		\frac{1}{4\pi}\norm{\widetilde\EE_{a,T}^r}_{L^2(\R\times\mathbb S^2)}^2
		=\frac{1}{4\pi}\int_{\R^3}|\EE_a^r(T,\xx)|^2\,\dd^3\xx
		=\int_{-\infty}^T\Ical_a(t')\,\dd t'\longrightarrow\int_{\R}\Ical_a(t')\,\dd t'.
	\end{align*}
	The same identity holds for $\widetilde\HH_{a,T}^r$.
	On the other hand, by Lemma~\ref{lem:nullinfinity}, for each fixed $\nn\in\mathbb S^2$ the change of variables $t=\ttilde'_a-\nn\cdot\xx_a(\ttilde'_a)$
	is a bijection of $\R$ onto $\R$. Consequently, by \eqref{eq:appprofile} and the same angular integration as in the derivation of \eqref{eq:appradnorm} with $\ttilde'=\ttilde'_a$
	\begin{align}\label{eq:appprofilenorm}
		&\frac{1}{4\pi}\int_{\R\times\mathbb S^2}|\boldsymbol{\mathcal A}_a(t,\nn)|^2\,\dd t\,\dd\nn\\\nonumber
		&=\frac{e_a^2}{4\pi}\int_{\R}\int_{\mathbb S^2}\frac{|\nn\times((\nn-\ve_a(t'))\times\ww_a(\ttilde'))|^2}{(1-\nn\cdot\ve_a(\ttilde'))^5}\,\dd\nn\,\dd \ttilde'
		=\int_{\R}\Ical_a(\ttilde')\,\dd \ttilde'\lesssim_{\mathscr D_v}e_a^2\alpha^2t_*^{-1},
	\end{align}
	where the last inequality follows from \eqref{eq:appindividualradbound}. Since $\nn\cdot\boldsymbol{\mathcal A}_a=0$, we also have $|\nn\times\boldsymbol{\mathcal A}_a|=|\boldsymbol{\mathcal A}_a|$. Thus the $L^2$ norms of both rescaled fields converge to the $L^2$ norms of the corresponding limits in \eqref{eq:appfarfield}. Parallelogram identity and Fatou's lemma then gives
	\begin{align*}
		\limsup_{T\to+\infty}\norm{\widetilde\EE_{a,T}^r-\boldsymbol{\mathcal A}_a}_{L^2}^2
		&=\limsup_{T\to+\infty}\bigl(2\norm{\widetilde\EE_{a,T}^r}_{L^2}^2+2\norm{\mathcal A_a}_{L^2}^2-\norm{\widetilde\EE_{a,T}^r+\mathcal A_a}_{L^2}^2\bigr)\\
		&\leq4\norm{\mathcal A_a}_{L^2}^2-4\norm{\mathcal A_a}_{L^2}^2=0,
	\end{align*}
	with the same for $\widetilde\HH_{a,T}^r$. This proves the claim.
	
	Using again the spherical coordinates $\xx=(T-t)\nn$ and the strong $L^2$ convergence in \eqref{eq:appfarfield}, we obtain
	\begin{align*}
		&\lim_{T\to+\infty}\frac{1}{4\pi}\int_{\R^3}\bigl(\EE_1^r\cdot\EE_2^r+\HH_1^r\cdot\HH_2^r\bigr)(T,\xx)\,\dd^3\xx\\
		&=\lim_{T\to+\infty}\frac{1}{4\pi}\int_{\R\times\mathbb S^2}\bigl(\widetilde\EE_{1,T}^r\cdot\widetilde\EE_{2,T}^r+\widetilde\HH_{1,T}^r\cdot\widetilde\HH_{2,T}^r\bigr)\,\dd t\,\dd\nn\\
		&=\frac{1}{4\pi}\int_{\R\times\mathbb S^2}\bigl(\boldsymbol{\mathcal A}_1\cdot\boldsymbol{\mathcal A}_2+(\nn\times\boldsymbol{\mathcal A}_1)\cdot(\nn\times\boldsymbol{\mathcal A}_2)\bigr)\,\dd t\,\dd\nn
		=\frac{1}{2\pi}\int_{\R\times\mathbb S^2}\boldsymbol{\mathcal A}_1\cdot\boldsymbol{\mathcal A}_2\,\dd t\,\dd\nn=\Ecal_{\rm rad}^{12},
	\end{align*}
	where we used $\nn\cdot\boldsymbol{\mathcal A}_a=0$ and \eqref{eq:appradiation}. Combining this limit with the preceding estimates for the velocity-velocity and mixed terms proves \eqref{eq:appintlimits}. Finally, by \eqref{eq:appprofilenorm}, both integrals in \eqref{eq:appradiation} converge absolutely and \eqref{eq:appradiation} gives
	\begin{align*}
		\Ecal_{\rm rad}=\frac{1}{4\pi}\sum_{a=1}^2\int_{\R\times\mathbb S^2}|\boldsymbol{\mathcal A}_a|^2\,\dd t\,\dd\nn+\Ecal_{\rm rad}^{12}
		=\sum_{a=1}^2\int_{\R}\Ical_a(t)\,\dd t+\Ecal_{\rm rad}^{12}.
	\end{align*}
	Moreover, by \eqref{eq:appprofilenorm},
	\begin{equation*}
		0\leq\Ecal_{\rm rad}\leq2\sum_{a=1}^2\int_{\R}\Ical_a(t)\,\dd t\lesssim_{\mathscr D_v}\frac{(e_1^2+e_2^2)\alpha^2}{t_*}.
	\end{equation*}
	This proves \eqref{eq:appraddecomposition}.
\end{proof}

\subsection*{Integrated particle energy balance}

\begin{lemma}[Cross-field energy balance]\label{lem:appcrossbalance}
	For every solution of Theorem~\ref{thm:global} with $X\in\{\mathrm S,\mathrm V,\mathrm F\}$, the energy defined in \eqref{eq:appenergy} is continuously differentiable and satisfies (recall \eqref{eq:hmodels})
	\begin{equation}\label{eq:appcrossbalance}
		\frac{\dd\Ecal}{\dd t}=\sum_{a=1}^2m_a\gamma_a^3\ve_a\cdot\ww_a^{{\rm self},X}.
	\end{equation}
	In particular, the Synge system conserves $\Ecal$ and satisfies (recall \eqref{eq:Epm})
	\begin{equation*}
		\Ecal_{\rm part}^+-\Ecal_{\rm part}^-=\sum_{a=1}^2m_a(\gamma_a^+-\gamma_a^-)=-\Ecal_{\rm rad}^{12}.
	\end{equation*}
\end{lemma}
\begin{proof}
	By the Maxwell equations with density $e_a\delta(\xx-\xx_a(t))$ and current $e_a\ve_a(t)\delta(\xx-\xx_a(t))$ corresponding to the formulas for $\EE_a$ and $\HH_a$ in \eqref{eq:lw} from \LW {} potentials, we obtain
	\begin{align*}
		\partial_t\EE_a-\nabla\times\HH_a
		&=-4\pi e_a\ve_a(t)\delta(\xx-\xx_a(t)),\\
		\partial_t\HH_a+\nabla\times\EE_a&=0.
	\end{align*}
	We conclude that in the sense of distribution
	\begin{align}\label{eq:appcrosspoynting}
		&\partial_t(\EE_1\cdot\EE_2+\HH_1\cdot\HH_2)+\nabla\cdot(\EE_1\times\HH_2+\EE_2\times\HH_1)\\
		&=-4\pi\sum_{a=1}^2e_a\ve_a(t)\cdot\EE_b(t,\xx_a(t))\delta(\xx-\xx_a(t)),\nonumber
	\end{align}
	where $b=3-a$. 
	
	To integrate \eqref{eq:appcrosspoynting} over $\R^3$, let $\chi\in C_c^\infty(\R^3)$ satisfy $0\leq\chi\leq1$, $\chi=1$ on $|\xx|\leq1$ and $\chi=0$ on $|\xx|\geq2$. Put $\chi_R(\xx)=\chi(\xx/R)$. By the spatial decay established in the proof of Lemma~\ref{lem:spatialenergylimits}, uniformly on compact time intervals,
	\begin{align*}
		&\left|\int_{\R^3}(\nabla\chi_R)\cdot(\EE_1\times\HH_2+\EE_2\times\HH_1)\,\dd^3\xx\right|\lesssim R^{-1}\int_{R\leq|\xx|\leq2R}|\xx|^{-4}\,\dd^3\xx\lesssim R^{-2}.
	\end{align*}
	Multiplying \eqref{eq:appcrosspoynting} by $\chi_R$, integrating over $\R^3$ and letting $R\to\infty$ therefore gives, in the sense of distributions in $t$, 
	\begin{equation}\label{eq:appinteractionderivative}
		\frac{\dd\Ecal_{\rm int}}{\dd t}=-\sum_{a=1}^2e_a\ve_a(t)\cdot\EE_b(t,\xx_a(t)).
	\end{equation}
	By \eqref{eq:appspatialbounds} and the separation estimate in \eqref{eq:globaldecay}, the contribution to $\Ecal_{\rm int}$ from the balls $|\xx-\xx_a(t)|\leq\epsilon$, $a=1,2$, is $O(\epsilon)$ uniformly on compact time intervals. Together with the uniform spatial decay at infinity and the continuity of the fields away from the two worldlines, this proves that $\Ecal_{\rm int}$ is continuous. Since the right-hand side of \eqref{eq:appinteractionderivative} is continuous, $\Ecal_{\rm int}$ is continuously differentiable and \eqref{eq:appinteractionderivative} holds pointwise.
	
	On the other hand, by \eqref{eq:gamma}, \eqref{eq:ep}, \eqref{eq:L} and \eqref{eq:models},
	\begin{align*}
		\frac{\dd\Ecal_a}{\dd t}
		=m_a\gamma_a^3\ve_a\cdot\ww_a
		=e_a\ve_a\cdot\EE_b+m_a\gamma_a^3\ve_a\cdot\ww_a^{{\rm self},X}.
	\end{align*}
	Summing over $a=1,2$ and adding \eqref{eq:appinteractionderivative} proves \eqref{eq:appcrossbalance}.
	
	Finally, for $X=\mathrm S$, we have $\ww_a^{{\rm self},\mathrm{S}}=0$ by \eqref{eq:hmodels}. Hence $\Ecal$ is constant. Taking the limits as $t\to\pm\infty$ and applying \eqref{eq:appintlimits} and Theorem~\ref{thm:global}, we obtain
	\begin{equation*}
		\sum_{a=1}^2m_a\gamma_a^-=\sum_{a=1}^2m_a\gamma_a^++\Ecal_{\rm rad}^{12}.
	\end{equation*}
\end{proof}
\begin{lemma}[Retarded distance and fields]\label{lem:globalfields}
	For the solutions of Theorem~\ref{thm:global},
	\begin{equation}\label{eq:globaldelay}
		R_{ab}(t)\sim_{\mathscr D_v}t_*+|t|,\quad t_*+|t'_{ab}(t)|\sim_{\mathscr D_v}t_*+|t|.
	\end{equation}
	Moreover,
	\begin{align}\label{eq:globalfieldv}
		|\EE_b^v|+|\HH_b^v|&\lesssim_{\mathscr D_v}|e_b|(t_*+|t|)^{-2},\\
		|\EE_b^r|+|\HH_b^r|&\lesssim_{\mathscr D_v}|e_b|\alpha t_*(t_*+|t|)^{-3}.\label{eq:globalfieldr}
	\end{align}
\end{lemma}
\begin{proof}
	For real $u$, set $t=t_a(u)$. By \eqref{eq:timeparam}, $t_*e^{\abs{u}}\sim_{\mathscr D_v}t_*+|t|$.
	By \eqref{eq:shift}, $\abs{\zeta_{ab}(u)-u}\lesssim_{\mathscr D_v}1$, and $\zeta_{ab}(u)$ is real by Lemma~\ref{lem:root}. Using $t'_{ab}(t)=t_b(\zeta_{ab}(u))$ and \eqref{eq:timeparam} gives the second bound in \eqref{eq:globaldelay}
	\begin{equation*}
		t_*+|t'_{ab}(t)|\sim_{\mathscr D_v}t_*e^{\abs{\zeta_{ab}(u)}}\sim_{\mathscr D_v}t_*e^{\abs{u}}\sim_{\mathscr D_v}t_*+|t|.
	\end{equation*}
	The first bound in \eqref{eq:globaldelay} now follows by \eqref{eq:rootgeometry}. By \eqref{eq:globaldecay} and the second bound in \eqref{eq:globaldelay},
	\begin{equation*}
		|\ww_b(t'_{ab}(t))|\lesssim_{\mathscr D_v}\alpha t_*(t_*+|t|)^{-2},\quad |\jerk_b(t'_{ab}(t))|\lesssim_{\mathscr D_v}\alpha t_*(t_*+|t|)^{-3}.
	\end{equation*}
	Substitution all above into \eqref{eq:fieldboundv} and \eqref{eq:fieldboundr} along with \eqref{eq:smallparams} gives \eqref{eq:globalfieldv} and \eqref{eq:globalfieldr}.
\end{proof}

Unlike the Synge system, the model \eqref{eq:full} does not have the conservation of energy for $\Ecal$, but still we have the following.
\begin{proposition}[Net energy balance for the \LL{} models]\label{prop:appnetbalance}
	Assume the hypotheses of Theorem~\ref{thm:global} with $\alpha_0\leq1$. For $X\in\{\mathrm F,\mathrm V\}$, let $\Ecal_{\rm rad}^X$ be the total radiated energy defined by \eqref{eq:appradiation} for the solution of model $X$. Then (recall \eqref{eq:Epm})
	\begin{equation}\label{eq:appnetbalance}
		\bigl|\Ecal_{\rm part}^--\Ecal_{\rm part}^{+,X}-\Ecal_{\rm rad}^X\bigr|\lesssim_{\mathscr D_v}m_*\tau \alpha^2(\alpha+\tau).
	\end{equation}
\end{proposition}
\begin{proof}
	Fix $X\in\{\mathrm F,\mathrm V\}$ and suppress the superscript $X$ on the trajectory variables. For $\{a,b\}=\{1,2\}$, let $(\EE_b^{{\rm self},X},\HH_b^{{\rm self},X})$ denote the fields used in the self-acceleration $\ww_a^{{\rm self},X}$ in \eqref{eq:hmodels}, as defined in \eqref{eq:integratedfields}. All fields are evaluated at $(t,\xx_a(t))$. Define the Lorentz acceleration $\ww_a^{{\rm L},X}$ and the corresponding Liénard power $\Ical_a^{{\rm L},X}$ by
	\begin{align}
		\ww_a^{{\rm L},X}&=\frac{e_a}{m_a\gamma_a}\Lcal(\ve_a;\EE_b^{{\rm self},X},\HH_b^{{\rm self},X}),\label{eq:wL}\\
		\Ical_a^{{\rm L},X}&=\frac{2e_a^2}{3}\gamma_a^6\bigl(|\ww_a^{{\rm L},X}|^2-|\ve_a\times\ww_a^{{\rm L},X}|^2\bigr)\label{eq:IL}\\
		&=\frac{2e_a^4\gamma_a^2}{3m_a^2}\bigl(|\EE_b^{{\rm self},X}+\ve_a\times\HH_b^{{\rm self},X}|^2-(\ve_a\cdot\EE_b^{{\rm self},X})^2\bigr),\nonumber
	\end{align}
	where the last equality follows from \eqref{eq:L}.
	
	We first estimate $\ww_a-\ww_a^{{\rm L},X}$. By \eqref{eq:globaldecay} and \eqref{eq:globaldelay}, the acceleration $\ww_a(t)$ of the receiving particle and the acceleration $\ww_b(t'_{ab}(t))$ and jerk $\jerk_b(t'_{ab}(t))$ of the source satisfy
	\begin{align}
		|\ww_a(t)|+|\ww_b(t'_{ab}(t))|&\lesssim_{\mathscr D_v}\alpha t_*(t_*+|t|)^{-2},\label{eq:wwa}\\
		|\jerk_b(t'_{ab}(t))|&\lesssim_{\mathscr D_v}\alpha t_*(t_*+|t|)^{-3}.\label{eq:jerka}
	\end{align}
	By \eqref{eq:globaldelay}, $R_{ab}(t)\sim_{\mathscr D_v}t_*+|t|$, the second and third rows of \eqref{eq:monomials} give
	\begin{align}\label{eq:wself}
		|\ww_a^{{\rm self},X}(t)|\lesssim_{\mathscr D_v}\frac{2e_a^2|e_1e_2|}{3m_a^2(t_*+|t|)^3}+\frac{2e_a^2e_1^2e_2^2}{3m_a^3(t_*+|t|)^4}
		\lesssim_{\mathscr D_v}\tau \alpha t_*^2(t_*+|t|)^{-3},
	\end{align}
	where we used \eqref{eq:smallparams}. The mutual Lorentz acceleration in \eqref{eq:models} uses the full fields in both models, hence
	\begin{equation*}
		\ww_a-\ww_a^{{\rm L},\mathrm{F}}=\ww_a^{{\rm self},\mathrm{F}},\quad
		\ww_a-\ww_a^{{\rm L},\mathrm{V}}=\ww_a^{{\rm self},\mathrm{V}}+\frac{e_a}{m_a\gamma_a}\Lcal(\ve_a;\EE_b^r,\HH_b^r).
	\end{equation*}
	By \eqref{eq:globalfieldr}, the additional term for $X=\mathrm V$ is bounded by $C_{\mathscr D_v}\alpha^2t_*^2(t_*+|t|)^{-3}$. Thus by \eqref{eq:wwa} and \eqref{eq:wself}
	\begin{equation}\label{eq:appaccdifference}
		|\ww_a-\ww_a^{{\rm L},X}|\lesssim_{\mathscr D_v}\alpha(\alpha+\tau)t_*^2(t_*+|t|)^{-3},\quad |\ww_a^{{\rm L},X}|\lesssim_{\mathscr D_v}\alpha t_*(t_*+|t|)^{-2}.
	\end{equation}
	
	We next integrate the power of the self-force. Taking product of \eqref{eq:hmodels} with $m_a\gamma_a^3\ve_a$ and using \eqref{eq:L}, \eqref{eq:Q} and \eqref{eq:IL} gives
	\begin{align*}
		m_a\gamma_a^3\ve_a\cdot\ww_a^{{\rm self},X}
		&=\frac{2e_a^3}{3m_a}\gamma_a\ve_a\cdot\dot{\EE}_b^{{\rm self},X}-\Ical_a^{{\rm L},X}+\frac{2e_a^4}{3m_a^2}\EE_b^{{\rm self},X}\cdot(\EE_b^{{\rm self},X}+\ve_a\times\HH_b^{{\rm self},X}).
	\end{align*}
	By \eqref{eq:fieldderivatives}, $\dot{\EE}_b^{{\rm self},X}$ is the derivative along $\xx_a(t)$. Lemma~\ref{lem:globalfields} and \eqref{eq:globaldecay} give $\gamma_a\ve_a\cdot\EE_b^{{\rm self},X}\to0$ as $t\to\pm\infty$. Integrating by parts and using $\dot\gamma_a=\gamma_a^3\ve_a\cdot\ww_a$, we obtain
	\begin{equation*}
		\int_{\R}\gamma_a\ve_a\cdot\dot{\EE}_b^{{\rm self},X}\,\dd t=-\int_{\R}\bigl(\gamma_a\EE_b^{{\rm self},X}\cdot\ww_a+\gamma_a^3(\ve_a\cdot\EE_b^{{\rm self},X})(\ve_a\cdot\ww_a)\bigr)\,\dd t.
	\end{equation*}
	On the other hand, \eqref{eq:L} and \eqref{eq:wL} give
	\begin{equation*}
		\gamma_a\EE_b^{{\rm self},X}\cdot\ww_a^{{\rm L},X}+\gamma_a^3(\ve_a\cdot\EE_b^{{\rm self},X})(\ve_a\cdot\ww_a^{{\rm L},X})=\frac{e_a}{m_a}\EE_b^{{\rm self},X}\cdot(\EE_b^{{\rm self},X}+\ve_a\times\HH_b^{{\rm self},X}).
	\end{equation*}
	Consequently,
	\begin{align}\label{eq:appintegratedselfpower}
		&\int_{\R}m_a\gamma_a^3\ve_a\cdot\ww_a^{{\rm self},X}\,\dd t+\int_{\R}\Ical_a^{{\rm L},X}\,\dd t\nonumber\\
		&=-\frac{2e_a^3}{3m_a}\int_{\R}\bigl(\gamma_a\EE_b^{{\rm self},X}\cdot(\ww_a-\ww_a^{{\rm L},X})+\gamma_a^3(\ve_a\cdot\EE_b^{{\rm self},X})(\ve_a\cdot(\ww_a-\ww_a^{{\rm L},X}))\bigr)\,\dd t.
	\end{align}	
	By Lemma~\ref{lem:globalfields}, $|\EE_b^{{\rm self},X}|\lesssim_{\mathscr D_v}|e_b|(t_*+|t|)^{-2}$. By \eqref{eq:applienard}, \eqref{eq:IL}, \eqref{eq:appaccdifference} and uniform subluminality for $\ve_a$,
	\begin{align*}
		&|\Ical_a-\Ical_a^{{\rm L},X}|+\frac{2|e_a|^3}{3m_a}|\EE_b^{{\rm self},X}||\ww_a-\ww_a^{{\rm L},X}|\\
		\lesssim_{\mathscr D_v}&\frac{2e_a^2}{3m_a}\bigl(m_a(|\ww_a|+|\ww_a^{{\rm L},X}|)+|e_a||\EE_b^{{\rm self},X}|\bigr)|\ww_a-\ww_a^{{\rm L},X}|
		\lesssim_{\mathscr D_v}\frac{2e_a^2}{3} \alpha^2(\alpha+\tau)t_*^3(t_*+|t|)^{-5}.
	\end{align*}
	It follows from \eqref{eq:appintegratedselfpower} that
	\begin{equation*}
		\left|\int_{\R}\bigl(m_a\gamma_a^3\ve_a\cdot\ww_a^{{\rm self},X}+\Ical_a\bigr)\,\dd t\right|\lesssim_{\mathscr D_v}\frac{2e_a^2}{3t_*}\alpha^2(\alpha+\tau).
	\end{equation*}
	Finally, integrating \eqref{eq:appcrossbalance} and applying \eqref{eq:appintlimits} and \eqref{eq:appraddecomposition} gives
	\begin{equation*}
		\begin{aligned}
			\Ecal_{\rm part}^--\Ecal_{\rm part}^{+,X}-\Ecal_{\rm rad}^X
			&=\sum_{a=1}^2m_a(\gamma_a^--\gamma_a^{+,X})-\Ecal_{\rm rad}^X\\
			&=-\sum_{a=1}^2\int_{\R}\bigl(m_a\gamma_a^3\ve_a\cdot\ww_a^{{\rm self},X}+\Ical_a\bigr)\,\dd t.
		\end{aligned}
	\end{equation*}
	As $\sum_{a=1}^2\frac{2e_a^2}{3t_*}\leq(m_1+m_2)\tau$, the preceding estimate proves \eqref{eq:appnetbalance}.
\end{proof}

\subsection*{Strict energy loss for small coupling}
\begin{lemma}\label{lem:DabEH}
	We have the formula
		\begin{equation*}
		\EE_b^v(t)=\frac{e_b\gamma_b(t'_{ab}(t))\xx_{ab}(t)}{\bigl(|\xx_{ab}(t)|^2+(\gamma_b(t'_{ab}(t)))^2(\ve_b(t'_{ab}(t))\cdot\xx_{ab}(t))^2\bigr)^{3/2}},\quad
		\HH_b^v(t)=\ve_b(t'_{ab}(t))\times\EE_b^v(t),
	\end{equation*}
	where 
	\begin{align}\label{eq:Dab}
		\xx_{ab}(t)&:=\xx_a(t)-\xx_b(t'_{ab}(t))-(t-t'_{ab}(t))\ve_b(t'_{ab}(t))\\
		&=\xx_a(t)-\xx_b(t)+\int_{t'_{ab}(t)}^t\bigl(\ve_b(u)-\ve_b(t'_{ab}(t))\bigr)\,\dd u\nonumber\\
		&=\xx_a(t)-\xx_b(t)+\int_{t'_{ab}(t)}^t(t-u)\ww_b(u)\,\dd u.\nonumber
	\end{align}	
\end{lemma}
\begin{proof}
	For fixed $t$, consider the uniformly moving source with trajectory $u\mapsto\xx_b(t'_{ab}(t))+(u-t'_{ab}(t))\ve_b(t'_{ab}(t))$. Its retarded time at $(t,\xx_a(t))$ is also $t'_{ab}(t)$ by \eqref{eq:null}, and thus the fields generated by this trajectory with charge $e_b$ is the same as $(\EE_b^v(t),\HH_b^v(t))$ by \eqref{eq:lw}. Thus the field formulas follow from \eqref{eq:uniform}. The second displacement identity follows by integrating the velocity, and the third by interchanging the order of integration using \eqref{eq:vaj}.
\end{proof}
\begin{theorem}[Strict net particle energy loss]\label{thm:appstrictloss}
	Under Convention~\ref{conv:globalcentering}, there exist $\alpha_0,\tau_0>0$ depending only on $\mathscr D_v$, such that for $0<\alpha\leq \alpha_0$, $0<\tau\leq\tau_0$ and $X\in\{\mathrm F,\mathrm V\}$, the solution of Theorem~\ref{thm:global} satisfies
	\begin{align}
		\Ecal_{\rm rad}^X\sim_{\mathscr D_v}\Ecal_{\rm part}^--\Ecal_{\rm part}^{+,X}\sim_{\mathscr D_v}m_*\tau \alpha^2.\label{eq:appstrictloss}
	\end{align}
	In particular, the outgoing total particle energy is strictly smaller than the incoming total particle energy, and
	\begin{equation*}
		\left|\frac{\Ecal_{\rm part}^--\Ecal_{\rm part}^{+,X}}{\Ecal_{\rm rad}^X}-1\right|\lesssim_{\mathscr D_v}\alpha+\tau.
	\end{equation*}
\end{theorem}
\begin{proof}
	Choose $\alpha_0\leq1$ and $\tau_0\leq1$ within the range of Theorem~\ref{thm:global}. We shall decrease both constants below. By \eqref{eq:smallparams},
	\begin{equation}\label{eq:appchargesum}
		\frac32m_*\tau\leq\frac{e_1^2+e_2^2}{t_*}\leq\frac32(m_1+m_2)\tau.
	\end{equation}
	The upper bound of $\Ecal_{\rm rad}^{X}$ follows from \eqref{eq:appraddecomposition} and \eqref{eq:appchargesum}. For the lower bound, we estimate the total radiation profile $\boldsymbol{\mathcal A}_1+\boldsymbol{\mathcal A}_2$ in two opposite directions. We show that in at least one direction the two contributions cannot cancel, uniformly in $e_1/e_2$.
	
	Fix $X\in\{\mathrm F,\mathrm V\}$. By Theorem~\ref{thm:global}, $\underline{\eta}^X\in\Bcal_{\underline{c},\alpha}$ with $\underline{c}$ depending only on $\mathscr D_v$. Since $t_a(0)=0$ by \eqref{eq:timeparam}, \eqref{eq:tailtrial} at $\zeta=0$ gives 
	\begin{equation}\label{eq:xxa0}
		|\xx_a(0)-\bvec_a^-|\lesssim_{\mathscr D_v}\alpha t_*.
	\end{equation}
	Integrating the velocity estimate in \eqref{eq:globaldecay} from $0$ to $t$ gives
	\begin{equation}\label{eq:xvlambda}
		|\xx_a(t)-\ve_a^-t-\bvec_a^-|\lesssim_{\mathscr D_v}\alpha (t_*+|t|),\quad |\ve_a(t)-\ve_a^-|\lesssim_{\mathscr D_v}\alpha.
	\end{equation}
	Recall the incoming free lines and displacement in \eqref{eq:comparisonfreegeometry}.
	By \eqref{eq:xvlambda} and $t-t'_{ab}(t)=R_{ab}(t)\lesssim_{\mathscr D_v}t_*+|t|$ from \eqref{eq:globaldelay}, thus by \eqref{eq:Dab}
	\begin{equation*}
		|\xx_{ab}(t)-\xx_{ab}^{-}(t)|\lesssim_{\mathscr D_v}\alpha (t_*+|t|).
	\end{equation*}	
	Recall the incoming free fields in \eqref{eq:EHb}.
	Thus by the estimates above and \ref{lem:DabEH}
	\begin{equation*}
		|\EE_b^v(t)-\EE_b^-(t)|+|\HH_b^v(t)-\HH_b^-(t)|\lesssim_{\mathscr D_v}|e_b|\alpha (t_*+|t|)^{-2}.
	\end{equation*}
	
	Recall the Lorentz acceleration $\ww_a^-$ on the incoming free lines from \eqref{eq:firstvariationacc}.
	By \eqref{eq:L}, \eqref{eq:xvlambda}, \eqref{eq:globalfieldv}, \eqref{eq:smallparams} and the preceding field comparison,
	\begin{align*}
		&\left|\frac{e_a}{m_a\gamma_a}\Lcal(\ve_a;\EE_b^v,\HH_b^v)-\ww_a^-(t)\right|\lesssim_{\mathscr D_v}\frac{|e_1e_2|}{m_a}\alpha(t_*+|t|)^{-2}
		\lesssim_{\mathscr D_v}\alpha^2t_*(t_*+|t|)^{-2}.
	\end{align*}
	 Adding the radiation-field and self-acceleration bounds from \eqref{eq:globalfieldr} and \eqref{eq:wself} in \eqref{eq:models} gives
	\begin{align}\label{eq:wlambda}
		|\ww_a(t)-\ww_a^-(t)|
		\lesssim_{\mathscr D_v}\alpha(\alpha+\tau)t_*(t_*+|t|)^{-2}.
	\end{align}
	
	Put $\nn_0=\ve_1^-/|\ve_1^-|$. By Convention~\ref{conv:globalcentering}, $\ve_2^-=-|\ve_2^-|\nn_0$, $\nn_0\cdot\bvec_a^-=0$ and $|\bvec_a^-|=t_*/2$. Hence $\EE_b^-(0)=e_b\gamma_b^-(\bvec_a^--\bvec_b^-)/t_*^3$ is perpendicular to both incoming velocities. By \eqref{eq:L},
	\begin{equation}\label{eq:appleadingacc}
		\ww_a^-(0)=\frac{e_1e_2\gamma_b^-(1-\ve_a^-\cdot\ve_b^-)}{m_a\gamma_a^-t_*^3}(\bvec_a^--\bvec_b^-),\quad
		|\ww_a^-(0)|\sim_{\mathscr D_v}\frac{\alpha}{t_*}.
	\end{equation}
We define the leading total radiation profile at $(0,\pm\nn_0)$ by
	\begin{align}\label{eq:appleadingprofile}
		\boldsymbol{\Acal}_{\pm}
		:=\sum_{a=1}^2e_a\frac{\pm\nn_0\times((\pm\nn_0-\ve_a^-)\times\ww_a^-(0))}{(1\mp\nn_0\cdot\ve_a^-)^3}
		=-\frac{e_1\ww_1^-(0)}{(1\mp|\ve_1^-|)^2}-\frac{e_2\ww_2^-(0)}{(1\pm|\ve_2^-|)^2},
	\end{align}
	where we used $\nn_0\cdot\ww_a^-(0)=0$. The coefficient matrix mapping $(e_1\ww_1^-(0),e_2\ww_2^-(0))$ to $(-	\boldsymbol{\Acal}_+,-	\boldsymbol{\Acal}_{-})$ acts on each spatial component and has determinant
	\begin{equation*}
		\frac{1}{(1-|\ve_1^-|)^2(1-|\ve_2^-|)^2}-\frac{1}{(1+|\ve_1^-|)^2(1+|\ve_2^-|)^2}>0.
	\end{equation*}
	Thus by \eqref{eq:appleadingacc}
	\begin{equation}\label{eq:appdirectionbound}
		\max_{\pm}|\boldsymbol{\Acal}_{\pm}|\gtrsim\frac{\alpha}{t_*}\sqrt{e_1^2+e_2^2}.
	\end{equation}
	
    Without loss of generality, assume $+$ attain the maximum in \eqref{eq:appdirectionbound}. For $0<\delta\leq1$, consider
	\begin{equation*}
		U_{\delta}:=\{(t,\nn)\in\R\times\mathbb S^2:|t|\leq\delta t_*,\ |\nn-\nn_0|\leq\delta\}.
	\end{equation*}
	For $(t,\nn)\in U_{\delta}$, let $t'_a=t'_a(t,\nn)$ be the retarded time at null infinity as in \ref{lem:nullinfinity}, so that $t=t'_a-\nn\cdot\xx_a(t'_a)$. The derivative of $u\mapsto u-\nn\cdot\xx_a(u)$ is at least $1-\beta$ by \eqref{eq:globaldecay}. Comparing the values at $u=t'_a$ and $u=0$ gives by \eqref{eq:xxa0}
	\begin{align*}
		(1-\beta)|t'_a|\leq|t+\nn\cdot\xx_a(0)|\leq |t|+|\nn-\nn_0||\bvec_a^-|+|\xx_a(0)-\bvec_a^-|\lesssim_{\mathscr D_v}(\delta+\alpha)t_*.
	\end{align*}
	By the jerk bound in \eqref{eq:globaldecay} and the acceleration estimate \eqref{eq:wlambda} at $t=0$, we then have
	\begin{align*}
		|\ww_a(t'_a)-\ww_a^-(0)|
		\leq |t'_a|\sup_{u\in\R}|\jerk_a(u)|+|\ww_a(0)-\ww_a^-(0)|
		\lesssim_{\mathscr D_v}\frac{\alpha}{t_*}(\delta+\alpha+\tau).
	\end{align*}
	By \eqref{eq:xvlambda}, comparing \eqref{eq:appprofile} with \eqref{eq:appleadingprofile} therefore gives, throughout $U_{\delta}$,
	\begin{equation*}
		\left|\sum_{a=1}^2\boldsymbol{\mathcal A}_a(t,\nn)-\boldsymbol{\Acal}_{+}\right|
		\lesssim_{\mathscr D_v} \frac{\alpha}{t_*}\sqrt{e_1^2+e_2^2}\,(\delta+\alpha+\tau),
	\end{equation*}
	Choose $\delta$ then $\alpha_0,\tau_0$ small enough, by \eqref{eq:appdirectionbound},
	\begin{equation*}
		\left|\sum_{a=1}^2\boldsymbol{\mathcal A}_a(t,\nn)\right|\gtrsim\frac{\alpha}{t_*}\sqrt{e_1^2+e_2^2}\quad\text{on }U_{\delta}.
	\end{equation*}
	The spherical cap $|\nn-\nn_0|\leq\delta$ has area $\pi\delta^2$, so $U_{\delta}$ has measure $2\pi\delta^3t_*$. Restricting the integral in \eqref{eq:appradiation} to $U_{\delta}$ and using \eqref{eq:appchargesum}, we obtain
	\begin{equation*}
		\Ecal_{\rm rad}^X\gtrsim_{\mathscr D_v} \frac{\delta^3}{8}\frac{(e_1^2+e_2^2)\alpha^2}{t_*}\gtrsim_{\mathscr D_v}m_*\tau \alpha^2.
	\end{equation*}
	 Dividing \eqref{eq:appnetbalance} by $\Ecal_{\rm rad}^X$ gives the relative error bound. Decreasing $\alpha_0,\tau_0$ once more if needed, \eqref{eq:appstrictloss} is obtained.
\end{proof}

\section{Quantitative model comparison}\label{sec:hierarchy}
We first compare the full \LL{} model $\mathrm F$, the velocity-field reduction $\mathrm V$ and the Synge model $\mathrm S$ in \eqref{eq:hmodels}--\eqref{eq:models}. We then compare the Synge scattering map $\mathcal S^{\mathrm{S}}$ with the Hamiltonian scattering map $\mathcal S^{\mathrm{H}}$ and compute the signed deflection angles $\Theta_a^X$ through second order in the charge product $e_1e_2$.

\begin{convention}\label{conv:comparison}
	Under the hypotheses of Theorem~\ref{thm:global}, for $X\in\{\mathrm F,\mathrm V,\mathrm S\}$ we prescribe the same masses $m_a$, charges $e_a$ and incoming data $(\underline{\ve}^-,\underline{\bvec}^-)$ in the frame of Convention~\ref{conv:globalcentering}. The impact parameter $t_*$ is defined in \eqref{eq:impact}. The parameters $\alpha,\tau$ are given by \eqref{eq:smallparams}. Unless otherwise indicated, the constants depend only on $\mathscr D_v$ in Notation~\ref{not:globaldata}.
	
	Let $\underline{\eta}^X\in\Bcal_{\underline{c},\alpha}$ be the fixed point of the map $\Phi^X$ in Definition~\ref{def:globalmap}, \eqref{eq:fixedmap}. Definition~\ref{def:globalball} specifies the norm $\norm{\cdot}$ in \eqref{eq:weight} and the ball $\Bcal_{\underline{c},\alpha}$ in \eqref{eq:globalball}. For $t=t_a(\zeta)$ as in \eqref{eq:timeparam}, write the reconstructed position as $\xx_a^X(t)$, the velocity as $\ve_a^X(t)$ and the acceleration as $\ww_a^X(t)$, following \eqref{eq:globalacceleration}--\eqref{eq:reconstruct} in Definition~\ref{def:globalreconstruct}. The superscripts $v,r$ in \eqref{eq:lw} distinguish the velocity fields $(\EE_b^v,\HH_b^v)$ from the radiation fields $(\EE_b^r,\HH_b^r)$.
\end{convention}

\begin{definition}\label{def:comparison}
	For $X,Y\in\{\mathrm F,\mathrm V,\mathrm S\}$ define the trajectory distance $\Delta_{XY}$ by
	\begin{equation}\label{eq:distmodels}
		\Delta_{XY}:=\max_{a=1,2}\sup_{t\in\R}\left(|\ve_a^X(t)-\ve_a^Y(t)|+\frac{|\xx_a^X(t)-\xx_a^Y(t)|}{t_*+|t|}\right).
	\end{equation}
	For the modified scattering maps $\mathcal S^X$ of Definition~\ref{def:globalscattering}, we measure the outgoing offsets $\bvec_a^{+,X}$ in units of $t_*$. Thus the absolute value of a difference of outgoing data in \eqref{eq:globalscattering} is
	\begin{equation}\label{eq:scatteringdatanorm}
		\big|(\underline{\delta\ve},\underline{\delta\bvec})\big|:=\max_{a=1,2}\left(|\delta\ve_a|+t_*^{-1}|\delta\bvec_a|\right).
	\end{equation}
\end{definition}

\subsection*{Quantitative comparison of the scattering solutions}
\begin{lemma}[Difference of the fixed-point maps]\label{lem:mapcomparison}
	For each $\underline{\eta}\in\Bcal_{\underline{c},\alpha}$, the maps $\Phi^{\mathrm{F}},\Phi^{\mathrm{V}},\Phi^{\mathrm{S}}$ in Definition~\ref{def:globalmap} satisfy
	\begin{equation}\label{eq:mapcomparison}
		\norm{\Phi^{\mathrm{F}}(\underline{\eta})-\Phi^{\mathrm{V}}(\underline{\eta})}\lesssim_{\mathscr D_v}\tau \alpha^2,\quad \norm{\Phi^{\mathrm{V}}(\underline{\eta})-\Phi^{\mathrm{S}}(\underline{\eta})}\lesssim_{\mathscr D_v}\tau \alpha.
	\end{equation}
\end{lemma}
\begin{proof}
	Fix $\underline{\eta}\in\Bcal_{\underline{c},\alpha}$ and $\zeta\in\Omega_{\underline{h}}$. As in Remark~\ref{rem:monomials}, write $R=R_{ab}$ and evaluate the source velocity $\ve_b$, acceleration $\ww_b$ and jerk $\jerk_b$ at the retarded argument $\zeta_{ab}$ of Lemma~\ref{lem:root}. Since Theorem~\ref{thm:global} fixes $\underline{c}$ in terms of $\mathscr D_v$, Lemmas~\ref{lem:root} and \ref{lem:delayed} give, by \eqref{eq:rootgeometry} and \eqref{eq:globaldelayedbounds},
	\begin{equation*}
		|R|\sim_{\mathscr D_v}t_*e^{\abs{\Re\zeta}},\quad |\ww_b|\lesssim_{\mathscr D_v}\alpha t_*^{-1}e^{-2\abs{\Re\zeta}},\quad |\jerk_b|\lesssim_{\mathscr D_v}\alpha t_*^{-2}e^{-5\abs{\Re\zeta}/2}.
	\end{equation*}
	At fixed $\underline{\eta}$, all three maps in \eqref{eq:fixedmap} use the same trial trajectory. Hence the reference acceleration $\ww_a^0$ in \eqref{eq:reference} and the mutual Lorentz term $e_a\Lcal(\ve_a;\EE_b,\HH_b)/(m_a\gamma_a)$ in \eqref{eq:models} cancel in \eqref{eq:mapcomparison}. In $\Phi_a^{\mathrm{F}}-\Phi_a^{\mathrm{V}}$ the terms involving only $(\EE_b^v,\HH_b^v)$ also cancel by \eqref{eq:diff}. For the remaining terms in the second row of \eqref{eq:monomials}, we use the products in \eqref{eq:error} of Lemma~\ref{lem:pointwise}. Before multiplication by $\frac{2e_a^2|e_1e_2|}{3m_a^2}$ we obtain
	\begin{align*}
		|\ww_b|\,|R|^{-2}&\lesssim_{\mathscr D_v}\alpha t_*^{-3}e^{-4\abs{\Re\zeta}},\quad
		|\ww_b|^2|R|^{-1}\lesssim_{\mathscr D_v}\alpha^2t_*^{-3}e^{-5\abs{\Re\zeta}},\\
		|\jerk_b|\,|R|^{-1}&\lesssim_{\mathscr D_v}\alpha t_*^{-3}e^{-7\abs{\Re\zeta}/2}.
	\end{align*}
	The mixed and purely radiative terms in the third row of \eqref{eq:monomials} satisfy, before multiplication by $\frac{2e_a^2e_1^2e_2^2}{3m_a^3}$,
	\begin{equation*}
		|\ww_b|\,|R|^{-3}\lesssim_{\mathscr D_v}\alpha t_*^{-4}e^{-5\abs{\Re\zeta}},\quad |\ww_b|^2|R|^{-2}\lesssim_{\mathscr D_v}\alpha^2t_*^{-4}e^{-6\abs{\Re\zeta}}.
	\end{equation*}
	By \eqref{eq:smallparams}, $|e_1e_2|/m_a\le \alpha t_*$ and $\frac{2e_a^2}{3m_a}\le\tau t_*$. Multiplying by the prefactors in \eqref{eq:monomials} and using $\alpha\le1$ gives
	\begin{equation*}
		|\Phi_a^{\mathrm{F}}(\underline{\eta})(\zeta)-\Phi_a^{\mathrm{V}}(\underline{\eta})(\zeta)|\lesssim_{\mathscr D_v}\tau \alpha^2t_*^{-1}e^{-7\abs{\Re\zeta}/2}.
	\end{equation*}
	
	For $\Phi_a^{\mathrm{V}}-\Phi_a^{\mathrm{S}}$, the second and third rows of the $\mathrm V$ column of \eqref{eq:monomials} give, by \eqref{eq:reducedbound},
	\begin{align*}
		|R|^{-3}+|\ww_b|\,|R|^{-2}&\lesssim_{\mathscr D_v}t_*^{-3}e^{-3\abs{\Re\zeta}},\quad
		|R|^{-4}\lesssim_{\mathscr D_v}t_*^{-4}e^{-4\abs{\Re\zeta}}.
	\end{align*}
	Multiplication by $\frac{2e_a^2|e_1e_2|}{3m_a^2}$ and $\frac{2e_a^2e_1^2e_2^2}{3m_a^3}$, respectively, yields
	\begin{equation*}
		|\Phi_a^{\mathrm{V}}(\underline{\eta})(\zeta)-\Phi_a^{\mathrm{S}}(\underline{\eta})(\zeta)|\lesssim_{\mathscr D_v}\tau \alpha t_*^{-1}e^{-3\abs{\Re\zeta}}.
	\end{equation*}
	Since $e^{-7\abs{\Re\zeta}/2}\le e^{-3\abs{\Re\zeta}}\le W(\Re\zeta)$ throughout $\Omega_{\underline{h}}$, taking the norm \eqref{eq:weight} proves \eqref{eq:mapcomparison}.
\end{proof}

\begin{lemma}[Real-trajectory and field differences]\label{lem:realcomparison}
	For $X,Y\in\{\mathrm F,\mathrm V,\mathrm S\}$, let $t'_{ab,X}$ and $t'_{ab,Y}$ denote the respective retarded times at $t$. For $t\in\R$ and $a=1,2$,
	\begin{align}\label{eq:realcomparison}
		|\xx_a^X(t)-\xx_a^Y(t)|&\lesssim_{\mathscr D_v}\norm{\underline{\eta}^X-\underline{\eta}^Y}(t_*+|t|),\\
		|\ve_a^X(t)-\ve_a^Y(t)|&\lesssim_{\mathscr D_v}\norm{\underline{\eta}^X-\underline{\eta}^Y},\nonumber\\
		|\ww_a^X(t)-\ww_a^Y(t)|&\lesssim_{\mathscr D_v}\norm{\underline{\eta}^X-\underline{\eta}^Y}t_*(t_*+|t|)^{-2}.\nonumber
	\end{align}
	At the respective retarded arguments,
	\begin{align}\label{eq:realretardedcomparison}
		|\ve_b^X(t'_{ab,X})-\ve_b^Y(t'_{ab,Y})|+|\nn_{ab}^X-\nn_{ab}^Y|&\lesssim_{\mathscr D_v}\norm{\underline{\eta}^X-\underline{\eta}^Y},\\
		|\ww_b^X(t'_{ab,X})-\ww_b^Y(t'_{ab,Y})|&\lesssim_{\mathscr D_v}\norm{\underline{\eta}^X-\underline{\eta}^Y}t_*(t_*+|t|)^{-2}.\nonumber
	\end{align}
	With $\Delta$ denoting differences evaluated on the respective trajectories and retarded times,
	\begin{align}\label{eq:realfieldcomparison}
		|\Delta\EE_b^v|+|\Delta\HH_b^v|&\lesssim_{\mathscr D_v}|e_b|\norm{\underline{\eta}^X-\underline{\eta}^Y}(t_*+|t|)^{-2},\\
		|\Delta\EE_b^r|+|\Delta\HH_b^r|&\lesssim_{\mathscr D_v}|e_b|\norm{\underline{\eta}^X-\underline{\eta}^Y}t_*(t_*+|t|)^{-3}.\nonumber
	\end{align}
\end{lemma}
\begin{proof}
	For $t=t_a(u)$, $u\in\R$, the weight on the right-hand side of \eqref{eq:trialdiff} is bounded by $1$, and $t_*e^{\abs{u}}\sim_{\mathscr D_v}t_*+|t|$ by \eqref{eq:timeparam}. This gives the first two inequalities in \eqref{eq:realcomparison}. By \eqref{eq:globalacceleration}, the reference accelerations $\ww^0$ cancel, and \eqref{eq:weight} gives
	\begin{align*}
		|\ww_a^X(t)-\ww_a^Y(t)|&\le t_*^{-1}W(u)\norm{\underline{\eta}^X-\underline{\eta}^Y}
		\lesssim_{\mathscr D_v}t_*(t_*+|t|)^{-2}\norm{\underline{\eta}^X-\underline{\eta}^Y},
	\end{align*}
	where $W(u)\le e^{-2\abs{u}}$. This proves the third inequality in \eqref{eq:realcomparison}. 
	
	At the respective retarded arguments, \eqref{eq:globalretardedgeometry} gives the first inequality in \eqref{eq:realretardedcomparison} for the velocity and direction, and also
	\begin{equation}\label{eq:realRdiff}
		|\Delta R_{ab}|=|t'_{ab,X}-t'_{ab,Y}|\lesssim_{\mathscr D_v}(t_*+|t|)\norm{\underline{\eta}^X-\underline{\eta}^Y}.
	\end{equation}
	For the delayed acceleration we need the sharper real-axis jerk bound in \eqref{eq:globaldecay}, which is stronger than the complex estimate in \eqref{eq:deltaj}. By \eqref{eq:shift} and \eqref{eq:timeparam}, both retarded times have the same sign as $t$ when $|t|/t_*$ is sufficiently large. Thus \eqref{eq:globaldelay} gives $t_*+|w|\sim_{\mathscr D_v}t_*+|t|$ on the real segment joining the two retarded times. By \eqref{eq:realcomparison}, \eqref{eq:globaldecay} and \eqref{eq:realRdiff},
	\begin{align*}
		&|\ww_b^X(t'_{ab,X})-\ww_b^Y(t'_{ab,Y})|
		\le |(\ww_b^X-\ww_b^Y)(t'_{ab,X})|+\left|\int_{t'_{ab,Y}}^{t'_{ab,X}}\jerk_b^Y(w)\,\dd w\right|\\
		&\lesssim_{\mathscr D_v}t_*(t_*+|t|)^{-2}\norm{\underline{\eta}^X-\underline{\eta}^Y}+\alpha t_*(t_*+|t|)^{-3}|t'_{ab,X}-t'_{ab,Y}|
		\lesssim_{\mathscr D_v}t_*(t_*+|t|)^{-2}\norm{\underline{\eta}^X-\underline{\eta}^Y}.
	\end{align*}
	This completes \eqref{eq:realretardedcomparison}. 
	
	To compare the fields, first note that by \eqref{eq:globaldelay} and \eqref{eq:realRdiff}, for $k=1,2$,
	\begin{equation*}
		|(R_{ab}^X)^{-k}-(R_{ab}^Y)^{-k}|\lesssim_{\mathscr D_v}(t_*+|t|)^{-k}\norm{\underline{\eta}^X-\underline{\eta}^Y}.
	\end{equation*}
	The bounded coefficients of $e_bR_{ab}^{-2}$ and of $e_b\ww_b(t')R_{ab}^{-1}$ in \eqref{eq:lw} depend on $\nn_{ab}$ and $\ve_b(t')$, with denominators bounded away from zero by \eqref{eq:globaldecay}. By \eqref{eq:realcomparison} and \eqref{eq:realretardedcomparison}, the differences of $\ve_a(t)$, $\ve_b(t')$ and $\nn_{ab}$ between models $X$ and $Y$ are bounded by $C_{\mathscr D_v}\norm{\underline{\eta}^X-\underline{\eta}^Y}$. Consequently, using \eqref{eq:globaldecay}, \eqref{eq:globaldelay} and \eqref{eq:realretardedcomparison},
	\begin{align*}
		|\Delta\EE_b^v|+|\Delta\HH_b^v|&\lesssim_{\mathscr D_v}|e_b|(t_*+|t|)^{-2}\norm{\underline{\eta}^X-\underline{\eta}^Y},\\
		|\Delta\EE_b^r|+|\Delta\HH_b^r|&\lesssim_{\mathscr D_v}|e_b|\big((t_*+|t|)^{-1}|\Delta\ww_b(t')|+\alpha t_*(t_*+|t|)^{-3}\norm{\underline{\eta}^X-\underline{\eta}^Y}\big)\\
		&\lesssim_{\mathscr D_v}|e_b|t_*(t_*+|t|)^{-3}\norm{\underline{\eta}^X-\underline{\eta}^Y}.
	\end{align*}
\end{proof}

\begin{theorem}[Uniform model comparison]\label{thm:compare}
	Under the hypotheses of Convention~\ref{conv:comparison}, we have
	\begin{equation}\label{eq:comparison}
		\norm{\underline{\eta}^{\mathrm{F}}-\underline{\eta}^{\mathrm{V}}}\lesssim\tau \alpha^2,\quad \norm{\underline{\eta}^{\mathrm{V}}-\underline{\eta}^{\mathrm{S}}}\lesssim\tau \alpha,\quad \norm{\underline{\eta}^{\mathrm{F}}-\underline{\eta}^{\mathrm{S}}}\lesssim\tau \alpha,
	\end{equation}
	and, with $\Delta_{XY}$ as in Definition~\ref{def:comparison},
	\begin{equation}\label{eq:comparisontrajectories}
		\Delta_{\mathrm{FV}}\lesssim\tau \alpha^2,\quad \Delta_{\mathrm{VS}}\lesssim\tau \alpha,\quad \Delta_{\mathrm{FS}}\lesssim\tau \alpha.
	\end{equation}
	Moreover, the modified scattering maps $\mathcal S^X$ of Definition~\ref{def:globalscattering} satisfy
	\begin{equation}\label{eq:comparisonoutgoing}
		|\mathcal{S}^{\mathrm{F}}(\underline{\ve}^-,\underline{\bvec}^-)-\mathcal{S}^{\mathrm{V}}(\underline{\ve}^-,\underline{\bvec}^-)|\lesssim\tau \alpha^2,\quad
		|\mathcal{S}^{\mathrm{V}}(\underline{\ve}^-,\underline{\bvec}^-)-\mathcal{S}^{\mathrm{S}}(\underline{\ve}^-,\underline{\bvec}^-)|\lesssim\tau \alpha,
	\end{equation}
	and
	\begin{equation}\label{eq:singleoffset}
		|\bvec_a^{+,X}-\bvec_a^-|\lesssim \alpha t_*,\quad X\in\{\mathrm F,\mathrm V,\mathrm S\}.
	\end{equation}
\end{theorem}
\begin{proof}
	Recall that the choices in Theorem~\ref{thm:global} make the Lipschitz bound in \eqref{eq:contraction} at most $1/2$ for all three maps. Since $\underline{\eta}^X=\Phi^X(\underline{\eta}^X)$ and $\underline{\eta}^Y=\Phi^Y(\underline{\eta}^Y)$, we have
	\begin{align*}
		\norm{\underline{\eta}^X-\underline{\eta}^Y}&\le\norm{\Phi^X(\underline{\eta}^X)-\Phi^X(\underline{\eta}^Y)}+\norm{\Phi^X(\underline{\eta}^Y)-\Phi^Y(\underline{\eta}^Y)}\\
		&\le\tfrac12\norm{\underline{\eta}^X-\underline{\eta}^Y}+\norm{\Phi^X(\underline{\eta}^Y)-\Phi^Y(\underline{\eta}^Y)}.
	\end{align*}
	Moving the first term on the right to the left and using \eqref{eq:mapcomparison} of Lemma~\ref{lem:mapcomparison} proves the first two inequalities in \eqref{eq:comparison}, and so the third as $\alpha\le1$. By \eqref{eq:realcomparison} of Lemma~\ref{lem:realcomparison}, $\Delta_{XY}\lesssim_{\mathscr D_v}\norm{\underline{\eta}^X-\underline{\eta}^Y}$, so \eqref{eq:comparison} yields \eqref{eq:comparisontrajectories}. Letting $t\to+\infty$ gives $|\ve_a^{+,X}-\ve_a^{+,Y}|\le\Delta_{XY}$.
	
	Let $\CC_a^{+,X}$ be the coefficient in \eqref{eq:C} evaluated at the outgoing velocities $\underline{\ve}^{+,X}$. To estimate $\bvec_a^{+,X}-\bvec_a^{+,Y}$, we use the position expansion \eqref{eq:scat} of Proposition~\ref{prop:conditional}. We have
	\begin{equation*}
	\xx_a^X(t)-t\ve_a^{+,X}+\CC_a^{+,X}\log(t/t_*)\to \bvec_a^{+,X}
	\end{equation*}
	as $t\to+\infty$. Its derivative tends to zero by \eqref{eq:vdecay}, and its second derivative $\ww_a^X(t)-\CC_a^{+,X}/t^2$ has a finite first moment on $[t_*,\infty)$ by \eqref{eq:adecay}. Integrating twice and evaluating at $t=t_*$ gives
	\begin{equation}\label{eq:offsetintegral}
		\bvec_a^{+,X}=\xx_a^X(t_*)-t_*\ve_a^{+,X}
		-\int_{t_*}^\infty(u-t_*)\left(\ww_a^X(u)-\frac{\CC_a^{+,X}}{u^2}\right)\dd u.
	\end{equation}
	With $\Delta$ as in Lemma~\ref{lem:realcomparison}, we need a finite first moment for $\Delta\ww_a(t)-\Delta\CC_a^+/t^2$. The $t^{-2}$ bound in \eqref{eq:realcomparison} alone is insufficient.
	We use the displacement $\xx_{ab}$ and the representation of $(\EE_b^v,\HH_b^v)$ from \ref{lem:DabEH}, now comparing with the outgoing lines $\ve_a^{+,X}t$. 
	
	By \eqref{eq:globaldecay} and \eqref{eq:realcomparison}, for $t\ge0$,
	\begin{align*}
		|\ve_a^X(t)-\ve_a^{+,X}|&\leq\int_t^\infty|\ww_a^X(u)|\,\dd u\lesssim \frac{\alpha t_*}{t_*+t},\\
		|\Delta\ve_a(t)-\Delta\ve_a^+|&\leq\int_t^\infty|\Delta\ww_a(u)|\,\dd u\lesssim\frac{t_*}{t_*+t}\norm{\underline{\eta}^X-\underline{\eta}^Y}.
	\end{align*}
	Moreover, by \eqref{eq:xxa0} and \eqref{eq:realcomparison} at $t=0$, $	|\xx_a^X(0)-\bvec_a^-|\lesssim \alpha t_*$, $|\Delta\xx_a(0)|\lesssim t_*\norm{\underline{\eta}^X-\underline{\eta}^Y}$.
	Integrating the preceding velocity estimates from $0$ to $t$ and recalling the definition of $L_*(t)$ in \eqref{eq:logweight}, we obtain
	\begin{align*}
		|\xx_a^X(t)-t\ve_a^{+,X}-\bvec_a^-|
		&\leq|\xx_a^X(0)-\bvec_a^-|+\int_0^t|\ve_a^X(u)-\ve_a^{+,X}|\,\dd u\lesssim \alpha t_*L_*(t),\\
		|\Delta\xx_a(t)-t\Delta\ve_a^+|
		&\leq|\Delta\xx_a(0)|+\int_0^t|\Delta\ve_a(u)-\Delta\ve_a^+|\,\dd u
		\lesssim t_*L_*(t)\norm{\underline{\eta}^X-\underline{\eta}^Y}.
	\end{align*}
	We use the last representation of $\xx_{ab}^X$ in \eqref{eq:Dab}.
	For sufficiently large $t/t_*$, we have $t'_{ab,X}\sim_{\mathscr D_v}t$ by \eqref{eq:shift}, \eqref{eq:timeparam} and \eqref{eq:globaldelay}. Hence $t_*+u\sim_{\mathscr D_v}t$ for every $u\in[t'_{ab,X},t]$. By \eqref{eq:globaldecay} and \eqref{eq:globaldelay},
	\begin{align*}
		\left|\int_{t'_{ab,X}}^t(t-u)\ww_b^X(u)\,\dd u\right|
		\lesssim_{\mathscr D_v}\alpha t_*.
	\end{align*} 
	By \eqref{eq:realcomparison} and \eqref{eq:realRdiff},
	\begin{align*}
		\left|\Delta\!\left(\int_{t'_{ab}}^t(t-u)\ww_b(u)\,\dd u\right)\right|
		\lesssim t_*\norm{\underline{\eta}^X-\underline{\eta}^Y}+\frac{\alpha t_*}{t}|t'_{ab,X}-t'_{ab,Y}|
		\lesssim t_*\norm{\underline{\eta}^X-\underline{\eta}^Y}.
	\end{align*}
 Similarly,  by \eqref{eq:globaldecay} and \eqref{eq:realRdiff}
 \begin{equation*}
 	|\ve_b^Y(t'_{ab,X})-\ve_b^Y(t'_{ab,Y})|\lesssim \alpha t_*t^{-2}|t'_{ab,X}-t'_{ab,Y}|\lesssim \alpha t_*t^{-1}\norm{\underline{\eta}^X-\underline{\eta}^Y}.
 \end{equation*}
	Combining these estimates with $|\bvec_a^--\bvec_b^-|=t_*$ from Convention~\ref{conv:globalcentering} gives
	\begin{align}
		\left|t^{-1}{\xx_{ab}^X(t)}-(\ve_a^{+,X}-\ve_b^{+,X})\right|+|\ve_b^X(t'_{ab,X})-\ve_b^{+,X}|&\lesssim t^{-1}{t_*L_*(t)},\label{eq:argudiff0}\\
		\left|\Delta\!\left(t^{-1}{\xx_{ab}(t)}-\ve_a^++\ve_b^+\right)\right|+|\Delta(\ve_b(t'_{ab})-\ve_b^+)|&\lesssim t^{-1}{t_*L_*(t)}\norm{\underline{\eta}^X-\underline{\eta}^Y}.\label{eq:argudiff1}
	\end{align}	
By \eqref{eq:globaldecay}, the velocity arguments remain in the ball of radius $\beta<1$. Moreover, since $|\ve_a^--\ve_b^-|>0$ by \eqref{eq:impact} and $|\ve_a^+-\ve_a^-|\lesssim_{\mathscr D_v}\alpha$ by \eqref{eq:globaldecay}, we have $|\ve_a^+-\ve_b^+|\gtrsim_{\mathscr D_v}|\ve_a^--\ve_b^-|\gtrsim_{\mathscr D_v} 1$ for sufficiently small $\alpha$. Thus by \eqref{eq:argudiff0}, ${\xx_{ab}^X(t)}/t\sim_{\mathscr D_v} 1$.

Now by \ref{lem:DabEH} and \eqref{eq:L}, the velocity-field acceleration $e_a\Lcal(\ve_a;\EE_b^v,\HH_b^v)/(m_a\gamma_a)$ is $e_1e_2/(m_at^2)$ times a smooth function of $(\xx_{ab}(t)/t,\ve_a(t),\ve_b(t'_{ab}))$. At $(\ve_a^+-\ve_b^+,\ve_a^+,\ve_b^+)$ the same formula gives $\CC_a^+/t^2$ by \eqref{eq:freelorentz}. Moreover, the estimate ${\xx_{ab}^X(t)}/t\sim_{\mathscr D_v} 1$ shows that the first and second order derivative of this function is uniformly bounded. Thus by \eqref{eq:argudiff0} and \eqref{eq:argudiff1}, together with \eqref{eq:smallparams}, we have
	\begin{align*}
		&\left|\frac{e_a}{m_a\gamma_a^X}\Lcal(\ve_a^X;\EE_b^{v,X},\HH_b^{v,X})-\frac{\CC_a^{+,X}}{t^2}\right|\lesssim \alpha t_*^2t^{-3}L_*(t),\\
		&\left|\Delta\frac{e_a}{m_a\gamma_a}\Lcal(\ve_a;\EE_b^{v},\HH_b^{v})-\frac{\Delta\CC_a^+}{t^2}\right|\lesssim \alpha t_*^2t^{-3}L_*(t)\norm{\underline{\eta}^X-\underline{\eta}^Y}.
	\end{align*}

	By \eqref{eq:globalfieldr} and \eqref{eq:realfieldcomparison}, the radiation-field acceleration $e_a\Lcal(\ve_a;\EE_b^r,\HH_b^r)/(m_a\gamma_a)$ and its difference satisfy the same bounds without $L_*(t)$. For $(\mathrm V,\mathrm S)$ the estimate $|\ww_a^{{\rm self},\mathrm{V}}|\lesssim\tau \alpha t_*^2t^{-3}$ in \eqref{eq:wself} suffices since $\ww_a^{{\rm self},\mathrm{S}}=0$. For $(\mathrm F,\mathrm V)$ we first keep the $\mathrm F$ trajectory fixed. By \eqref{eq:error}, \eqref{eq:globaldelay} and \eqref{eq:wwa}, \eqref{eq:jerka},
	\begin{equation*}
		|\ww_a^{{\rm self},\mathrm{F}}-\ww_a^{{\rm self},\mathrm{V}}|\lesssim\tau \alpha^2t_*^3t^{-4}.
	\end{equation*}
	
	It remains to estimate the change in $\ww_a^{{\rm self},\mathrm{V}}$ when its arguments are evaluated on the $\mathrm F$ trajectory instead of the $\mathrm V$ trajectory. By \eqref{eq:realcomparison} and \eqref{eq:realretardedcomparison}, the differences of these coefficients for the monomials in the $\mathrm V$ column of \eqref{eq:monomials} in Remark~\ref{rem:monomials} are bounded by $C_{\mathscr D_v}\norm{\underline{\eta}^{\mathrm F}-\underline{\eta}^{\mathrm V}}$. Moreover, \eqref{eq:globaldelay} and \eqref{eq:realRdiff} imply
	\begin{equation*}
		|\Delta(R^{-k})|\lesssim_{\mathscr D_v}(t_*+t)^{-k}\norm{\underline{\eta}^{\mathrm F}-\underline{\eta}^{\mathrm V}},\quad k=2,3,4.
	\end{equation*}
	Using also the delayed acceleration bounds \eqref{eq:wwa} and \eqref{eq:realretardedcomparison}, we obtain
	\begin{equation*}
		|\Delta(\ww_bR^{-2})|\lesssim_{\mathscr D_v}t_*(t_*+t)^{-4}\norm{\underline{\eta}^{\mathrm F}-\underline{\eta}^{\mathrm V}}.
	\end{equation*}
	Thus the differences of the monomials in the second and third rows of the $\mathrm V$ column, including their coefficients, are bounded by $C_{\mathscr D_v}(t_*+t)^{-3}\norm{\underline{\eta}^{\mathrm F}-\underline{\eta}^{\mathrm V}}$ and $C_{\mathscr D_v}(t_*+t)^{-4}\norm{\underline{\eta}^{\mathrm F}-\underline{\eta}^{\mathrm V}}$, respectively. Multiplying by their prefactors and using \eqref{eq:smallparams}, the change in $\ww_a^{{\rm self},\mathrm{V}}$ is bounded by $C_{\mathscr D_v}\tau \alpha t_*^2t^{-3}\norm{\underline{\eta}^{\mathrm F}-\underline{\eta}^{\mathrm V}}$.

	Combining these estimates in \eqref{eq:models} and using \eqref{eq:comparison}, we obtain
	\begin{align}
		\left|\ww_a^X(t)-t^{-2}{\CC_a^{+,X}}\right|&\lesssim \alpha t_*^2t^{-3}L_*(t),\label{eq:outgoingtailuniform}\\
		\left|\Delta\ww_a(t)-t^{-2}{\Delta\CC_a^+}\right|&\lesssim t_*^2t^{-3}L_*(t)\times
		\begin{cases}
			\tau \alpha^2,&(X,Y)=(\mathrm F,\mathrm V),\\
			\tau \alpha,&(X,Y)=(\mathrm V,\mathrm S).
		\end{cases}\label{eq:outgoingtaildifference}
	\end{align}
	For bounded $t/t_*\ge1$ the same bounds follow directly from \eqref{eq:globaldecay}, \eqref{eq:realcomparison} and \eqref{eq:C}. Applying \eqref{eq:comparisontrajectories} and \eqref{eq:outgoingtaildifference} to \eqref{eq:offsetintegral} gives
	\begin{equation*}
		|\bvec_a^{+,\mathrm{F}}-\bvec_a^{+,\mathrm{V}}|\lesssim\tau \alpha^2t_*,
		\quad |\bvec_a^{+,\mathrm{V}}-\bvec_a^{+,\mathrm{S}}|\lesssim\tau \alpha t_*.
	\end{equation*}
	This proves \eqref{eq:comparisonoutgoing} by \eqref{eq:scatteringdatanorm}. Finally, applying \eqref{eq:xvlambda} at $t=t_*$, $|\ve_a^{+,X}-\ve_a^-|\lesssim \alpha$ from \eqref{eq:globaldecay} and \eqref{eq:outgoingtailuniform} to \eqref{eq:offsetintegral} gives \eqref{eq:singleoffset}.
\end{proof}

\begin{remark}[Decay and charge-scaling orders]\label{rem:comparisonorders}
	Recall the field estimates \eqref{eq:globalfieldv} and \eqref{eq:globalfieldr} of Lemma~\ref{lem:globalfields}. By \eqref{eq:globaldecay}, \eqref{eq:globaldelay}, \eqref{eq:fielddotboundv} and \eqref{eq:fielddotboundr},
	\begin{align*}
		|\dot\EE_b^v|+|\dot\HH_b^v|&\lesssim_{\mathscr D_v}|e_b|(t_*+|t|)^{-3},\quad
		|\dot\EE_b^r|+|\dot\HH_b^r|\lesssim_{\mathscr D_v}|e_b|\alpha t_*(t_*+|t|)^{-4}.
	\end{align*}
	Under the charge scaling $e_a\mapsto\lambda e_a$, with the masses, $t_*$, unscaled charges and incoming velocities fixed, \eqref{eq:smallparams} gives $\alpha,\tau=O(\lambda^2)$ as $\lambda\to0$. Together with the prefactors in Remark~\ref{rem:monomials}, the preceding estimates give the orders in Table~\ref{tab:orders}, where the mixed part of $\Qcal(\ve_a;\EE_b,\HH_b)$ denotes $\Qcal(\ve_a;\EE_b,\HH_b)-\Qcal(\ve_a;\EE_b^v,\HH_b^v)-\Qcal(\ve_a;\EE_b^r,\HH_b^r)$. 
	\begin{table}[htbp]
		\centering\small
		\caption{Decay orders at fixed parameters and charge-scaling orders at fixed $t/t_*$.}\label{tab:orders}
		\begin{tabular}{@{}lll@{}}
			\toprule
			Contribution to $\ww_a$ & Large $|t|$ & $e_a\mapsto\lambda e_a$\\
			\midrule
			$\frac{e_a}{m_a\gamma_a}\Lcal(\ve_a;\EE_b^v,\HH_b^v)$ & $O(|t|^{-2})$ & $O(\lambda^2)$\\
			$\frac{e_a}{m_a\gamma_a}\Lcal(\ve_a;\EE_b^r,\HH_b^r)$ & $O(|t|^{-3})$ & $O(\lambda^4)$\\
			$\frac{2e_a^3}{3m_a^2}\Lcal(\ve_a;\dot\EE_b^v,\dot\HH_b^v)$ & $O(|t|^{-3})$ & $O(\lambda^4)$\\
			$\frac{2e_a^4}{3m_a^3\gamma_a}\Qcal(\ve_a;\EE_b^v,\HH_b^v)$ & $O(|t|^{-4})$ & $O(\lambda^6)$\\
			$\frac{2e_a^3}{3m_a^2}\Lcal(\ve_a;\dot\EE_b^r,\dot\HH_b^r)$ & $O(|t|^{-4})$ & $O(\lambda^6)$\\
			Mixed part of $\frac{2e_a^4}{3m_a^3\gamma_a}\Qcal(\ve_a;\EE_b,\HH_b)$ & $O(|t|^{-5})$ & $O(\lambda^8)$\\
			$\frac{2e_a^4}{3m_a^3\gamma_a}\Qcal(\ve_a;\EE_b^r,\HH_b^r)$ & $O(|t|^{-6})$ & $O(\lambda^{10})$\\
			\bottomrule
		\end{tabular}
	\end{table}
	
	At fixed limiting velocities, the coefficient of $t^{-2}$ in the acceleration expansion is the same for all three models by \eqref{eq:adecay}, whereas the higher-order asymptotic terms and the outgoing scattering data may differ. The uniform comparison estimates \eqref{eq:comparison} and \eqref{eq:comparisontrajectories} of Theorem~\ref{thm:compare} give
	\begin{align*}
		\norm{\underline{\eta}^{\mathrm{F}}-\underline{\eta}^{\mathrm{V}}}+\Delta_{\mathrm{FV}}=O(\lambda^6),\quad
		\norm{\underline{\eta}^{\mathrm{V}}-\underline{\eta}^{\mathrm{S}}}+\Delta_{\mathrm{VS}}=O(\lambda^4),\quad
		\norm{\underline{\eta}^{\mathrm{F}}-\underline{\eta}^{\mathrm{S}}}+\Delta_{\mathrm{FS}}=O(\lambda^4).
	\end{align*}
	The implicit constants depend only on the fixed data. These are quantitative error bounds and do not assert convergence of a power series in $\lambda$.
\end{remark}

\subsection*{Improved estimates for outgoing velocities}
To compare the outgoing velocities $\ve_a^{+,X}$, we integrate by parts the contribution of the field derivatives $(\dot\EE_b^{{\rm self},X},\dot\HH_b^{{\rm self},X})$ to the self-acceleration $\ww_a^{{\rm self},X}$ in \eqref{eq:hmodels}.

\begin{lemma}[Integrated \LL{} identity]\label{lem:integrated}
	Let $(\xx_1,\xx_2)$ be a classical solution of \eqref{eq:models} for $X\in\{\mathrm F,\mathrm V,\mathrm S\}$. For $\{a,b\}=\{1,2\}$, recall the fields $(\EE_b^{{\rm self},X},\HH_b^{{\rm self},X})$ defined in \eqref{eq:integratedfields}. The mutual Lorentz acceleration in \eqref{eq:models} always uses the full fields $(\EE_b,\HH_b)$. Define the corrected velocity $\uu_a$ by
	\begin{equation}\label{eq:Ydef}
		\uu_a=\ve_a-\frac{2e_a^3}{3m_a^2}\Lcal(\ve_a;\EE_b^{{\rm self},X},\HH_b^{{\rm self},X}).
	\end{equation}
	With dots as in \eqref{eq:fieldderivatives},
	\begin{align}\label{eq:schott}
		\dot\uu_a&=\frac{e_a}{m_a\gamma_a}\Lcal(\ve_a;\EE_b,\HH_b)+\frac{2e_a^4}{3m_a^3\gamma_a}\Qcal(\ve_a;\EE_b^{{\rm self},X},\HH_b^{{\rm self},X})\nonumber\\
		&\quad-\frac{2e_a^3}{3m_a^2}\left[\ww_a\times\HH_b^{{\rm self},X}-(\ve_a\cdot\EE_b^{{\rm self},X})\ww_a-(\ww_a\cdot\EE_b^{{\rm self},X})\ve_a\right].
	\end{align}
	For the solution of Theorem~\ref{thm:global}, $\uu_a(t)\to\ve_a^\pm$ as $t\to\pm\infty$ and
	\begin{align}\label{eq:scatterintegral}
		\ve_a^+-\ve_a^-&=\int_{\R}\frac{e_a}{m_a\gamma_a}\Lcal(\ve_a;\EE_b,\HH_b)\,\dd t+\frac{2e_a^4}{3m_a^3}\int_{\R}\frac{1}{\gamma_a}\Qcal(\ve_a;\EE_b^{{\rm self},X},\HH_b^{{\rm self},X})\,\dd t\nonumber\\
		&-\frac{2e_a^3}{3m_a^2}\int_{\R}\left[\ww_a\times\HH_b^{{\rm self},X}-(\ve_a\cdot\EE_b^{{\rm self},X})\ww_a-(\ww_a\cdot\EE_b^{{\rm self},X})\ve_a\right]\dd t.
	\end{align}
	All three integrals in \eqref{eq:scatterintegral} converge absolutely. For $X=\mathrm S$ the last two integrals vanish.
\end{lemma}
\begin{proof}
	By \eqref{eq:L}, \eqref{eq:vaj} and the derivative convention \eqref{eq:fieldderivatives} along $\xx_a(t)$,
	\begin{align*}
		\frac{\dd}{\dd t}\Lcal(\ve_a;\EE_b^{{\rm self},X},\HH_b^{{\rm self},X})
		&=\Lcal(\ve_a;\dot{\EE}_b^{{\rm self},X},\dot{\HH}_b^{{\rm self},X})+\ww_a\times\HH_b^{{\rm self},X}\\
		&\quad-(\ve_a\cdot\EE_b^{{\rm self},X})\ww_a-(\ww_a\cdot\EE_b^{{\rm self},X})\ve_a.
	\end{align*}
	We now differentiate $\uu_a$ in \eqref{eq:Ydef} and substitute \eqref{eq:hmodels}--\eqref{eq:models} for $\ww_a$. The two terms containing $\Lcal(\ve_a;\dot{\EE}_b^{{\rm self},X},\dot{\HH}_b^{{\rm self},X})$ cancel, giving \eqref{eq:schott}.
	
	For a global solution, \eqref{eq:globalfieldv}--\eqref{eq:globalfieldr} and \eqref{eq:integratedfields} imply $|\EE_b^{{\rm self},X}|+|\HH_b^{{\rm self},X}|\lesssim |e_b|(t_*+|t|)^{-2}$. By \eqref{eq:Ydef}, \eqref{eq:L} and \eqref{eq:smallparams}, $|\uu_a(t)-\ve_a(t)|\lesssim\tau \alpha t_*^2(t_*+|t|)^{-2}$. Hence $\uu_a(t)\to\ve_a^\pm$ by \eqref{eq:asymdata}. By \eqref{eq:L}, \eqref{eq:Q}, \eqref{eq:globaldecay} and \eqref{eq:smallparams}, the integrands in \eqref{eq:scatterintegral} satisfy
	\begin{align}\label{eq:integrandbounds}
		\left|\frac{e_a}{m_a\gamma_a}\Lcal(\ve_a;\EE_b,\HH_b)\right|
		&\lesssim \alpha t_*(t_*+|t|)^{-2},\nonumber\\
		\left|\frac{2e_a^4}{3m_a^3\gamma_a}\Qcal(\ve_a;\EE_b^{{\rm self},X},\HH_b^{{\rm self},X})\right|
		&\lesssim\tau \alpha^2t_*^3(t_*+|t|)^{-4},\\
		\frac{2|e_a|^3}{3m_a^2}\left|\ww_a\times\HH_b^{{\rm self},X}-(\ve_a\cdot\EE_b^{{\rm self},X})\ww_a-(\ww_a\cdot\EE_b^{{\rm self},X})\ve_a\right|
		&\lesssim\tau \alpha^2t_*^3(t_*+|t|)^{-4}.\nonumber
	\end{align}
	Both functions $(t_*+|t|)^{-2}$ and $(t_*+|t|)^{-4}$ are integrable on $\R$. Integrating \eqref{eq:schott} from $-\infty$ to $+\infty$ proves \eqref{eq:scatterintegral}.
\end{proof}

\begin{proposition}[Improved estimates for the outgoing velocities]\label{prop:velocitycomparison}
	Under Convention~\ref{conv:comparison}, the outgoing velocities $\ve_a^{+,X}$ in Definition~\ref{def:globalscattering} satisfy
	\begin{align}\label{eq:velocitycomparison}
		\max_{a=1,2}|\ve_a^{+,\mathrm{F}}-\ve_a^{+,\mathrm{V}}|&\lesssim\tau \alpha^3,\nonumber\\
		\max_{a=1,2}|\ve_a^{+,\mathrm{V}}-\ve_a^{+,\mathrm{S}}|+\max_{a=1,2}|\ve_a^{+,\mathrm{F}}-\ve_a^{+,\mathrm{S}}|&\lesssim\tau \alpha^2.
	\end{align}
\end{proposition}
\begin{proof}
	Subtract \eqref{eq:scatterintegral} of Lemma~\ref{lem:integrated} for $X$ and $Y$. The common incoming velocity $\ve_a^-$ cancels. First keep the field choice $(\EE_b^{{\rm self},X},\HH_b^{{\rm self},X})$ in \eqref{eq:integratedfields} fixed and change the trajectory from $\underline{\xx}^X$ to $\underline{\xx}^Y$. With $\Delta$ as in Lemma~\ref{lem:realcomparison}, \eqref{eq:realfieldcomparison} gives
	\begin{equation*}
		|\Delta\EE_b^{{\rm self},X}|+|\Delta\HH_b^{{\rm self},X}|\lesssim |e_b|(t_*+|t|)^{-2}\norm{\underline{\eta}^X-\underline{\eta}^Y}.
	\end{equation*}
	By \eqref{eq:gamma}, \eqref{eq:L}, \eqref{eq:Q} and \eqref{eq:realcomparison}, the differences of the three integrands in \eqref{eq:scatterintegral}, including the prefactors, satisfy
	\begin{align*}
		\left|\Delta\!\left(\frac{e_a}{m_a\gamma_a}\Lcal(\ve_a;\EE_b,\HH_b)\right)\right|
		&\lesssim \alpha t_*(t_*+|t|)^{-2}\norm{\underline{\eta}^X-\underline{\eta}^Y},\\
		\left|\Delta\!\left(\frac{2e_a^4}{3m_a^3\gamma_a}\Qcal(\ve_a;\EE_b^{{\rm self},X},\HH_b^{{\rm self},X})\right)\right|
		&\lesssim\tau \alpha^2t_*^3(t_*+|t|)^{-4}\norm{\underline{\eta}^X-\underline{\eta}^Y},\\
		\frac{2|e_a|^3}{3m_a^2}\left|\Delta\!\left(\ww_a\times\HH_b^{{\rm self},X}-(\ve_a\cdot\EE_b^{{\rm self},X})\ww_a
		-(\ww_a\cdot\EE_b^{{\rm self},X})\ve_a\right)\right|
		&\lesssim\tau \alpha t_*^3(t_*+|t|)^{-4}\norm{\underline{\eta}^X-\underline{\eta}^Y}.
	\end{align*}
	The second bound uses the quadratic dependence of $\Qcal$ on $(\EE_b^{{\rm self},X},\HH_b^{{\rm self},X})$. In the third bound the factor $|\Delta\ww_a(t)|$ contributes at most $C_{\mathscr D_v}t_*(t_*+|t|)^{-2}\norm{\underline{\eta}^X-\underline{\eta}^Y}$ by \eqref{eq:realcomparison}.
	
	Now keep the trajectory $\underline{\xx}^Y$ fixed and replace $(\EE_b^{{\rm self},X},\HH_b^{{\rm self},X})$ by $(\EE_b^{{\rm self},Y},\HH_b^{{\rm self},Y})$ in the last two integrals of \eqref{eq:scatterintegral}. The first integrand $e_a\Lcal(\ve_a;\EE_b,\HH_b)/(m_a\gamma_a)$ uses the full fields $(\EE_b,\HH_b)$ in every model, so this replacement leaves it unchanged.
	
	For $(X,Y)=(\mathrm F,\mathrm V)$ the omitted fields are $(\EE_b^r,\HH_b^r)$. The quadratic difference consists of the mixed part of $\Qcal(\ve_a;\EE_b,\HH_b)$ in Remark~\ref{rem:comparisonorders} and $\Qcal(\ve_a;\EE_b^r,\HH_b^r)$. By \eqref{eq:globalfieldv}--\eqref{eq:globalfieldr}, the difference of the second integrands is bounded, up to a constant, by
	\begin{equation*}
		\frac{2e_a^2e_1^2e_2^2}{3m_a^3}
		\left(\frac{\alpha t_*}{(t_*+|t|)^5}+\frac{\alpha^2t_*^2}{(t_*+|t|)^6}\right)
		\lesssim\tau \alpha^3t_*^4(t_*+|t|)^{-5}.
	\end{equation*}
	The difference of the last integrands satisfies the same bound since
	\begin{equation*}
	\frac{2|e_a|^3}{3m_a^2}|\ww_a|\bigl(|\EE_b^r|+|\HH_b^r|\bigr)
	\lesssim\tau \alpha^3t_*^4(t_*+|t|)^{-5}
	\end{equation*}
	by \eqref{eq:globaldecay} and \eqref{eq:globalfieldr}. For $(X,Y)=(\mathrm V,\mathrm S)$, the fields $(\EE_b^{{\rm self},\mathrm{S}},\HH_b^{{\rm self},\mathrm{S}})$ vanish by \eqref{eq:integratedfields}, so the last two bounds in \eqref{eq:integrandbounds} apply directly.
	
	Integrating the estimates for both changes and using \eqref{eq:comparison} of Theorem~\ref{thm:compare} gives
	\begin{align*}
		|\ve_a^{+,\mathrm{F}}-\ve_a^{+,\mathrm{V}}|&\lesssim \alpha\norm{\underline{\eta}^{\mathrm{F}}-\underline{\eta}^{\mathrm{V}}}+\tau \alpha^3\lesssim\tau \alpha^3,\\
		|\ve_a^{+,\mathrm{V}}-\ve_a^{+,\mathrm{S}}|&\lesssim \alpha\norm{\underline{\eta}^{\mathrm{V}}-\underline{\eta}^{\mathrm{S}}}+\tau \alpha^2\lesssim\tau \alpha^2.
	\end{align*}
	The triangle inequality gives the bound for $|\ve_a^{+,\mathrm{F}}-\ve_a^{+,\mathrm{S}}|$.
\end{proof}

Under the charge scaling $e_a\mapsto\lambda e_a$ of Remark~\ref{rem:comparisonorders}, Proposition~\ref{prop:velocitycomparison} gives $|\ve_a^{+,\mathrm{F}}-\ve_a^{+,\mathrm{V}}|=O(\lambda^8)$ and $|\ve_a^{+,\mathrm{V}}-\ve_a^{+,\mathrm{S}}|+|\ve_a^{+,\mathrm{F}}-\ve_a^{+,\mathrm{S}}|=O(\lambda^6)$. The gain of two powers of $\lambda$ in \eqref{eq:velocitycomparison} applies to the outgoing velocities $\ve_a^{+,X}$ alone.

\subsection*{First-order weak deflection}

\begin{notation}\label{not:p}
	In the incoming centre-of-momentum frame fixed in Convention~\ref{conv:globalcentering}, recall $\Ecal_{\rm part}^-$ from \eqref{eq:Epm} and write $p=|\pp_1^-|=|\pp_2^-|$ using \eqref{eq:asymenergymomentum}.
	We use the following notation for the incoming angular momentum magnitude $M$ and relativistic relative speed $v_{\rm rel}^-$ (recall \eqref{eq:relgamma}):
	\begin{equation}\label{eq:scatteringparameters}
		M=|(\bvec_1^--\bvec_2^-)\times\pp_1^-|=t_*p,\quad v_{\rm rel}^-=\frac{\sqrt{(\gamma_{12}^-)^2-1}}{\gamma_{12}^-}
		=\frac{v}{1-\ve_1^-\cdot\ve_2^-}.
	\end{equation}
\end{notation}
\begin{definition}[Signed deflection angle]
	For $X\in\{\mathrm F,\mathrm V,\mathrm S\}$ let $\Theta_a^X$ be the signed angle from $\pp_a^-$ to $\pp_a^{+,X}$ in the plane of Corollary~\ref{cor:planarity}, positive towards $\widehat{\boldsymbol b}$ in \eqref{eq:comparisonfreegeometry}. In the weak-interaction regime, \eqref{eq:globaldecay} gives $\pp_a^{+,X}\cdot(\pp_a^-/p)>0$, and $(\pp_a^-/p,\widehat{\boldsymbol b})$ is an orthonormal basis of that plane. Thus
	\begin{equation}\label{eq:comparisonangle}
		\Theta_a^X=\arctan\frac{\pp_a^{+,X}\cdot\widehat{\boldsymbol b}}{\pp_a^{+,X}\cdot(\pp_a^-/p)}.
	\end{equation}
\end{definition}

\begin{corollary}[Leading weak deflection]\label{prop:weakdeflection}
	Assume Convention~\ref{conv:comparison} and Convention~\ref{conv:globalcentering}, let $\alpha\to0$ with $\mathscr D_v$ fixed and $0\le\tau\le1$. 
	Then
	\begin{align}\label{eq:weakdeflection}
		\Theta_a^X=\frac{2e_1e_2}{Mv_{\rm rel}^-}+O_{\mathscr D_v}(\alpha^2)=\frac{2e_1e_2\gamma_{12}^-\Ecal_{\rm part}^-}{t_*m_1m_2((\gamma_{12}^-)^2-1)}+O_{\mathscr D_v}(\alpha^2).
	\end{align}
\end{corollary}
\begin{proof}
	Recall the incoming particle energy $\Ecal_{\rm part}^-$ defined in \eqref{eq:Epm}. Squaring the total incoming four-momentum, whose spatial component vanishes by \eqref{eq:zeromomentum}, and using \eqref{eq:asymenergymomentum} and \eqref{eq:relgamma}, we obtain the formula
	\begin{equation*}
		\Ecal_{\rm part}^-=\sqrt{m_1^2+m_2^2+2m_1m_2\gamma_{12}^-}.
	\end{equation*}
	Since $v=p(1/\Ecal_1^-+1/\Ecal_2^-)$, we also have
	\begin{equation}\label{eq:comparisonCM}
		p\Ecal_{\rm part}^-=m_1m_2\sqrt{(\gamma_{12}^-)^2-1}=m_1m_2\gamma_{12}^-v_{\rm rel}^-.
	\end{equation}

	In \eqref{eq:comparisonangle}, the denominator $\pp_a^{+,X}\cdot(\pp_a^-/p)$ is $p+O_{\mathscr D_v}(\alpha)$ by \eqref{eq:globaldecay} and \eqref{eq:ep}. For the numerator, since $\pp_a^-\cdot\widehat{\boldsymbol b}=0$, \eqref{eq:SHfreeimpulses} and \eqref{eq:scatteringparameters} give
	\begin{align*}
		\pp_a^{+,\mathrm S}\cdot\widehat{\boldsymbol b}
		=\frac{2e_1e_2(1-\ve_a^-\cdot\ve_b^-)}{vt_*}+O_{\mathscr D_v}(\alpha^2)
		=\frac{2e_1e_2}{t_*v_{\rm rel}^-}+O_{\mathscr D_v}(\alpha^2).
	\end{align*}
	By \eqref{eq:smallparams} and \eqref{eq:comparisonCM}, substituting these estimates into \eqref{eq:comparisonangle} proves \eqref{eq:weakdeflection} for $\mathrm S$. 
	\eqref{eq:velocitycomparison} gives $|\Theta_a^X-\Theta_a^{\mathrm{S}}|\lesssim\tau \alpha^2$ for $X=\mathrm V,\mathrm F$, which proves the assertion.
\end{proof}

\subsection*{Comparison with the instantaneous relativistic Hamiltonian}
We compare the Synge model $\mathrm S$ in \eqref{eq:models} with the instantaneous Hamiltonian model $\mathrm H$ in \eqref{eq:hamiltonrel} and \eqref{eq:hamiltondynamics} of Appendix~\ref{sec:keplercomparators}. Both masses $m_1,m_2$ are finite. We use the same incoming velocities $\underline{\ve}^-$, offsets $\underline{\bvec}^-$ and impact parameter $t_*$ for both models. We extend Definition~\ref{def:comparison} to $(X,Y)=(\mathrm S,\mathrm H)$.

The incoming logarithmic coefficients $\CC_a^{-,\mathrm{S}}$ and $\CC_a^{-,\mathrm{H}}$ differ. Indeed, the incoming velocities $\ve_1^-,\ve_2^-$ are antiparallel by \eqref{eq:zeromomentum}. Thus $\sqrt{(\gamma_{12}^-)^2-1}=\gamma_1^-\gamma_2^-v$, where $v=|\ve_1^--\ve_2^-|$ by \eqref{eq:impact}. Equations \eqref{eq:C} and \eqref{eq:hamiltonlogcoefficient} give
\begin{equation*}
	\CC_a^{-,\mathrm{S}}=\frac{\CC_a^{-,\mathrm{H}}}{(\gamma_b^-)^2},\quad
	\CC_a^{-,\mathrm{H}}=\frac{e_1e_2(\ve_a^--\ve_b^-)}{m_a(\gamma_a^-)^3v^3}.
\end{equation*}
Consequently, we subtract the reference accelerations $\ww_a^{\mathrm{S},0}$ of \eqref{eq:reference} and $\ww_a^{\mathrm{H},0}$ of \eqref{eq:conservativereference} separately. A common subtraction would leave a nonzero $t^{-2}$ term in the incoming acceleration difference, which has infinite norm in \eqref{eq:weight}. For both remainders $\eta_a^X(\zeta)$ we use the same parametrization $t_a(\zeta)$ in \eqref{eq:timeparam} and weight $W$ in Definition~\ref{def:globalball}. In the norm of $\underline{\eta}^{\mathrm{S}}-\underline{\eta}^{\mathrm{H}}$, we restrict the supremum to a common, possibly narrower strip $\Omega_{\underline h}$ of the form \eqref{eq:strip}, as permitted by Corollary~\ref{cor:conservativenorm}.

\begin{theorem}[Synge--Hamiltonian scattering comparison]\label{thm:hamiltoncomparison}
	Assume the hypotheses of Theorems~\ref{thm:global} and \ref{thm:hamiltonscattering} with common incoming data $(\underline{\ve}^-,\underline{\bvec}^-)$, masses $m_a$ and charges $e_a$. There exist $\alpha_0>0$ depending only on $\mathscr D_v$ such that for $0<\alpha\le \alpha_0$ the acceleration remainders $\underline{\eta}^{\mathrm{S}},\underline{\eta}^{\mathrm{H}}$ and the trajectory distance $\Delta_{\mathrm{SH}}$ satisfy
	\begin{equation}\label{eq:SHcomparison}
		\norm{\underline{\eta}^{\mathrm{S}}-\underline{\eta}^{\mathrm{H}}}+\Delta_{\mathrm{SH}}\lesssim \alpha.
	\end{equation}
	Moreover, the modified scattering maps $\mathcal S^{\mathrm{S}}$ and $\mathcal S^{\mathrm{H}}$ of Definitions~\ref{def:globalscattering} and \ref{def:conservativescattering} satisfy, in the norm \eqref{eq:scatteringdatanorm},
	\begin{equation}\label{eq:SHscattering}
		|\mathcal S^{\mathrm{S}}(\underline{\ve}^-,\underline{\bvec}^-)-\mathcal S^{\mathrm{H}}(\underline{\ve}^-,\underline{\bvec}^-)|\lesssim \alpha.
	\end{equation}
And	for $\{a,b\}=\{1,2\}$, the outgoing velocities satisfy
	\begin{equation}\label{eq:SHimpulse}
		\ve_a^{+,\mathrm{S}}-\ve_a^{+,\mathrm{H}}
		=-\frac{2e_1e_2(\ve_a^-\cdot\ve_b^-)}{m_a\gamma_a^-vt_*}\frac{\bvec_a^--\bvec_b^-}{t_*}+O_{\mathscr D_v}(\alpha^2).
	\end{equation}
	In particular, $|\ve_a^{+,\mathrm{S}}-\ve_a^{+,\mathrm{H}}|\sim \alpha$. 
\end{theorem}
\begin{proof}
	By Theorem~\ref{thm:global} and Corollary~\ref{cor:conservativenorm}, $\norm{\underline{\eta}^{\mathrm{S}}}+\norm{\underline{\eta}^{\mathrm{H}}}\lesssim \alpha$ on the common strip. The triangle inequality gives the remainder estimate in \eqref{eq:SHcomparison}. To compare the physical trajectories, recall $\xx_a^-$ from \eqref{eq:comparisonfreegeometry}. We claim that for $X\in\{\mathrm S,\mathrm H\}$,
	\begin{equation}\label{eq:SHfreelines}
		|\ve_a^X(t)-\ve_a^-|+\frac{|\xx_a^X(t)-\xx_a^-(t)|}{t_*+|t|}\lesssim \alpha,\quad t\in\R.
	\end{equation}
	The velocity estimate follows from \eqref{eq:globaldecay} and \eqref{eq:hamiltonglobaldecay}. At $t=-t_*$ the incoming logarithm vanishes. Thus \eqref{eq:tailtrial} and \eqref{eq:timeparam} for $\mathrm S$, and \eqref{eq:hamiltontails} for $\mathrm H$, give $|\xx_a^X(-t_*)-\xx_a^-(-t_*)|\lesssim \alpha t_*$. Integrating $\ve_a^X-\ve_a^-$ from $-t_*$ to $t$ proves \eqref{eq:SHfreelines}. Hence $\Delta_{\mathrm{SH}}\lesssim \alpha$ by \eqref{eq:distmodels}, and $|\ve_a^{+,\mathrm{S}}-\ve_a^{+,\mathrm{H}}|\lesssim \alpha$ by \eqref{eq:asymdata}.
	
	The outgoing offsets satisfy
	\begin{align*}
		|\bvec_a^{+,\mathrm{S}}-\bvec_a^{+,\mathrm{H}}|
		&\le|\bvec_a^{+,\mathrm{S}}-\bvec_a^-|+|\bvec_a^{+,\mathrm{H}}-\bvec_a^-|
		\lesssim \alpha t_*
	\end{align*}
	by \eqref{eq:singleoffset} in Theorem~\ref{thm:compare} and \eqref{eq:hamiltonoffsetbound} of Theorem~\ref{thm:hamiltonscattering}. Together with the estimate for $|\ve_a^{+,\mathrm{S}}-\ve_a^{+,\mathrm{H}}|$, this proves \eqref{eq:SHscattering} by \eqref{eq:scatteringdatanorm}.
	
	We now prove \eqref{eq:SHimpulse}. Recall the free lines, displacement and transverse direction in \eqref{eq:comparisonfreegeometry} and their fields in \eqref{eq:EHb}. Let $\ff_a^{-,X}(t)$ denote the momentum force of model $X$ evaluated on $\underline{\xx}^-$. By \eqref{eq:hamiltondynamics}, \eqref{eq:Lacc} and Lemma~\ref{lem:uniform}, \eqref{eq:uniform},
	\begin{align}\label{eq:SHfreeforces}
		\ff_a^{-,\mathrm{H}}(t)&=e_1e_2\frac{\xx_{ab}^{-}(t)}{|\xx_{ab}^{-}(t)|^3},\quad
		\ff_a^{-,\mathrm{S}}(t)=e_a(\EE_b^-(t)+\ve_a^-\times\HH_b^-(t)),
	\end{align}
	where the free fields are given by \eqref{eq:EHb}.
	We show that for $X\in\{\mathrm S,\mathrm H\}$,
	\begin{equation}\label{eq:SHforceerror}
		|\dot\pp_a^X(t)-\ff_a^{-,X}(t)|\lesssim m_a\alpha^2t_*(t_*+|t|)^{-2}.
	\end{equation}
	For $\mathrm H$, \eqref{eq:SHfreelines} gives $|\xx_a^{\mathrm{H}}(t)-\xx_b^{\mathrm{H}}(t)-\xx_{ab}^{-}(t)|\lesssim \alpha(t_*+|t|)$. The derivative of $\rr\mapsto\rr/|\rr|^3$ is $O((t_*+|t|)^{-3})$ on the segment between the two displacements for small $\alpha$. This proves \eqref{eq:SHforceerror} by \eqref{eq:smallparams}. For $\mathrm S$, use the displacement $\xx_{ab}^{\mathrm{S}}(t)$ in \eqref{eq:Dab} from the proof of Theorem~\ref{thm:compare}. Since $\int_\R|\ww_b^{\mathrm{S}}(u)|\,\dd u\lesssim \alpha$ by \eqref{eq:globaldecay} and $t-t'_{ab,\mathrm S}=R_{ab}^{\mathrm{S}}\lesssim t_*+|t|$ by \eqref{eq:globaldelay}, we have
	\begin{equation*}
		|\xx_{ab}^{\mathrm{S}}(t)-\xx_{ab}^{-}(t)|
		\le\sum_{j=1}^2|\xx_j^{\mathrm{S}}(t)-\xx_j^-(t)|+R_{ab}^{\mathrm{S}}\int_{t'_{ab,\mathrm S}}^t|\ww_b^{\mathrm{S}}(u)|\,\dd u\lesssim \alpha(t_*+|t|).
	\end{equation*}
	Recall \ref{lem:DabEH}, applying \eqref{eq:uniform} to $\xx_{ab}^{\mathrm{S}}(t)$ and $\xx_{ab}^{-}(t)$, and using \eqref{eq:SHfreelines} for $\ve_a^{\mathrm{S}}(t)$ and $\ve_b^{\mathrm{S}}(t'_{ab,\mathrm S})$, bounds the difference of forces from velocity-fields by $O(|e_1e_2|\alpha (t_*+|t|)^{-2})$ as in the proof of \ref{thm:compare}. The radiation-field force $e_a(\EE_b^r+\ve_a^{\mathrm{S}}\times\HH_b^r)$ is $O(|e_1e_2|\alpha t_*(t_*+|t|)^{-3})$ by \eqref{eq:globalfieldr}. This proves \eqref{eq:SHforceerror} for $\mathrm S$.
	
	Integrating \eqref{eq:SHforceerror}, and using \eqref{eq:comparisonfreegeometry} and \eqref{eq:SHfreeforces}, we then obtain
	\begin{align}\label{eq:SHfreeimpulses}
		\pp_a^{+,\mathrm H}-\pp_a^-&=\int_\R\ff_a^{-,\mathrm{H}}(t)\,\dd t+O_{\mathscr D_v}(m_a\alpha^2)=\frac{2e_1e_2}{vt_*}\widehat{\boldsymbol b}+O_{\mathscr D_v}(m_a\alpha^2),\\
		\pp_a^{+,\mathrm S}-\pp_a^-&=\int_\R\ff_a^{-,\mathrm{S}}(t)\,\dd t+O_{\mathscr D_v}(m_a\alpha^2)=\frac{2e_1e_2(1-\ve_a^-\cdot\ve_b^-)}{vt_*}\widehat{\boldsymbol b}+O_{\mathscr D_v}(m_a\alpha^2).\nonumber
	\end{align}
	Since $\ve_a^-\cdot\widehat{\boldsymbol b}=0$ by Convention~\ref{conv:globalcentering}, the relation of $\ve_a$ and $\pp_a$ in\eqref{eq:ep} and \eqref{eq:comparisonfreegeometry} proves \eqref{eq:SHimpulse}. Finally, $\ve_a^-\cdot\ve_b^-<0$ by \eqref{eq:zeromomentum} and $|e_1e_2|/t_*=m_*\alpha$ by \eqref{eq:smallparams}. The magnitude of the leading term in \eqref{eq:SHimpulse} is therefore a strictly positive multiple of $\alpha$ depending only on $\mathscr D_v$.
\end{proof}

\begin{remark}\label{rem:SHscaling}
	Under the scaling $e_a\mapsto\lambda e_a$ of Remark~\ref{rem:comparisonorders}, the trajectory distance $\Delta_{\mathrm{SH}}$ and the scattering-map difference in \eqref{eq:SHscattering} are both comparable to $\lambda^2$. 
\end{remark}

\begin{corollary}[First-order comparison of scattering angles]\label{cor:SHangle}
	Under the hypotheses of Theorem~\ref{thm:hamiltoncomparison} and Convention~\ref{conv:globalcentering}, let $\alpha\to0$ with $\mathscr D_v$ fixed and $0\le\tau\le1$. Then for $X\in\{\mathrm F,\mathrm V,\mathrm S\}$ and $a=1,2$,
	\begin{equation}\label{eq:angleSHdifference}
		\Theta_a^X-\Theta^{\mathrm H}
		=\frac{2e_1e_2}{t_*\Ecal_{\rm part}^-}+O_{\mathscr D_v}(\alpha^2).
	\end{equation}
	In particular, $|\Theta^{\mathrm H}|<|\Theta_a^X|$ for sufficiently small $\alpha>0$.
\end{corollary}
\begin{proof}
	By \eqref{eq:globaldecay} and \eqref{eq:SHimpulse}, $\ve_a^{+,X}=\ve_a^-+O(\alpha)$ for $X=\mathrm S,\mathrm H$. Expanding \eqref{eq:comparisonangle} at $\ve_a^-$ and applying \eqref{eq:SHimpulse} gives
	\begin{align*}
		\Theta_a^{\mathrm S}-\Theta^{\mathrm H}
		&=\frac{(\ve_a^{+,\mathrm S}-\ve_a^{+,\mathrm H})\cdot\widehat{\boldsymbol b}}{|\ve_a^-|}+O(\alpha^2)\\
		&=-\frac{2e_1e_2(\ve_a^-\cdot\ve_b^-)}{Mv}+O(\alpha^2)
		=\frac{2e_1e_2}{t_*\Ecal_{\rm part}^-}+O(\alpha^2),
	\end{align*}
	where we used $M=t_*p$, $-\ve_a^-\cdot\ve_b^-=p^2/(\Ecal_1^-\Ecal_2^-)$ and $v=p\Ecal_{\rm part}^-/(\Ecal_1^-\Ecal_2^-)$ by \eqref{eq:scatteringparameters}, \eqref{eq:asymenergymomentum} and \eqref{eq:zeromomentum}. The assertion for $\mathrm V,\mathrm F$ follows from \eqref{eq:velocitycomparison}. 
\end{proof}
\begin{remark}
	Equation \eqref{eq:angleSHdifference} can also be obtained directly. By \eqref{eq:scatteringparameters}, \eqref{eq:asymenergymomentum} and \eqref{eq:zeromomentum},
	\begin{equation*}
		\frac{1}{v_{\rm rel}^-}-\frac1v
		=-\frac{\ve_1^-\cdot\ve_2^-}{v}
		=\frac{p^2}{v\Ecal_1^-\Ecal_2^-}
		=\frac{p}{\Ecal_{\rm part}^-}.
	\end{equation*}
	Subtracting \eqref{eq:angle} from \eqref{eq:weakdeflection} and using $M=t_*p$ gives
	\begin{equation*}
		\Theta_a^X-\Theta^{\mathrm H}
		=\frac{2e_1e_2}{M}\left(\frac{1}{v_{\rm rel}^-}-\frac1v\right)+O(\alpha^2)
		=\frac{2e_1e_2}{t_*\Ecal_{\rm part}^-}+O(\alpha^2).
	\end{equation*}
	
	We can also compare these angles with the Newtonian relative scattering angle $\Theta^{\mathrm K}$. For the same incoming velocities and offsets, \eqref{eq:keplerrelative} and \eqref{eq:impact} give $v_\infty=v$ and the Newtonian angular momentum magnitude is $\mu vt_*$, where $\mu=m_1m_2/(m_1+m_2)$. Hence the Rutherford formula \eqref{eq:rutherford} yields
	\begin{equation*}
		\Theta^{\mathrm K}=2\arctan\frac{e_1e_2}{\mu t_*v^2}
		=\frac{2e_1e_2}{\mu t_*v^2}+O(\alpha^3).
	\end{equation*}
	Combining this with \eqref{eq:angle} and \eqref{eq:weakdeflection}, we obtain
	\begin{equation*}
		\frac{\Theta^{\mathrm H}}{\Theta^{\mathrm K}}
		=\frac{\mu v}{p}+O(\alpha),\quad
		\frac{\Theta_a^X}{\Theta^{\mathrm K}}
		=\frac{\mu v}{p}(1-\ve_1^-\cdot\ve_2^-)+O(\alpha).
	\end{equation*}
	Since
	\begin{equation*}
		\frac pv=\left(\frac1{\Ecal_1^-}+\frac1{\Ecal_2^-}\right)^{-1}
		>\left(\frac1{m_1}+\frac1{m_2}\right)^{-1}=\mu,
	\end{equation*}
	we have $|\Theta^{\mathrm H}|<|\Theta^{\mathrm K}|$ for sufficiently small $\alpha>0$.
	The ordering of $|\Theta_a^X|$ and $|\Theta^{\mathrm K}|$, however, depends on the incoming velocities. 
\end{remark}

\appendix

\section{Classical scattering models}\label{sec:keplercomparators}
We construct the two instantaneous scattering maps used in Section~\ref{sec:hierarchy}. In the quantitative weak-interaction estimates, implicit constants depend only on $\mathscr D_v$ in Notation~\ref{not:globaldata}, unless otherwise indicated. The Newtonian Coulomb--Kepler model $\mathrm K$ and the relativistic Hamiltonian model $\mathrm H$ have the same momentum force, but their relations between velocity and momentum differ. We prescribe the same incoming velocities and offsets as in Convention~\ref{conv:globalcentering} and use the same reference time $t_*$. Each model has its own logarithmic coefficients.

\subsection*{Newtonian Coulomb--Kepler dynamics}
The equations of motion are
\begin{equation}\label{eq:keplersys}
	m_a\ddot\xx_a=e_1e_2\frac{\xx_a-\xx_b}{r^3},\quad \{a,b\}=\{1,2\}.
\end{equation}
The Newtonian mass centre moves uniformly. With $\rr,r$ as in \eqref{eq:r} and $\mu=m_1m_2/(m_1+m_2)$, the relative equation and its conserved energy and angular momentum are
\begin{equation}\label{eq:keplerrelative}
	\mu\ddot\rr=e_1e_2\frac{\rr}{r^3},\quad
	\Ecal=\tfrac12\mu|\dot\rr|^2+\frac{e_1e_2}{r},\quad
	\frac{\dd}{\dd t}(\mu\rr\times\dot\rr)=0.
\end{equation}
For nonradial motion choose the polar angle $\phi$ in the orbital plane so that $\dot\phi>0$. The conic equation is
\begin{equation*}
	\frac1r=\frac{|e_1e_2|}{\mu|\rr\times\dot\rr|^2}
	\left(\sqrt{1+\frac{2\mu\Ecal|\rr\times\dot\rr|^2}{e_1^2e_2^2}}\cos(\phi-\phi_0)
	-\frac{e_1e_2}{|e_1e_2|}\right).
\end{equation*}
For $e_1e_2<0$ the allowed negative energies give ellipses, including circles, and zero energy gives parabolas. Positive energies give hyperbolas for either sign of $e_1e_2$ and are the only possibility for $e_1e_2>0$~\cite[\S\S 13--15,18--19]{LandauLifshitzI}.

For $\Ecal>0$ set $v_\infty=\sqrt{2\Ecal/\mu}$ and write the impact parameter as $t_*=|\rr\times\dot\rr|/v_\infty$. We verify its agreement with \eqref{eq:impact} below. By \eqref{eq:keplerrelative},
\begin{equation*}
	\dot r^2=v_\infty^2-\frac{2e_1e_2}{\mu r}-\frac{v_\infty^2t_*^2}{r^2},\quad
	\dot\phi=\frac{v_\infty t_*}{r^2}.
\end{equation*}

\begin{proposition}[Newtonian Coulomb--Kepler scattering]\label{prop:exactkepler}
	For positive relative energy and positive impact parameter, the turning radius and the signed deflection of the relative velocity satisfy
	\begin{equation}\label{eq:rutherford}
		r_{\min}=\frac{e_1e_2+\sqrt{e_1^2e_2^2+\mu^2v_\infty^4t_*^2}}{\mu v_\infty^2},\quad
		\tan(\Theta^{\mathrm K}/2)=\frac{e_1e_2}{\mu t_*v_\infty^2},\quad -\pi<\Theta^{\mathrm K}<\pi.
	\end{equation}
	For prescribed incoming data with distinct velocities and positive impact parameter there is a unique global collision-free Newtonian scattering trajectory. The expansions \eqref{eq:adecay}--\eqref{eq:scat} hold with
	\begin{equation}\label{eq:keplerlogcoefficient}
		\CC_a^{\pm,\mathrm K}=\frac{e_1e_2(\ve_a^{\pm,\mathrm K}-\ve_b^{\pm,\mathrm K})}
		{m_a|\ve_a^{\pm,\mathrm K}-\ve_b^{\pm,\mathrm K}|^3}.
	\end{equation}
	For these data $v_\infty=|\ve_1^--\ve_2^-|=v$ and $\mu|\rr\times\dot\rr|=\mu vt_*$. 
\end{proposition}
\begin{proof}
	The radial equation has exactly one positive turning radius, given by \eqref{eq:rutherford}. Choose $\phi=0$ at the incoming asymptote. For $u=1/r$ the orbit equation becomes
	\begin{equation*}
		u''+u=-\frac{e_1e_2}{\mu v_\infty^2t_*^2},\quad
		u(0)=0,\quad u'(0)=\frac1{t_*},
	\end{equation*}
	where primes denote differentiation with respect to $\phi$. Hence
	\begin{equation*}
		u(\phi)=\frac{\sin\phi}{t_*}-\frac{e_1e_2}{\mu v_\infty^2t_*^2}(1-\cos\phi).
	\end{equation*}
	The next zero is $\pi-\Theta^{\mathrm K}$. Dividing the equation at this zero by $1-\cos\phi$ gives the Rutherford formula with the sign convention of \eqref{eq:comparisonangle}. The time integral diverges at each asymptote and is finite up to the turning point, where \eqref{eq:keplersys} is regular.

	On each end $r(t)\sim |t|$. Thus $\ww_a(t)=O(|t|^{-2})$, the velocities have limits, and $\xx_a(t)=\ve_a^{\pm,\mathrm K}t+O(\log|t|)$. Substitution into \eqref{eq:keplersys} gives
	\begin{equation*}
		\ww_a(t)=\pm\frac{\CC_a^{\pm,\mathrm K}}{t^2}+O\bigl(|t|^{-3}L_*(t)\bigr)
		\quad(t\to\pm\infty).
	\end{equation*}
	Integration as in Proposition~\ref{prop:conditional} gives the velocity and offset expansions. 

	At the incoming end the energy identity gives $v_\infty=|\ve_1^--\ve_2^-|=v$. By \eqref{eq:keplerlogcoefficient} the relative logarithmic coefficient is parallel to $\ve_1^--\ve_2^-$. Consequently the logarithmic term in $\rr$ and the $t^{-1}$ correction in $\dot\rr$ contribute zero to the limit of the cross product. Evaluating the conserved angular momentum at $-\infty$ gives
	\begin{equation*}
		\mu|\rr\times\dot\rr|
		=\mu|(\bvec_1^--\bvec_2^-)\times(\ve_1^--\ve_2^-)|=\mu vt_*
	\end{equation*}
	by \eqref{eq:impact}. This also proves the agreement of the two definitions of $t_*$.
	
	Conversely, to construct a trajectory for the prescribed incoming data and prove uniqueness, it remains to fix the orientation and translations of the orbit given by \eqref{eq:rutherford}. The incoming relative velocity and the angular momentum vector $\mu(\bvec_1^--\bvec_2^-)\times(\ve_1^--\ve_2^-)$ determine its orientation, since $v>0$ and $t_*>0$ by \eqref{eq:impact}. The preceding angular momentum identity fixes the transverse part of the relative incoming offset, because the logarithmic coefficient in \eqref{eq:keplerlogcoefficient} is parallel to $\ve_1^--\ve_2^-$. By \eqref{eq:scat}, replacing $t$ by $t+u$ changes its parallel part by $u(\ve_1^--\ve_2^-)$, so a unique time translation matches the full relative offset. The mass centre $(m_1\xx_1+m_2\xx_2)/(m_1+m_2)$ moves uniformly by \eqref{eq:keplersys}, and $m_1\CC_1^{-,\mathrm K}+m_2\CC_2^{-,\mathrm K}=0$ by \eqref{eq:keplerlogcoefficient}. Its velocity and offset are therefore exactly the mass-weighted means of the prescribed incoming velocities and offsets in \eqref{eq:asymdata}. This fixes the common spatial translation. The radial and angular equations determine the oriented relative orbit uniquely, and the translations and mass-centre motion then determine the individual trajectories uniquely. 
\end{proof}
The Newtonian mass-centre velocity may be nonzero in the frame of \eqref{eq:zeromomentum}.
\subsection*{Instantaneous relativistic two-body Hamiltonian}
Model $\mathrm H$ retains the relativistic kinetic energies and the instantaneous Coulomb potential. It omits retardation and the magnetic interaction. In the frame \eqref{eq:zeromomentum}, conservation of total momentum gives $\pp_1=-\pp_2=\pp$, and the energy is
\begin{equation}\label{eq:hamiltonrel}
	\mathcal H=\sqrt{m_1^2+|\pp|^2}+\sqrt{m_2^2+|\pp|^2}+\frac{e_1e_2}{r}=\Ecal.
\end{equation}
Hamilton's equations and \eqref{eq:ep} yield
\begin{align}\label{eq:hamiltondynamics}
	\dot\xx_a&=\ve_a=\frac{\pp_a}{\sqrt{m_a^2+|\pp_a|^2}},\quad
	\dot\pp_a=e_1e_2\frac{\xx_a-\xx_b}{r^3},\nonumber\\
	\ww_a&=\frac{e_1e_2}{m_a\gamma_a}\frac{\xx_a-\xx_b-(\ve_a\cdot(\xx_a-\xx_b))\ve_a}{r^3},\\
	\dot\rr&=\left(\frac1{\sqrt{m_1^2+|\pp|^2}}+\frac1{\sqrt{m_2^2+|\pp|^2}}\right)\pp.\nonumber
\end{align}
Since $\dot\rr$ is parallel to $\pp$ and $\dot\pp$ is parallel to $\rr$, the vector $\rr\times\pp$ is constant. Recall $p:=|\pp_1^-|=|\pp_2^-|$ from
\ref{not:p}. $\rr\times\pp$ has magnitude $M=t_*p$ for the prescribed incoming data, as in \eqref{eq:scatteringparameters}. For $M>0$ the motion is planar. Once the relative orbit is known, the individual velocities follow from
\begin{equation*}
	\dot\xx_1=\frac{\sqrt{m_2^2+|\pp|^2}}{\Ecal-e_1e_2/r}\dot\rr,\quad
	\dot\xx_2=-\frac{\sqrt{m_1^2+|\pp|^2}}{\Ecal-e_1e_2/r}\dot\rr.
\end{equation*}
\begin{definition}
	We define the two auxiliary functions
	\begin{equation*}
		P(E):=\frac{E^2}{4}-\frac{m_1^2+m_2^2}{2}+\frac{(m_1^2-m_2^2)^2}{4E^2},
	\end{equation*}
	and
	\begin{equation}\label{eq:kr}
		k(r):=\frac1{\sqrt{m_1^2+P(\Ecal-e_1e_2/r)}}+\frac1{\sqrt{m_2^2+P(\Ecal-e_1e_2/r)}}.
	\end{equation}
	
\end{definition}
\begin{notation}
	We denote the radial momentum by
	\begin{equation*}
		p_r:=\frac{\rr\cdot\pp}{r}.
	\end{equation*}
\end{notation}

\begin{proposition}[Radial quadratures and deflection]\label{prop:hamiltonquadrature}
	Let $\Ecal>m_1+m_2$ and $M>0$.
	On the physical branch $\Ecal-e_1e_2/r\ge m_1+m_2$ the momentum satisfies
	\begin{equation}\label{eq:hamiltonradial}
	\begin{gathered}
			|\pp(t)|^2=P(\Ecal-e_1e_2/r(t)),\quad p^2=P(\Ecal),\\
			p_r^2=P(\Ecal-e_1e_2/r)-M^2/r^2.
		\end{gathered}
	\end{equation}
	If $e_1e_2>-2M$, there is a unique simple turning radius $r_{\min}>0$ and $p_r^2>0$ for $r>r_{\min}$. 
	With $t_{\min},\phi_{\min}$ the time and azimuth at closest approach, the incoming and outgoing branches satisfy
	\begin{align}\label{eq:hamiltonquadratures}
		t-t_{\min}&=\pm\int_{r_{\min}}^r\frac{\dd\rho}{k(\rho)\sqrt{P(\Ecal-e_1e_2/\rho)-M^2/\rho^2}},\\
		\phi-\phi_{\min}&=\pm\int_{r_{\min}}^r\frac{M\,\dd\rho}{\rho^2\sqrt{P(\Ecal-e_1e_2/\rho)-M^2/\rho^2}}.\nonumber
	\end{align}
	The common signed particle deflection, oriented as in \eqref{eq:comparisonangle}, is
	\begin{align}\label{eq:angle}
		\Theta^{\mathrm H}
		&=\pi-2\int_{r_{\min}}^\infty\frac{M\,\dd r}{r^2\sqrt{P(\Ecal-e_1e_2/r)-M^2/r^2}}\nonumber\\
		&=\frac{2e_1e_2}{Mv}-\frac{\pi e_1^2e_2^2}{8M^2}
		\left(1+\frac{3(m_1^2-m_2^2)^2}{\Ecal^4}\right)+O_{m_1,m_2,p}\bigl((|e_1e_2|/M)^3\bigr),
	\end{align}
	where $v=p(1/\sqrt{m_1^2+p^2}+1/\sqrt{m_2^2+p^2})$ and the expansion is for $|e_1e_2|/M\to0$ at fixed masses and $p$.
\end{proposition}
\begin{proof}
	Solving \eqref{eq:hamiltonrel} for $|\pp(t)|^2$ gives $P(\Ecal-e_1e_2/r(t))$. At infinity the potential vanishes, so the limiting momentum magnitude $p$ in Notation~\ref{not:p} satisfies $p^2=P(\Ecal)$. Subtracting the square of the tangential momentum $M/r$ yields the remaining identity in \eqref{eq:hamiltonradial}. At a turning point $u=1/r$ satisfies
	\begin{equation*}
		\sqrt{m_1^2+M^2u^2}+\sqrt{m_2^2+M^2u^2}+e_1e_2 u=\Ecal.
	\end{equation*}
	The left-hand side is strictly convex, starts below $\Ecal$ and tends to infinity since $2M+e_1e_2>0$. It crosses $\Ecal$ once for $u>0$, with positive derivative. For smaller $u$ the available kinetic energy exceeds the energy at zero radial momentum. This proves the assertion about the physical branch. Since $\dot r=k(r)p_r$ and $\dot\phi=k(r)M/r^2$ by \eqref{eq:hamiltondynamics}, integration gives \eqref{eq:hamiltonquadratures}. Subtracting the total azimuthal change from $\pi$ gives the first line of \eqref{eq:angle}.

	For the weak-interaction estimates set $y=M/(pr)$. On $0\le y\le2$ the function $P(\Ecal-e_1e_2 py/M)/p^2-y^2$ differs from $1-y^2$ by $O_{m_1,m_2,p}(|e_1e_2|/M)$ in $C^1$. Its zero is $1+O_{m_1,m_2,p}(|e_1e_2|/M)$ and the derivative is bounded away from zero near that zero. Factoring out the distance to the zero there and using positivity on the rest of the exterior branch gives
	\begin{equation}\label{eq:hamiltonradialbound}
		r_{\min}=\frac{M}{p}\bigl(1+O_{m_1,m_2,p}(|e_1e_2|/M)\bigr),\quad
		p_r^2\sim_{m_1,m_2,p}p^2(1-r_{\min}^2/r^2),\quad r\ge r_{\min}.
	\end{equation}

	To expand the angle without differentiating an integral with a moving singular endpoint, set $\phi=0$ at the incoming asymptote and regard $y$ as a function of $\phi$. By \eqref{eq:hamiltonradial} and \eqref{eq:hamiltonquadratures},
	\begin{equation*}
		(y')^2=\frac{P(\Ecal-e_1e_2 py/M)}{p^2}-y^2,\quad y(0)=0,\quad y'(0)=1.
	\end{equation*}
	Differentiating and using continuity through the turning point gives $y''+y=-e_1e_2 P'(\Ecal-e_1e_2 py/M)/(2Mp)$. At $e_1e_2=0$ the solution is $\sin\phi$. Continuous dependence gives a uniform bound on a fixed interval containing $[0,\pi]$ in its interior for small $|e_1e_2|/M$. Since $P'(\Ecal)=2p/v$ and $P''(\Ecal)=\tfrac12+3(m_1^2-m_2^2)^2/(2\Ecal^4)$, Taylor's formula yields
	\begin{equation*}
		y''+\omega^2y=-\frac{e_1e_2}{Mv}+O_{m_1,m_2,p}\bigl((|e_1e_2|/M)^3\bigr),\quad
		\omega^2=1-\frac{e_1^2e_2^2P''(\Ecal)}{2M^2}.
	\end{equation*}
	Integrating the remainder against $\sin(\omega(\phi-s))/\omega$ gives the same order of error in $C^1$ on this interval. The solution with the remainder omitted is
	\begin{equation*}
		\frac{\sin(\omega\phi)}{\omega}-\frac{e_1e_2}{Mv\omega^2}(1-\cos(\omega\phi)).
	\end{equation*}
	Its next zero is $(2/\omega)(\pi/2-\arctan(e_1e_2/(Mv\omega)))$. The derivative there tends to $-1$, so the error in the zero is also $O_{m_1,m_2,p}((|e_1e_2|/M)^3)$. Subtracting the zero from $\pi$ and expanding gives \eqref{eq:angle}.
\end{proof}

\begin{theorem}[Global conservative modified scattering]\label{thm:hamiltonscattering}
	Let the incoming data satisfy Convention~\ref{conv:globalcentering}, with $\alpha$ as in \eqref{eq:smallparams}. There exist $\alpha_0>0$ and $\beta<1$, depending only on $\mathscr D_v$ in Notation~\ref{not:globaldata}, such that for $0<\alpha\le \alpha_0$, the model $\mathrm H$ has a unique global real-analytic collision-free trajectory with the prescribed incoming asymptotic data. Its total momentum is zero, its energy is $\Ecal=\Ecal_{\rm part}^-=\Ecal_1^-+\Ecal_2^-$ and its angular momentum has magnitude $M=t_*|\pp_1^-|$. For every $t\in\R$ and $a=1,2$,
	\begin{align}\label{eq:hamiltonglobaldecay}
		r(t)&\ge\tfrac12\sqrt{t_*^2+v^2t^2},\quad |\ve_a(t)|\le\beta,\quad |\ve_a(t)-\ve_a^-|\lesssim_{\mathscr D_v}\alpha,\\
		|\ww_a(t)|&\lesssim_{\mathscr D_v}\alpha t_*(t_*+|t|)^{-2},\quad |\jerk_a(t)|\lesssim_{\mathscr D_v}\alpha t_*(t_*+|t|)^{-3}.\nonumber
	\end{align}
	The limiting velocities are distinct and the expansions \eqref{eq:adecay}--\eqref{eq:scat} hold with the model-dependent coefficients
	\begin{equation}\label{eq:hamiltonlogcoefficient}
		\CC_a^{\pm,\mathrm H}=\frac{e_1e_2}{m_a\gamma_a^\pm}\frac{\ve_a^\pm-\ve_b^\pm-(\ve_a^\pm\cdot(\ve_a^\pm-\ve_b^\pm))\ve_a^\pm}{|\ve_a^\pm-\ve_b^\pm|^3},
	\end{equation}
	where the limiting velocities and Lorentz factors in this formula are those of $\mathrm H$. More precisely, for $\pm t\ge t_*$,
	\begin{align}\label{eq:hamiltontails}
		\left|\ww_a(t)\mp\frac{\CC_a^{\pm,\mathrm H}}{t^2}\right|&\lesssim_{\mathscr D_v}\alpha t_*^2|t|^{-3}L_*(t),\\
		\left|\ve_a(t)-\ve_a^\pm\pm\frac{\CC_a^{\pm,\mathrm H}}{t}\right|&\lesssim_{\mathscr D_v}\alpha t_*^2|t|^{-2}L_*(t),\nonumber\\
		\left|\xx_a(t)-\ve_a^\pm t\pm\CC_a^{\pm,\mathrm H}\log(|t|/t_*)-\bvec_a^\pm\right|&\lesssim_{\mathscr D_v}\alpha t_*^2|t|^{-1}L_*(t).\nonumber
	\end{align}
	In addition,
	\begin{equation}\label{eq:hamiltonoffsetbound}
		|\ve_a^+-\ve_a^-|+t_*^{-1}|\bvec_a^+-\bvec_a^-|\lesssim_{\mathscr D_v}\alpha.
	\end{equation}
\end{theorem}
\begin{proof}
	Set $\Ecal=\Ecal_{\rm part}^-$, $p=|\pp_1^-|$ and $M=t_*p$. By \eqref{eq:smallparams}, $|e_1e_2|/M=m_*\alpha/p$. For sufficiently small $\alpha$, Proposition~\ref{prop:hamiltonquadrature} therefore gives two exterior branches with $r_{\min}=t_*(1+O_{\mathscr D_v}(\alpha))$. First put $t_{\min}=0$ and $\xx_1(0)=-\xx_2(0)=\rr(0)/2$. The square-root singularity of the time integral at $r_{\min}$ is integrable. The Hamiltonian equations are analytic there and the simple turning point joins the two branches uniquely. At infinity the time integral diverges. We choose the angular momentum vector to be $(\bvec_1^--\bvec_2^-)\times\pp_1^-$ and rotate the orbit in its plane to match the incoming momentum direction.

	By \eqref{eq:kr} and \eqref{eq:hamiltonradialbound},
	\begin{equation*}
		k(r(t))\sim_{\mathscr D_v} 1,\quad |t|\sim_{\mathscr D_v}\int_{r_{\min}}^{r(t)}\frac{\dd\rho}{\sqrt{1-r_{\min}^2/\rho^2}}
		=\sqrt{r(t)^2-r_{\min}^2},\quad r(t)\sim_{\mathscr D_v}t_*+|t|.
	\end{equation*}
	The energy relation bounds the momenta and hence the speeds by some $\beta<1$. Equation \eqref{eq:hamiltondynamics} and its derivative give the acceleration and jerk bounds in \eqref{eq:hamiltonglobaldecay}. Integrating $|\dot\pp_a|=|e_1e_2|/r^2$ gives limiting momenta of magnitude $p$ and $\sup_t|\pp_a(t)-\pp_a^-|\lesssim_{\mathscr D_v}\alpha$. At the turning point $\rr(0)$ is perpendicular to $\pp(0)$ with the prescribed angular orientation. Since $\pp(0)=\pp_1^-+O_{\mathscr D_v}(\alpha)$ and $|\rr(0)|=r_{\min}$, Convention~\ref{conv:globalcentering} gives $|\xx_a(0)-\bvec_a^-|\lesssim_{\mathscr D_v}\alpha t_*$ in these preliminary coordinates.

 Integrating the acceleration from each infinite end gives
	\begin{equation*}
		|\ve_a(t)-\ve_a^\pm|\lesssim_{\mathscr D_v}\frac{\alpha t_*}{t_*+|t|},\quad
		|\xx_a(t)-\ve_a^\pm t|\lesssim_{\mathscr D_v}t_*L_*(t),\quad \pm t\ge0.
	\end{equation*}
	For $\pm t\ge t_*$ the lengths of $\rr(t)$ and $(\ve_1^\pm-\ve_2^\pm)t$ are comparable to $|t|$. Subtracting the numerators and inverse cubes separately gives
	\begin{equation*}
		\left|\frac{\rr(t)}{r(t)^3}
		-\frac{(\ve_1^\pm-\ve_2^\pm)t}{|(\ve_1^\pm-\ve_2^\pm)t|^3}\right|
		\lesssim_{\mathscr D_v}\frac{t_*L_*(t)}{|t|^3}.
	\end{equation*}
	Substitute these estimates into \eqref{eq:hamiltondynamics}. The leading term is $\pm\CC_a^{\pm,\mathrm H}/t^2$ by \eqref{eq:hamiltonlogcoefficient}, and the error is bounded by the first line of \eqref{eq:hamiltontails}. Integrating twice from the corresponding end gives the two remaining bounds and determines the offsets uniquely. At $t=\pm t_*$ the logarithm vanishes. Using the velocity bound between $0$ and $\pm t_*$ therefore shows that both offsets in the preliminary coordinates are within $O_{\mathscr D_v}(\alpha t_*)$ of $\xx_a(0)$.

 The incoming velocities are antiparallel. Thus \eqref{eq:hamiltonlogcoefficient} makes the incoming logarithmic correction parallel to $\pp_1^-$. By \eqref{eq:ep} and \eqref{eq:hamiltontails} the leading $t^{-1}$ correction in $\pp$ is parallel to $\pp_1^-$ as well. In the limit of $\rr\times\pp$ these two terms drop out. The cross product of the constructed relative offset with $\pp_1^-$ therefore equals $(\bvec_1^--\bvec_2^-)\times\pp_1^-$. Only the component parallel to $\ve_1^--\ve_2^-$ remains to be matched.

	Replacing $t$ by $t+s$ adds $s(\ve_1^--\ve_2^-)$ to the relative incoming offset. A unique such shift and then a unique common spatial translation give the prescribed offsets. The preceding bounds show that both translations are $O_{\mathscr D_v}(\alpha t_*)$. The tail estimates persist under these shifts, using $|\log(|t+s|/|t|)|\lesssim |s|/|t|$ for $|t|\ge t_*$ and small $\alpha$. The bounds at $t=\pm t_*$ now imply \eqref{eq:hamiltonoffsetbound}. Integrating the uniform velocity estimate from zero gives
	\begin{equation*}
		|\xx_a(t)-\ve_a^-t-\bvec_a^-|\lesssim_{\mathscr D_v}\alpha(t_*+|t|).
	\end{equation*}
	By \eqref{eq:comparisonfreegeometry} the free separation is $\sqrt{t_*^2+v^2t^2}$. Decreasing $\alpha_0$ gives the lower bound in \eqref{eq:hamiltonglobaldecay}. Any trajectory with the prescribed incoming data has the same energy, angular momentum vector, incoming direction and translations. The radial quadratures and ordinary differential equation uniqueness therefore give uniqueness of the trajectory.
\end{proof}

\begin{corollary}[Conservative acceleration remainders]\label{cor:conservativenorm}
	Under the hypotheses of Theorem~\ref{thm:hamiltonscattering}, use the parametrization \eqref{eq:timeparam} with the common incoming relativistic data and define
	\begin{equation}\label{eq:conservativereference}
		\ww_a^{\mathrm H,0}(\zeta)=\frac{\CC_a^{-,\mathrm H}\sinh\zeta}{T_a^2\cosh^3\zeta},\quad \eta_a^{\mathrm H}(\zeta)=\ww_a^{\mathrm H}(t_a(\zeta))-\ww_a^{\mathrm H,0}(\zeta).
	\end{equation}
	Then the acceleration remainders satisfy $\norm{\underline\eta^{\mathrm H}}\lesssim_{\mathscr D_v}\alpha$ in the norm \eqref{eq:weight}, on a domain of the form \eqref{eq:strip} with strip parameters decreased, if necessary, in terms of $\mathscr D_v$. In particular the same weight applies to the conservative and retarded models, with different reference accelerations. Moreover, for $t/t_*$ sufficiently negative,
	\begin{equation*}
		|\jerk_a^{\mathrm H}(t)-2\CC_a^{-,\mathrm H}/t^3|\lesssim_{\mathscr D_v}\alpha t_*^2|t|^{-4}L_*(t).
	\end{equation*}
\end{corollary}
\begin{proof}
	By \eqref{eq:timeparam} the reference acceleration in \eqref{eq:conservativereference} equals $\CC_a^{-,\mathrm H}t/(T_a^2+t^2)^{3/2}$ at $t=t_a(\zeta)$, with $T_a\sim_{\mathscr D_v}t_*$. Subtracting it in \eqref{eq:hamiltonglobaldecay} and \eqref{eq:hamiltontails} gives the two real-axis weights in \eqref{eq:weight}.

	For the complex extension fix $t\in\R$ and measure both time increments and position increments in units of $t_*+|t|$. By \eqref{eq:hamiltonglobaldecay} the rescaled separation is bounded away from zero. For $\mathrm H$ the velocities lie in a fixed ball of radius $\beta<1$. With the bilinear products of Convention~\ref{conv:D} and the square roots positive on real data, the rescaled equations \eqref{eq:keplersys} and \eqref{eq:hamiltondynamics} are holomorphic with uniformly bounded first derivatives in a fixed neighbourhood of the rescaled data. The local holomorphic existence theorem gives a disk $|z-t|<\delta(t_*+|t|)$ with $\delta>0$ depending only on $\mathscr D_v$. These extensions agree on overlaps by uniqueness on the real interval of overlap and the identity theorem.

	On disks of half the radius the force bound and integration give
	\begin{equation*}
		|\ww_a^{\mathrm H}(z)|\lesssim_{\mathscr D_v}\frac{\alpha t_*}{(t_*+|t|)^2},\quad
		|\ve_a^{\mathrm H}(z)-\ve_a^{\mathrm H}(t)|\lesssim_{\mathscr D_v}\frac{\alpha t_*}{t_*+|t|}.
	\end{equation*}
	For $t\le-2t_*$ this also gives $|\xx_a^{\mathrm H}(z)-\ve_a^-z|\lesssim_{\mathscr D_v}t_*L_*(t)$ by integration from $t$ to $z$. As in the real tail estimate, substitution into the force yields, after decreasing $\delta$ if necessary,
	\begin{equation*}
		\left|\ww_a^{\mathrm H}(z)+\frac{\CC_a^{-,\mathrm H}}{z^2}\right|
		\lesssim_{\mathscr D_v}\alpha t_*^2|t|^{-3}L_*(t).
	\end{equation*}
	Cauchy's derivative estimate at $t$ gives the claimed jerk bound. Choose the width in \eqref{eq:strip} so that $|t_a(\zeta)-t_a(\Re\zeta)|<\delta(t_*+|t_a(\Re\zeta)|)/2$. Since $t_a(\Re\zeta)=T_a\sinh(\Re\zeta)$, the incoming bound after subtraction of the reference acceleration gives the weight $(1+|\Re\zeta|)e^{3\Re\zeta}$ at the incoming end. The global acceleration bound gives $e^{-2\Re\zeta}$ at the outgoing end. Together they give the desired estimate in \eqref{eq:weight}.
\end{proof}

\begin{definition}[Conservative modified scattering maps]\label{def:conservativescattering}
	We define, on the incoming data of Theorem~\ref{thm:hamiltonscattering},
	\begin{equation*}
		\mathcal S^{\mathrm H}(\underline\ve^-,\underline\bvec^-):=(\underline\ve^{+,\mathrm H},\underline\bvec^{+,\mathrm H}),
	\end{equation*}
	where the incoming and outgoing offsets are normalized with the same $t_*$ as in \eqref{eq:globalscattering}, using \eqref{eq:hamiltonlogcoefficient}.
\end{definition}

\section{Second-order weak deflection for two finite masses}\label{sec:seconddeflection}
We compute the next term in \eqref{eq:weakdeflection} for the scattering solutions of Theorem~\ref{thm:global} by evaluating the transverse impulse directly and estimating the remainder in the force before integrating over time. The comparison with the perturbative literature is given in the final remark of this appendix.

Throughout this appendix we fix the masses, nonzero charges and incoming data of Convention~\ref{conv:globalcentering}. We replace $e_a$ by $\lambda e_a$, $\lambda>0$, with $e_1,e_2$ denoting the unscaled charges. Implicit constants may depend on the fixed unscaled data, including $t_*$. All estimates for functions of $t$ are uniform on the indicated time intervals.

\begin{lemma}[Comparison under common charge scaling]\label{lem:anglemodelcompar}
	For sufficiently small $\lambda>0$, the signed angles in \eqref{eq:comparisonangle} satisfy
	\begin{align}\label{eq:anglemodelcomparison}
		\max_a|\Theta_a^{\mathrm F}-\Theta_a^{\mathrm V}|&\lesssim\lambda^8,\nonumber\\
		\max_a|\Theta_a^{\mathrm V}-\Theta_a^{\mathrm S}|+\max_a|\Theta_a^{\mathrm F}-\Theta_a^{\mathrm S}|&\lesssim\lambda^6.
	\end{align}
\end{lemma}
\begin{proof}
	By \eqref{eq:smallparams}, the scaled charge product is $\lambda^2e_1e_2$ and $\alpha,\tau=O(\lambda^2)$. Combining the angle formula \eqref{eq:comparisonangle} with \eqref{eq:velocitycomparison} of Proposition~\ref{prop:velocitycomparison} gives \eqref{eq:anglemodelcomparison}.
\end{proof}

\begin{proposition}[Second-order weak deflection]\label{prop:seconddeflection}
	For the fixed data above there exists $\lambda_0>0$ such that for $0<\lambda\le\lambda_0$ the solutions of Theorem~\ref{thm:global} satisfy, for $a=1,2$ and $X\in\{\mathrm F,\mathrm V,\mathrm S\}$,
	\begin{equation}\label{eq:seconddeflection}
		\left|\Theta_a^X-\frac{2\lambda^2e_1e_2}{Mv_{\rm rel}^-}+\frac{\pi\lambda^4e_1^2e_2^2(m_1+m_2)}{2M^2\Ecal_{\rm part}^-}\right|\lesssim \lambda^6.
	\end{equation}
	Here $M=t_*p$, $v_{\rm rel}^-$ and $\Ecal_{\rm part}^-=\Ecal_1^-+\Ecal_2^-$ are the incoming quantities in \eqref{eq:scatteringparameters}, \eqref{eq:asymenergymomentum} and \eqref{eq:Epm}.
\end{proposition}
\begin{proof}
	By Lemma~\ref{lem:anglemodelcompar}, it suffices to prove \eqref{eq:seconddeflection} for $\mathrm S$. We denote the scaled Synge trajectory by $\xx_{a,\lambda}$. Recall the incoming free lines $\xx_a^-$ in \eqref{eq:comparisonfreegeometry}, their fields in \eqref{eq:EHb}, and the free-line acceleration $\ww_a^-$ in \eqref{eq:firstvariationacc}, with the unscaled charges. The numerator of $\ww_a^-(t)$ is affine in $t$ and its denominator is a constant multiple of $(t_*^2+(\gamma_b^-)^2v^2t^2)^{3/2}$. Differentiating gives
	\begin{equation}\label{eq:firstvariationdecay}
		|\partial_t^l\ww_a^-(t)|\lesssim (t_*+|t|)^{-2-l}\quad(0\le l\le2).
	\end{equation}
	Moreover, as $t\to-\infty$, using $(\gamma_{12}^-)^2-1=(\gamma_a^-\gamma_b^-v)^2$ by \eqref{eq:relgamma} and \eqref{eq:zeromomentum}, we obtain
	\begin{align*}
		\EE_b^-(t)&=-\frac{e_b(\ve_a^--\ve_b^-)}{(\gamma_b^-)^2v^3t^2}+O(|t|^{-3})=\EE_{b,-}^v+O(|t|^{-3}),\\
		\HH_b^-(t)&=\ve_b^-\times\EE_b^-(t)=\HH_{b,-}^v+O(|t|^{-3}),
	\end{align*}
	where we used \eqref{eq:leadingelectric}. Hence by \eqref{eq:firstvariationacc} and \eqref{eq:freelorentz},
	\begin{equation}\label{eq:firstvariationw}
		\ww_a^-(t)=-\CC_a^-t^{-2}+O(|t|^{-3})\quad(t\to-\infty).
	\end{equation}
	
	We next estimate the acceleration error $\ww_{a,\lambda}-\lambda^2\ww_a^-$. For $t\ge0$, since $\alpha=O(\lambda^2)$, \eqref{eq:SHforceerror} gives
	\begin{equation*}
		|\dot\pp_{a,\lambda}(t)-\lambda^2\ff_a^{-,\mathrm S}(t)|\lesssim\lambda^4(t_*+|t|)^{-2}.
	\end{equation*}
	Moreover, by \eqref{eq:SHfreelines} and \eqref{eq:gamma},
	\begin{equation*}
		|\ve_{a,\lambda}(t)-\ve_a^-|+|\gamma_{a,\lambda}^{-1}(t)-(\gamma_a^-)^{-1}|\lesssim\lambda^2.
	\end{equation*}
	By \eqref{eq:ep}, \eqref{eq:L} and \eqref{eq:firstvariationacc}, we have
	\begin{align*}
		\ww_{a,\lambda}=\frac{1}{m_a\gamma_{a,\lambda}}\left(\dot\pp_{a,\lambda}-(\ve_{a,\lambda}\cdot\dot\pp_{a,\lambda})\ve_{a,\lambda}\right),\quad
		\ww_a^-=\frac{1}{m_a\gamma_a^-}\left(\ff_a^{-,\mathrm S}-(\ve_a^-\cdot\ff_a^{-,\mathrm S})\ve_a^-\right).
	\end{align*}
	Subtracting and using $|\ff_a^{-,\mathrm S}(t)|\lesssim(t_*+|t|)^{-2}$ from \eqref{eq:SHfreeforces}, we obtain
	\begin{align*}
		|\ww_{a,\lambda}(t)-\lambda^2\ww_a^-(t)|
		\lesssim\lambda^4(t_*+|t|)^{-2}\quad t\geq 0.
	\end{align*}
	
	For $t\le0$, by \eqref{eq:tailtrial} and the parametrization \eqref{eq:timeparam},
	\begin{equation*}
		|\xx_{a,\lambda}(t)-\xx_a^-(t)|\lesssim\lambda^2 L_*(t),\quad
		|\ve_{a,\lambda}(t)-\ve_a^-|\lesssim\lambda^2 (t_*+|t|)^{-1}.
	\end{equation*}
	For the retarded time $t'_{ab,\lambda}(t)\le t\le0$, \eqref{eq:globaldelay} gives $t-t'_{ab,\lambda}\lesssim t_*+|t|$. Since $t_*+|u|\ge t_*+|t|$ on $[t'_{ab,\lambda},t]$, the integral in \eqref{eq:Dab} is at most $C\lambda^2(t-t'_{ab,\lambda})^2(t_*+|t|)^{-2}\lesssim\lambda^2$ by \eqref{eq:globaldecay}. By \eqref{eq:Dab}, \eqref{eq:tailtrial} and, for $t\le0$ we have $|\xx_{ab,\lambda}(t)-\xx_{ab}^-(t)|\lesssim\lambda^2L_*(t)$.
	Moreover, by \eqref{eq:tailtrial}, \eqref{eq:timeparam} and \eqref{eq:globaldelay},
	\begin{equation*}
		|\ve_{a,\lambda}(t)-\ve_a^-|+|\ve_{b,\lambda}(t'_{ab,\lambda})-\ve_b^-|\lesssim\lambda^2(t_*+|t|)^{-1}.
	\end{equation*}
	Since $|\xx_{ab}^-(t)|\sim t_*+|t|$ by \eqref{eq:comparisonfreegeometry}, by Lemma~\ref{lem:DabEH} and \eqref{eq:globaldecay}, the preceding displacement estimate gives
	\begin{align*}
		&|\EE_{b,\lambda}^v(t)-\lambda\EE_b^-(t)|+|\HH_{b,\lambda}^v(t)-\lambda\HH_b^-(t)|\\
		&\lesssim\lambda\left(\frac{|\xx_{ab,\lambda}(t)-\xx_{ab}^-(t)|}{(t_*+|t|)^3}+\frac{|\ve_{b,\lambda}(t'_{ab,\lambda})-\ve_b^-|}{(t_*+|t|)^2}\right)
		\lesssim\lambda^3(t_*+|t|)^{-3}L_*(t).
	\end{align*}
	Using also \eqref{eq:gamma}, \eqref{eq:L}, \eqref{eq:EHb} and \eqref{eq:firstvariationacc}, we then obtain
	\begin{align*}
		&\left|\frac{\lambda e_a}{m_a\gamma_{a,\lambda}}\Lcal(\ve_{a,\lambda};\EE_{b,\lambda}^v,\HH_{b,\lambda}^v)-\lambda^2\ww_a^-\right|\\
		&\lesssim\lambda\left(|\EE_{b,\lambda}^v-\lambda\EE_b^-|+|\HH_{b,\lambda}^v-\lambda\HH_b^-|\right)+\lambda^2|\ve_{a,\lambda}-\ve_a^-|(t_*+|t|)^{-2}
		\lesssim\lambda^4(t_*+|t|)^{-3}L_*(t).
	\end{align*}
	Finally, by \eqref{eq:globalfieldr}, \eqref{eq:L} and $\alpha=O(\lambda^2)$ from \eqref{eq:smallparams},
	\begin{align*}
		\left|\frac{\lambda e_a}{m_a\gamma_{a,\lambda}}\Lcal(\ve_{a,\lambda};\EE_{b,\lambda}^r,\HH_{b,\lambda}^r)\right|\lesssim\lambda^4(t_*+|t|)^{-3}.
	\end{align*}
	Combining these estimates in \eqref{eq:models} for $X=\mathrm S$ yields
	\begin{equation*}
		|\ww_{a,\lambda}(t)-\lambda^2\ww_a^-(t)|\lesssim\lambda^4(t_*+|t|)^{-3}L_*(t),\quad t\le0.
	\end{equation*} 
	In conclusion,
	\begin{equation}\label{eq:firstvariationerror}
		|\ww_{a,\lambda}(t)-\lambda^2\ww_a^-(t)|\lesssim\lambda^4
		\begin{cases}(t_*+|t|)^{-3}L_*(t),&t\le0,\\(t_*+|t|)^{-2},&t\ge0.\end{cases}
	\end{equation}
	
	We define the first order position correction $\xx_a^{(1)}$ by (recall \eqref{eq:reference})
	\begin{equation}\label{eq:firstvariationtrajectory}
		\xx_a^{(1)}(t):=\xx_a^0(t)-\xx_a^-(t)+\int_{-\infty}^t(t-u)\bigl(\ww_a^-(u)-\ww_a^0(u)\bigr)\,\dd u.
	\end{equation}
	The common term $-\CC_a^-/u^2$ cancels in the integrand by \eqref{eq:firstvariationw} and \eqref{eq:reference}. Thus the integral converges, $\ddot\xx_a^{(1)}=\ww_a^-$ and
	\begin{equation}\label{eq:firstvariationprime}
		\dot\xx_a^{(1)}(t)\longrightarrow0,\quad
		\xx_a^{(1)}(t)-\CC_a^-\log(|t|/t_*)\longrightarrow0\quad(t\to-\infty).
	\end{equation}
	Integrating \eqref{eq:firstvariationdecay} gives
	\begin{equation}\label{eq:xx1}
		|\dot\xx_a^{(1)}(t)|\lesssim1,\quad  |\xx_a^{(1)}(t)|\lesssim t_*+|t|.
	\end{equation} 
	By \eqref{eq:scat} and the definitions, the trajectories $\xx_{a,\lambda}$ and $\xx_a^-+\lambda^2\xx_a^{(1)}$ have the same incoming velocity $\ve_a^-$, logarithmic coefficient $\lambda^2\CC_a^-$ and offset $\bvec_a^-$. Integrating the acceleration error \eqref{eq:firstvariationerror} against $(t-u)\,\dd u$ and $\dd u$ from $-\infty$ to $t$ gives, uniformly for $t\in\R$,
	\begin{align}\label{eq:firstvariationuniform}
		|\xx_{a,\lambda}-\xx_a^--\lambda^2\xx_a^{(1)}|\lesssim\lambda^4(t_*+|t|),\quad
		|\ve_{a,\lambda}-\ve_a^--\lambda^2\dot\xx_a^{(1)}|\lesssim\lambda^4
	\end{align}
	
	We use the Lorentz force $\ff_a^{\rm ext}$ of \eqref{eq:Lacc} with the unscaled charges $e_1,e_2$. Thus $\dot\pp_{a,\lambda}(t)=\lambda^2\ff_a^{\rm ext}[\underline{\xx}_\lambda](t)$ by \eqref{eq:lw}, where $\underline{\xx}_{\lambda}:=(\xx_{1,\lambda},\xx_{2,\lambda})$. We compute the first variation of $\ff_a^{\rm ext}$ in the direction $\underline{\xx}^{(1)}:=(\xx_1^{(1)},\xx_2^{(1)})$ of \eqref{eq:firstvariationtrajectory}.
	
	Let $t'_{ab,-}$, $R_{ab,-}$ and $\nn_{ab,-}$ be the retarded time, distance and direction in \eqref{eq:null}, \eqref{eq:nullquant} for the incoming lines $\underline{\xx}^-$ in \eqref{eq:comparisonfreegeometry}. We use the subscript $\lambda$ for the corresponding quantities on $\underline{\xx}_\lambda$. By \eqref{eq:retbounds}, \eqref{eq:comparisonfreegeometry} and \eqref{eq:globaldelay},
	\begin{equation*}
	R_{ab,-}\sim R_{ab,\lambda}\sim t_*+|t|,\quad
	t_*+|t'_{ab,-}|\sim t_*+|t'_{ab,\lambda}|\sim t_*+|t|.
	\end{equation*}
	For $t'_{ab,-}$ the second comparison follows by integrating \eqref{eq:retderivativebounds} from $0$ to $t$ and using $|t'_{ab,-}(0)|\lesssim t_*$. By \eqref{eq:null}, \eqref{eq:ft} and \eqref{eq:SHfreelines}, we obtain
	\begin{align}\label{eq:tprimeerror}
		(1-\beta)|t'_{ab,\lambda}-t'_{ab,-}|
		&\le|f_t(t'_{ab,-})-f_t(t'_{ab,\lambda})|=\left||\xx_a^-(t)-\xx_b^-(t'_{ab,-})|-|\xx_{a,\lambda}(t)-\xx_{b,\lambda}(t'_{ab,-})|\right|\\
		&\le|\xx_{a,\lambda}(t)-\xx_a^-(t)|+|\xx_{b,\lambda}(t'_{ab,-})-\xx_b^-(t'_{ab,-})|\lesssim\lambda^2(t_*+|t|),\nonumber
	\end{align}	
	Since $\xx_b^-$ is affine and $|\dot\xx_b^{(1)}|\lesssim1$ by \eqref{eq:xx1}, the preceding estimate gives
	\begin{align*}
		&\xx_b^-(t'_{ab,\lambda})=\xx_b^-(t'_{ab,-})+\ve_b^-(t'_{ab,\lambda}-t'_{ab,-}),\\
		&\lambda^2|\xx_b^{(1)}(t'_{ab,\lambda})-\xx_b^{(1)}(t'_{ab,-})|\lesssim\lambda^2|t'_{ab,\lambda}-t'_{ab,-}|\lesssim\lambda^4(t_*+|t|).
	\end{align*}
	By \eqref{eq:firstvariationuniform} and $t_*+|t'_{ab,\lambda}|\sim t_*+|t|$ from \eqref{eq:globaldelay}, we have
	\begin{align*}
		\xx_{a,\lambda}(t)&=\xx_a^-(t)+\lambda^2\xx_a^{(1)}(t)+O\bigl(\lambda^4(t_*+|t|)\bigr),\\
		\xx_{b,\lambda}(t'_{ab,\lambda})&=\xx_b^-(t'_{ab,\lambda})+\lambda^2\xx_b^{(1)}(t'_{ab,\lambda})+O\bigl(\lambda^4(t_*+|t|)\bigr)\\
		&=\xx_b^-(t'_{ab,-})+\ve_b^-(t'_{ab,\lambda}-t'_{ab,-})+\lambda^2\xx_b^{(1)}(t'_{ab,-})+O\bigl(\lambda^4(t_*+|t|)\bigr).
	\end{align*}
	Subtracting the two position expansions and using $\xx_a^-(t)-\xx_b^-(t'_{ab,-})=R_{ab,-}\nn_{ab,-}$ by \eqref{eq:nullquant}, 
	\begin{align}\label{eq:xxablambda}
		&\xx_{a,\lambda}(t)-\xx_{b,\lambda}(t'_{ab,\lambda})\\
		&=R_{ab,-}\nn_{ab,-}-\ve_b^-(t'_{ab,\lambda}-t'_{ab,-})+\lambda^2\bigl(\xx_a^{(1)}(t)-\xx_b^{(1)}(t'_{ab,-})\bigr)+O\bigl(\lambda^4(t_*+|t|)\bigr).\nonumber
	\end{align}	
	By \eqref{eq:null} and \eqref{eq:nullquant}
	\begin{align*}
		R_{ab,-}-(t'_{ab,\lambda}-t'_{ab,-})
		=t-t'_{ab,\lambda}=|\xx_{a,\lambda}(t)-\xx_{b,\lambda}(t'_{ab,\lambda})|.
	\end{align*}
	Since $R_{ab,-}\sim t_*+|t|$, the estimate for $\xx_{a,\lambda}(t)-\xx_{b,\lambda}(t'_{ab,\lambda})$ gives
	\begin{equation}\label{eq:anglevariationroot}
		t'_{ab,\lambda}-t'_{ab,-}
		=-\lambda^2R_{ab}^{(1)}
		+O\bigl(\lambda^4(t_*+|t|)\bigr).
	\end{equation}
	where
	\begin{equation*}
		R_{ab}^{(1)}:=\frac{\nn_{ab,-}\cdot\boldsymbol\xx^{(1)}_{ab}}{1-\nn_{ab,-}\cdot\ve_b^-}\quad \boldsymbol\xx^{(1)}_{ab}:=\xx_a^{(1)}(t)-\xx_b^{(1)}(t'_{ab,-}).
	\end{equation*}
	By the bounds \eqref{eq:xx1} and $t_*+|t'_{ab,-}|\sim t_*+|t|$, we have $|\boldsymbol\xx^{(1)}_{ab}|\lesssim t_*+|t|$. Since $1-\nn_{ab,-}\cdot\ve_b^-\ge1-|\ve_b^-|>0$, it follows that $|R_{ab}^{(1)}|\lesssim t_*+|t|$. By \eqref{eq:nullquant} and \eqref{eq:anglevariationroot},
	\begin{equation}\label{eq:weakRerror}
		R_{ab,\lambda}-R_{ab,-}=-(t'_{ab,\lambda}-t'_{ab,-})
		=\lambda^2R_{ab}^{(1)}+O\bigl(\lambda^4(t_*+|t|)\bigr).
	\end{equation}
	Substituting \eqref{eq:weakRerror} into \eqref{eq:xxablambda} and using \eqref{eq:nullquant}, we obtain
	\begin{align*}
		R_{ab,\lambda}\nn_{ab,\lambda}
		=\xx_{a,\lambda}(t)-\xx_{b,\lambda}(t'_{ab,\lambda})
		=R_{ab,-}\nn_{ab,-}+\lambda^2\bigl(\boldsymbol\xx^{(1)}_{ab}+\ve_b^-R_{ab}^{(1)}\bigr)
		+O\bigl(\lambda^4(t_*+|t|)\bigr).
	\end{align*}
	Subtracting $R_{ab,\lambda}\nn_{ab,-}$ from both sides and applying \eqref{eq:weakRerror} again gives
	\begin{align*}
		R_{ab,\lambda}(\nn_{ab,\lambda}-\nn_{ab,-})
		&=\lambda^2\bigl(\boldsymbol\xx^{(1)}_{ab}+\ve_b^-R_{ab}^{(1)}\bigr)
		-(R_{ab,\lambda}-R_{ab,-})\nn_{ab,-}+O\bigl(\lambda^4(t_*+|t|)\bigr)\\
		&=\lambda^2\bigl(\boldsymbol\xx^{(1)}_{ab}+(\ve_b^--\nn_{ab,-})R_{ab}^{(1)}\bigr)
		+O\bigl(\lambda^4(t_*+|t|)\bigr).
	\end{align*}
	Since $R_{ab,\lambda}\sim R_{ab,-}\sim t_*+|t|$, \eqref{eq:weakRerror} implies
	\begin{equation}\label{eq:weaknerror}
		\nn_{ab,\lambda}=\nn_{ab,-}+\lambda^2\nn_{ab}^{(1)}+O(\lambda^4),\quad\text{where }
		\nn_{ab}^{(1)}:=\frac{\boldsymbol\xx^{(1)}_{ab}+(\ve_b^--\nn_{ab,-})R_{ab}^{(1)}}{R_{ab,-}}.
	\end{equation}
	In particular, $|\nn_{ab}^{(1)}|\lesssim1$ and $\nn_{ab,-}\cdot\nn_{ab}^{(1)}=0$ by the definition of $R_{ab}^{(1)}$. 
	
	By \eqref{eq:firstvariationuniform}, \eqref{eq:firstvariationerror} and \eqref{eq:globaldelay}, we have
	\begin{align*}
		\ve_{b,\lambda}(t'_{ab,\lambda})
		=\ve_b^-+\lambda^2\dot\xx_b^{(1)}(t'_{ab,\lambda})+O(\lambda^4),\quad
		\ww_{b,\lambda}(t'_{ab,\lambda})
		=\lambda^2\ww_b^-(t'_{ab,\lambda})+O\bigl(\lambda^4(t_*+|t|)^{-2}\bigr).
	\end{align*}
	Since $\ddot\xx_b^{(1)}=\ww_b^-$ by \eqref{eq:firstvariationtrajectory} and $t_*+|u|\sim t_*+|t|$ between the two retarded times, \eqref{eq:firstvariationdecay} and \eqref{eq:tprimeerror} give
	\begin{align*}
		&|\dot\xx_b^{(1)}(t'_{ab,\lambda})-\dot\xx_b^{(1)}(t'_{ab,-})|
		=\left|\int_{t'_{ab,-}}^{t'_{ab,\lambda}}\ww_b^-(u)\,\dd u\right|
		\lesssim(t_*+|t|)^{-2}|t'_{ab,\lambda}-t'_{ab,-}|
		\lesssim\lambda^2(t_*+|t|)^{-1},\\
		&|\ww_b^-(t'_{ab,\lambda})-\ww_b^-(t'_{ab,-})|
		=\left|\int_{t'_{ab,-}}^{t'_{ab,\lambda}}\dot\ww_b^-(u)\,\dd u\right|
		\lesssim(t_*+|t|)^{-3}|t'_{ab,\lambda}-t'_{ab,-}|
		\lesssim\lambda^2(t_*+|t|)^{-2}.
	\end{align*}
	Consequently, since $t_*>0$ is fixed,
	\begin{align}\label{eq:vwerror}
		\ve_{b,\lambda}(t'_{ab,\lambda})
		&=\ve_b^-+\lambda^2\dot\xx_b^{(1)}(t'_{ab,-})+O(\lambda^4),\\
		\ww_{b,\lambda}(t'_{ab,\lambda})
		&=\lambda^2\ww_b^-(t'_{ab,-})+O\bigl(\lambda^4(t_*+|t|)^{-2}\bigr).\nonumber
	\end{align}

	By \eqref{eq:lw} and \eqref{eq:Lacc}, the normalized force $(t_*+|t|)^2\ff_a^{\rm ext}$ is a smooth function of the five arguments
	\begin{equation*}
		\frac{R_{ab}}{t_*+|t|},\quad \nn_{ab},\quad \ve_a(t),\quad
		\ve_b(t'_{ab}),\quad (t_*+|t|)\ww_b(t'_{ab}).
	\end{equation*}
	Indeed, by \eqref{eq:globaldecay} and \eqref{eq:globaldelay}, all five arguments are uniformly bounded and
	\begin{equation*}
		\frac{R_{ab}}{t_*+|t|}\sim1,\quad
		1-\nn_{ab}\cdot\ve_b(t'_{ab})\ge1-\beta>0.
	\end{equation*}
	These lower bounds also hold along the segment joining the arguments on $\underline{\xx}^-$ and $\underline{\xx}_\lambda$, since the norm of the direction argument is at most one and that of the velocity argument is at most $\beta$. Thus the first two derivatives of this function are uniformly bounded along the segment.
	
	By \eqref{eq:weakRerror}, \eqref{eq:weaknerror}, \eqref{eq:firstvariationuniform} and \eqref{eq:vwerror}, the five arguments admit expansions in $\lambda^2$ with respective first-order coefficients
	\begin{equation*}
		\frac{R_{ab}^{(1)}}{t_*+|t|},\quad \nn_{ab}^{(1)},\quad
		\dot\xx_a^{(1)}(t),\quad \dot\xx_b^{(1)}(t'_{ab,-}),\quad
		(t_*+|t|)\ww_b^-(t'_{ab,-}).
	\end{equation*}
	All five coefficients are uniformly bounded by the preceding estimates and \eqref{eq:firstvariationdecay}, and the remainder in each expansion is $O(\lambda^4)$.
	We identify these coefficients with the derivatives of the five arguments along the trajectories $\underline{\xx}^-+h\underline{\xx}^{(1)}$ at $h=0$. By \eqref{eq:comparisonfreegeometry} and  \eqref{eq:xx1}, these trajectories are uniformly subluminal and their separation is comparable to $t_*+|t|$ for sufficiently small $|h|$. Differentiating \eqref{eq:null} at $h=0$ gives
	\begin{equation*}
		-\left.\partial_h t'_{ab}\right|_{h=0}
		=\nn_{ab,-}\cdot\left(\boldsymbol\xx^{(1)}_{ab}-\ve_b^-\left.\partial_h t'_{ab}\right|_{h=0}\right).
	\end{equation*}
	Consequently, by \eqref{eq:nullquant},
	\begin{align*}
		\left.\partial_h R_{ab}\right|_{h=0}
		&=-\left.\partial_h t'_{ab}\right|_{h=0}
		=\frac{\nn_{ab,-}\cdot\boldsymbol\xx^{(1)}_{ab}}{1-\nn_{ab,-}\cdot\ve_b^-}
		=R_{ab}^{(1)},\\
		\left.\partial_h\nn_{ab}\right|_{h=0}
		&=\frac{\boldsymbol\xx^{(1)}_{ab}+\ve_b^-R_{ab}^{(1)}}{R_{ab,-}}
		-\frac{\nn_{ab,-}R_{ab}^{(1)}}{R_{ab,-}}
		=\nn_{ab}^{(1)}.
	\end{align*}
	Moreover, since $\ve_b^-$ is constant and the acceleration of the incoming line vanishes, the change of retarded time contributes nothing to the first variations of the delayed velocity and acceleration. Thus
	\begin{align*}
		\left.\partial_h\ve_b(t'_{ab})\right|_{h=0}
		=\dot\xx_b^{(1)}(t'_{ab,-}),\quad
		\left.\partial_h\ww_b(t'_{ab})\right|_{h=0}
		=\ddot\xx_b^{(1)}(t'_{ab,-})=\ww_b^-(t'_{ab,-}).
	\end{align*}
	Thus we see that the $\lambda^2$ term of Taylor's expansion of $\ff_a^{\rm ext}[\underline{\xx}_\lambda]$ is the same as $\lambda^2\delta\ff_a(t)$, where
	\begin{equation*}
		\delta\ff_a(t):=\left.\frac{\dd}{\dd h}\ff_a^{\rm ext}[\underline{\xx}^-+h\underline{\xx}^{(1)}](t)\right|_{h=0},\quad
		|\delta\ff_a(t)|\lesssim(t_*+|t|)^{-2}.
	\end{equation*}	
	Recalling that $\dot\pp_{a,\lambda}=\lambda^2\ff_a^{\rm ext}[\underline{\xx}_\lambda]$, we conclude that
	\begin{equation}\label{eq:secondorderforce}
		\left|\dot\pp_{a,\lambda}(t)-\lambda^2\ff_a^{-,\mathrm S}(t)
		-\lambda^4\delta\ff_a(t)\right|
		\lesssim\lambda^6(t_*+|t|)^{-2}.
	\end{equation}
	Integrating \eqref{eq:secondorderforce} over $\R$ and applying \eqref{eq:SHfreeimpulses} and \eqref{eq:scatteringparameters} gives
	\begin{equation}\label{eq:weakIntegratedImpulse}
		\pp_a^{+,\mathrm S}-\pp_a^-
		=\frac{2\lambda^2e_1e_2}{t_*v_{\rm rel}^-}\widehat{\boldsymbol b}
		+\lambda^4\int_\R\delta\ff_a(t)\,\dd t+O(\lambda^6).
	\end{equation}
	
	It remains to evaluate the transverse component $\int_\R\widehat{\boldsymbol b}\cdot\delta\ff_a(t)\,\dd t$ of the second-order impulse.
	
	Fix the ordered pair $(a,b)$ and use $\widehat{\boldsymbol b}$ from \eqref{eq:comparisonfreegeometry}. Let
	\begin{align}\label{eq:Ja}
		&J_a:=\int_\R\widehat{\boldsymbol b}\cdot
		\left.\frac{\dd}{\dd h}\ff_a^{\rm ext}[\xx_a^-+h\xx_a^{(1)},\xx_b^-](t)\right|_{h=0}\,\dd t,\\
		&J_b:=-\int_\R\widehat{\boldsymbol b}\cdot
		\left.\frac{\dd}{\dd h}\ff_b^{\rm ext}[\xx_b^-+h\xx_b^{(1)},\xx_a^-](t)\right|_{h=0}\,\dd t.\nonumber
	\end{align}
	We will show that 
	\begin{equation*}
		J_b=\int_\R\widehat{\boldsymbol b}\cdot
		\left.\frac{\dd}{\dd h}\ff_a^{\rm ext}[\xx_a^-,\xx_b^-+h\xx_b^{(1)}](t)\right|_{h=0}\,\dd t.
	\end{equation*}
	By linearity of the first variation this will give
	\begin{equation}\label{eq:weakImpulseSplit}
		\int_\R\widehat{\boldsymbol b}\cdot\delta\ff_a(t)\,\dd t=J_a+J_b.
	\end{equation}

	Keep the source $\xx_b=\xx_b^-+h\xx_b^{(1)}$ fixed and translate the receiving line to $\xx_a(t)=\xx_a^-(t)+\sigma\widehat{\boldsymbol b}$. Use $t'=t'_{ab}(t)$, $R_{ab}$ and $\nn_{ab}$ for these trajectories. For this straight receiver, \eqref{eq:null} and \eqref{eq:retderivative} give
	\begin{equation}\label{eq:tprimesigma}
		\partial_\sigma t'=-\frac{\nn_{ab}\cdot\widehat{\boldsymbol b}}{1-\nn_{ab}\cdot\ve_b(t')},\quad
		\frac{\dd t'}{\dd t}=\frac{1-\nn_{ab}\cdot\ve_a^-}{1-\nn_{ab}\cdot\ve_b(t')}.
	\end{equation}
	Since $R_{ab}\nn_{ab}=\xx_a(t)-\xx_b(t')$, we have
	\begin{align*}
		\dd\bigl[R_{ab}(1-\nn_{ab}\cdot\ve_b(t'))\bigr]
		=\dd t-\ve_b(t')\cdot\dd\xx_a-\bigl(1-|\ve_b(t')|^2+R_{ab}\nn_{ab}\cdot\ww_b(t')\bigr)\,\dd t'.
	\end{align*}
 Using \eqref{eq:lw}, \eqref{eq:Lacc} splits into a derivative with respect to the translation $\sigma$ and a total time derivative,
	\begin{align}\label{eq:weakLineForce}
		\widehat{\boldsymbol b}\cdot\ff_a^{\rm ext}[\xx_a,\xx_b]
		=-e_1e_2\,\partial_\sigma
		\frac{1-\ve_a^-\cdot\ve_b(t')}{R_{ab}(1-\nn_{ab}\cdot\ve_b(t'))}-e_1e_2\frac{\dd}{\dd t}\frac{\widehat{\boldsymbol b}\cdot\ve_b(t')}{R_{ab}(1-\nn_{ab}\cdot\ve_b(t'))}.
	\end{align}
	Since the receiving trajectory is affine,
	\begin{equation*}
		\xx_a(t')-\xx_b(t')=\xx_a(t)+(t'-t)\ve_a^--\xx_b(t')=R_{ab}(\nn_{ab}-\ve_a^-).
	\end{equation*}
	Using $|\nn_{ab}|=1$ gives
	\begin{align*}
		R_{ab}^2(1-\nn_{ab}\cdot\ve_a^-)^2
		&=|\xx_a(t')-\xx_b(t')|^2-|\ve_a^-\times(\xx_a(t')-\xx_b(t'))|^2.
	\end{align*}
	We now integrate \eqref{eq:weakLineForce} over $t\in[-A,A]$, and we will let $A\to\infty$. In the first integral we first exchange the integral and the $\sigma$-derivative, then change integral variables from $t$ to $t'$. 
	Using above, \eqref{eq:retderivative} then transforms the first integrand into
	\begin{equation*}
		\frac{(1-\ve_a^-\cdot\ve_b(t'))\,\dd t'}
		{\bigl(|\xx_a(t')-\xx_b(t')|^2-|\ve_a^-\times(\xx_a(t')-\xx_b(t'))|^2\bigr)^{1/2}}.
	\end{equation*}
	We also check the convergence at infinity. For small $|h|,|\sigma|$, the bounds \eqref{eq:xx1} and \eqref{eq:comparisonfreegeometry} give uniform subluminality and separation $\abs{\xx_a(t)-\xx_b(t)}\sim t_*+|t|$. By \eqref{eq:retbounds} and \eqref{eq:retderivativebounds}, $R_{ab}\sim t_*+|t'|\sim t_*+|t|$.  For the first integrand,
	at fixed $t'$ the derivative to $\sigma$ of the expression gives the order $O((t_*+|t'|)^{-2})$. By \eqref{eq:tprimesigma}, $|\partial_\sigma t'|\le(1-\beta)^{-1}$,
	the two moving endpoints after the change of variables thus contribute $O(A^{-1})$. The second integrated total derivative in \eqref{eq:weakLineForce} is also $O(A^{-1})$, thus has no contribution to the integral. We can thus set $\sigma=0$ and let $A\to\infty$. 
	
	Writing $u$ for the integration variable, we obtain
	\begin{align*}
		&\int_\R\widehat{\boldsymbol b}\cdot\ff_a^{\rm ext}[\xx_a^-,\xx_b](t)\,\dd t\\
		&=e_1e_2\int_\R
		\frac{(1-\ve_a^-\cdot\ve_b(u))(1-|\ve_a^-|^2)\,\widehat{\boldsymbol b}\cdot(\xx_a^-(u)-\xx_b(u))}
		{\bigl(|\xx_a^-(u)-\xx_b(u)|^2-|\ve_a^-\times(\xx_a^-(u)-\xx_b(u))|^2\bigr)^{3/2}}\,\dd u\\
		&=-\int_\R\widehat{\boldsymbol b}\cdot\ff_b^{\rm ext}[\xx_b,\xx_a^-](u)\,\dd u .
	\end{align*}
	The last equality follows from \eqref{eq:uniform} for the straight source $\xx_a^-$ and \eqref{eq:Lacc}. 
	
	To differentiate this integrated identity at $h=0$, we need an integrable bound on the $h$-derivatives of the forces, uniform for sufficiently small $|h|$. By \eqref{eq:null}, \eqref{eq:retbounds} and \eqref{eq:xx1}, implicit differentiation gives $|\partial_h t'_{ab}|\lesssim t_*+|t|$. The same estimate holds for the retarded time of the reverse ordered pair. For the delayed velocity and acceleration, the change of retarded time is multiplied by the source acceleration and jerk, respectively, which are bounded by $C|h|(t_*+|t|)^{-2}$ and $C|h|(t_*+|t|)^{-3}$ by \eqref{eq:firstvariationdecay} and the comparability $t_*+|t'|\sim t_*+|t|$. Together with \eqref{eq:xx1} and \eqref{eq:nullquant}, these estimates bound the $h$-derivatives of $R_{ab}/(t_*+|t|)$, $\nn_{ab}$, the receiving and delayed velocities and $(t_*+|t|)\ww_b(t')$ uniformly. By \eqref{eq:lw} and \eqref{eq:Lacc}, the normalized force $(t_*+|t|)^2\ff_a^{\rm ext}$ is a smooth function of these arguments with bounded first derivatives on the trial trajectories, as in the derivation of \eqref{eq:secondorderforce}. The same holds for the reverse force. Hence the $h$-derivatives of both forces are bounded by $C(t_*+|t|)^{-2}$, an integrable function independent of $h$. Dominated convergence justifies differentiation under both integrals and proves \eqref{eq:weakImpulseSplit}.

	We use the two unit vectors $\pp_a^-/p$ and $\widehat{\boldsymbol b}$ of \eqref{eq:comparisonangle}. By \eqref{eq:zeromomentum}, $\ve_a^-=|\ve_a^-|\pp_a^-/p$, $\ve_b^-=-|\ve_b^-|\pp_a^-/p$ and $v=|\ve_a^-|+|\ve_b^-|$. By \eqref{eq:firstvariationtrajectory}, projecting \eqref{eq:firstvariationacc} onto these directions and using \eqref{eq:L} and \eqref{eq:EHb} gives
	\begin{align*}
		\frac{\pp_a^-}{p}\cdot\ddot\xx_a^{(1)}(t)=	\frac{\pp_a^-}{p}\cdot\ww_a^{-}(t)
		&=\frac{e_1e_2\gamma_b^-vt}{m_a(\gamma_a^-)^3(t_*^2+(\gamma_b^-)^2v^2t^2)^{3/2}},\\
		\widehat{\boldsymbol b}\cdot\ddot\xx_a^{(1)}(t)=	\widehat{\boldsymbol b}\cdot\ww_a^{-}(t)
		&=\frac{e_1e_2\gamma_b^-(1-\ve_a^-\cdot\ve_b^-)t_*}{m_a\gamma_a^-(t_*^2+(\gamma_b^-)^2v^2t^2)^{3/2}}.
	\end{align*}
 The incoming conditions by \eqref{eq:firstvariationtrajectory}, \eqref{eq:firstvariationprime} and  \eqref{eq:C} imply that $\xx_a^{(1)}$ lies in the plane of $\pp_a^-$ and $\widehat{\boldsymbol b}$, $\dot\xx_a^{(1)}\to0$ and $\widehat{\boldsymbol b}\cdot\xx_a^{(1)}\to0$ as $t\to-\infty$. Integrating the first projection once and the second twice gives
	\begin{align}\label{eq:weakYZ}
		\frac{\pp_a^-}{p}\cdot\dot\xx_a^{(1)}(t)
		&=-\frac{e_1e_2}{m_a(\gamma_a^-)^3\gamma_b^-v\sqrt{t_*^2+(\gamma_b^-)^2v^2t^2}},\\
		\widehat{\boldsymbol b}\cdot\xx_a^{(1)}(t)
		&=\frac{e_1e_2(1-\ve_a^-\cdot\ve_b^-)}{m_a\gamma_a^-\gamma_b^-v^2t_*}
		\left(\sqrt{t_*^2+(\gamma_b^-)^2v^2t^2}+\gamma_b^-vt\right).\nonumber
	\end{align}

	Now vary only the receiver, $\xx_a=\xx_a^-+h\xx_a^{(1)}$, keeping $\xx_b=\xx_b^-$. Since $\widehat{\boldsymbol b}\cdot\ve_b^-=0$, the transverse projection of \eqref{eq:Lacc} is $e_a(1-\ve_a\cdot\ve_b^-)\widehat{\boldsymbol b}\cdot\EE_b$. Using \eqref{eq:uniform} in the two directions above yields
	\begin{align*}
		\widehat{\boldsymbol b}\cdot\ff_a^{\rm ext}[\xx_a,\xx_b^-](t)
		=\frac{e_1e_2\gamma_b^-(1-\ve_a\cdot\ve_b^-)
		\bigl(t_*+h\widehat{\boldsymbol b}\cdot\xx_a^{(1)}\bigr)}
		{\bigl((t_*+h\widehat{\boldsymbol b}\cdot\xx_a^{(1)})^2
		+(\gamma_b^-)^2(vt+h(\pp_a^-/p)\cdot\xx_a^{(1)})^2\bigr)^{3/2}} .
	\end{align*}
	By \eqref{eq:firstvariationtrajectory}, at $h=0$ the derivative of $1-\ve_a\cdot\ve_b^-$ is $|\ve_b^-|(\pp_a^-/p)\cdot\dot\xx_a^{(1)}$. Thus by \eqref{eq:Ja}
	\begin{align*}
		\frac{J_a}{e_1e_2\gamma_b^-}
		&=t_*|\ve_b^-|\int_\R
		\frac{(\pp_a^-/p)\cdot\dot\xx_a^{(1)}(t)}{(t_*^2+(\gamma_b^-)^2v^2t^2)^{3/2}}\,\dd t+(1-\ve_a^-\cdot\ve_b^-)\int_\R
		\frac{((\gamma_b^-)^2v^2t^2-2t_*^2)\,\widehat{\boldsymbol b}\cdot\xx_a^{(1)}(t)}
		{(t_*^2+(\gamma_b^-)^2v^2t^2)^{5/2}}\,\dd t\\
		&+\frac{t_*(1-\ve_a^-\cdot\ve_b^-)}{v}\int_\R
		\left(\frac{\pp_a^-}{p}\cdot\xx_a^{(1)}(t)\right)
		\frac{\dd}{\dd t}(t_*^2+(\gamma_b^-)^2v^2t^2)^{-3/2}\,\dd t.
	\end{align*}
	Integrate the third integral by parts, the boundary terms vanish by \eqref{eq:xx1}. Combine it to the first integral and insert \eqref{eq:weakYZ}, With $u=\gamma_b^-vt/t_*$ this gives
	\begin{equation*}
		J_a=\frac{e_1^2e_2^2}{m_a\gamma_a^-\gamma_b^-v^3t_*^2}
		\int_\R\frac{(\gamma_a^-\gamma_b^-)^{-2}+(1-\ve_a^-\cdot\ve_b^-)^2(u^2-2)}
		{(1+u^2)^2}\,\dd u=-\frac{\pi e_1^2e_2^2}{2m_a\gamma_a^-\gamma_b^-vt_*^2}.
	\end{equation*}
	Interchanging $a,b$ gives $J_b$. By \eqref{eq:weakImpulseSplit} and $p\Ecal_{\rm part}^-=m_am_b\gamma_a^-\gamma_b^-v$ from \eqref{eq:comparisonCM} and \eqref{eq:relgamma},
	\begin{align*}
		\int_\R\widehat{\boldsymbol b}\cdot\delta\ff_a(t)\,\dd t
		&=-\frac{\pi e_1^2e_2^2}{2\gamma_a^-\gamma_b^-vt_*^2}
		\left(\frac1{m_a}+\frac1{m_b}\right)
		=-\frac{\pi e_1^2e_2^2(m_1+m_2)}{2p\Ecal_{\rm part}^-t_*^2}.
	\end{align*}
	Substitution into \eqref{eq:weakIntegratedImpulse} yields
	\begin{equation}\label{eq:secondtransverseimpulse} 
		(\pp_a^{+,\mathrm S}-\pp_a^-)\cdot\widehat{\boldsymbol b}
		=\frac{2\lambda^2e_1e_2}{t_*v_{\rm rel}^-}
		-\frac{\pi\lambda^4e_1^2e_2^2(m_1+m_2)}{2p\Ecal_{\rm part}^-t_*^2}+O(\lambda^6).
	\end{equation}

By \eqref{eq:weakIntegratedImpulse} and the orthogonality $\pp_a^-\cdot\widehat{\boldsymbol b}=0$ from \eqref{eq:comparisonfreegeometry} and Convention~\ref{conv:globalcentering}, we have $\pp_a^{+,\mathrm S}\cdot(\pp_a^-/p)=p+O(\lambda^4)$. The transverse impulse is $O(\lambda^2)$ by \eqref{eq:secondtransverseimpulse}, so replacing the denominator by $p$ costs $O(\lambda^6)$, as does the cubic remainder of the Taylor expansion of $\arctan$. Thus \eqref{eq:comparisonangle} and $M=t_*p$ give
	\begin{align*}
		\Theta_a^{\mathrm S}
		&=\frac{(\pp_a^{+,\mathrm S}-\pp_a^-)\cdot\widehat{\boldsymbol b}}p+O(\lambda^6)\\
		&=\frac{2\lambda^2e_1e_2}{Mv_{\rm rel}^-}
		-\frac{\pi\lambda^4e_1^2e_2^2(m_1+m_2)}{2M^2\Ecal_{\rm part}^-}+O(\lambda^6).
	\end{align*}
This proves \eqref{eq:seconddeflection}.
\end{proof}

\begin{remark}
	The transverse impulse \eqref{eq:secondtransverseimpulse} and angle \eqref{eq:seconddeflection} agree through order $\lambda^4$ with Saketh, Vines, Steinhoff and Buonanno~\cite[Eqs.~(3.2) and~(3.7)]{saketh}. Their $e^2q_1q_2$, $|b|$, $v$, $E$ and $M$ correspond here to $\lambda^2e_1e_2$, $t_*$, $v_{\rm rel}^-$, $\Ecal_{\rm part}^-$ and $m_1+m_2$, respectively. The conservative electromagnetic scattering angle of Bini and Damour~\cite[Eqs.~(3.4) and~(6.9)]{biniDamour2025} has the same second-order coefficient after reversing the angle convention and identifying $A/j=\lambda^2e_1e_2/M$ and $h=\Ecal_{\rm part}^-/(m_1+m_2)$.
\end{remark}

\small
\bibliographystyle{amsplain}
\bibliography{references}
\end{document}